\documentclass[10pt]{iopart}

\usepackage{iopams}  

\usepackage{graphicx}
\usepackage{mathrsfs}
\usepackage[makeroom]{cancel}
\usepackage{changepage}
\usepackage{color}
\usepackage{cancel}
\usepackage[colorlinks=true,linkcolor=blue,citecolor=blue,urlcolor=blue]{hyperref}
\usepackage[euler]{textgreek}
\usepackage{soul}
\usepackage{subcaption}
\usepackage{tikz}
\usepackage{pgfplots}
\newcommand\beq{\vspace{2mm}\begin{equation}}
\newcommand\eeq{\end{equation}\vskip2mm\noindent}
\newcommand{\bea}{\vspace{2mm}\begin{eqnarray}}
\newcommand{\eea}{\end{eqnarray}\vskip2mm\noindent}

\newcommand{\text}[1]{{\rm #1}}  
\newcommand{\sskip}{\vskip2mm}

\newcommand{\figref}[1]{Fig.~\ref{#1}}
\newcommand{\Figref}[1]{Figure~\ref{#1}}
\newcommand{\Figsand}[2]{Figures~\ref{#1} and~\ref{#2}}
\newcommand{\Figsdash}[2]{Figures~\ref{#1}--\ref{#2}}

\newcommand{\secref}[1]{section~\ref{#1}}

\newcommand{\secsand}[2]{sections~\ref{#1} and~\ref{#2}}

\newcommand{\apref}[1]{\ref{#1}}

\newcommand{\apsand}[2]{\ref{#1} and~\ref{#2}}

\newcommand{\eqref}[1]{Eq.~(\ref{#1})}

\newcommand{\exref}[1]{(\ref{#1})}
\newcommand{\exsand}[2]{(\ref{#1}) and~(\ref{#2})}
\newcommand{\exsdash}[2]{(\ref{#1}--\ref{#2})}

\newcommand{\hence}{\quad\Rightarrow\quad}

\newcommand{\bmath}[1]{\boldsymbol{#1}}

\newcommand{\lt}{\left}
\newcommand{\rt}{\right}

\newcommand{\la}{\langle}
\newcommand{\ra}{\rangle}
\newcommand{\dd}{\partial}

\newcommand{\eps}{\varepsilon}

\renewcommand{\rmd}{\mathrm{d}}

\renewcommand{\Re}{\mathrm{Re}}
\renewcommand{\Im}{\mathrm{Im}}
\newcommand{\rmO}{\mathrm{O}}

\newcommand{\QB}{Q_\text{MHD}}

\newcommand{\cs}{c_{\mathrm{s}}}
\newcommand{\rhos}{\rho_{\mathrm{s}}}

\newcommand{\vthe}{v_{\mathrm{th}e}}
\newcommand{\vthi}{v_{\mathrm{th}i}}

\newcommand{\kc}{k_{\mathrm{c}}}

\newcommand{\dn}{\delta n}

\newcommand{\dpr}{\delta p}
\newcommand{\ds}{\delta s}

\newcommand{\drho}{\delta\!\rho}

\newcommand{\vp}{{\bmath{p}}}

\newcommand{\vu}{\bmath{u}}

\newcommand{\vU}{\bmath{U}}

\newcommand{\vkappa}{\bmath{\kappa}}

\newcommand{\vuperp}{\vu_\perp}
\newcommand{\uperp}{u_\perp}

\newcommand{\upar}{u_\parallel}

\newcommand{\upari}{u_{\parallel i}}
\newcommand{\upare}{u_{\parallel e}}

\newcommand{\vv}{\bmath{v}}

\newcommand{\vr}{\bmath{r}}

\newcommand{\vR}{{\bmath{R}}}

\newcommand{\vx}{\hat{\bmath{x}}}
\newcommand{\vy}{\hat{\bmath{y}}}
\newcommand{\vz}{\hat{\bmath{z}}}

\newcommand{\vtheta}{\hat{\bmath{\theta}}}

\newcommand{\vZ}{\bmath{Z}}

\newcommand{\bN}{\bar{N}}

\newcommand{\gnu}{\bar{\nu}}
\newcommand{\geta}{\bar{\eta}}
\newcommand{\gkap}{\bar{\varkappa}}
\newcommand{\gmax}{\gamma_\text{max}}

\newcommand{\dT}{\delta T}

\newcommand{\dP}{\delta\! P}

\newcommand{\vA}{v_\mathrm{A}}
\newcommand{\omA}{\omega_\mathrm{A}}

\newcommand{\vg}{\bmath{g}}
\newcommand{\vE}{\bmath{E}}

\newcommand{\vB}{\bmath{B}}

\newcommand{\vb}{\bmath{b}}

\newcommand{\dvB}{\delta\!\vB}
\newcommand{\dvBperp}{\dvB_\perp}
\newcommand{\dBperp}{\dB_\perp}
\newcommand{\dB}{\delta\! B}
\newcommand{\dBpar}{\dB_\parallel}
\newcommand{\Apar}{A_\parallel}

\newcommand{\Epar}{E_\parallel}

\newcommand{\vdel}{\bmath{\nabla}}
\newcommand{\vdperp}{\vdel_\perp}
\newcommand{\dperp}{\nabla_\perp}
\newcommand{\dpar}{\nabla_\parallel}
\newcommand{\vk}{{\bmath{k}}}

\newcommand{\kperp}{k_\perp}
\newcommand{\kpar}{k_\parallel}

\newcommand{\tcorr}{\tau_\text{corr}}
\newcommand{\Lperp}{L_\perp}
\newcommand{\lpar}{\ell_\parallel}

\newcommand{\zPhi}{\overline{\Phi}}
\newcommand{\zuy}{\overline{u}_{y}}
\newcommand{\za}{\overline{a}}
\newcommand{\zdT}{\overline{\delta T}}

\newcommand{\Pit}{\Pi_{\rm t}}
\newcommand{\Pid}{\Pi_{\rm d}}
\newcommand{\Gammat}{\Gamma_{\rm t}}
\newcommand{\Gammad}{\Gamma_{\rm d}}
\newcommand{\td}{t_{\rm d}}
\newcommand{\LI}{L_{\rm I}}

\newcommand{\omU}{\omega_{U}}
\newcommand{\dPhi}{\delta\Phi}
\newcommand{\dPsi}{\delta\Psi}
\newcommand{\dgam}{\delta\gamma}
\newcommand{\zk}{z_{\rm k}}
\newcommand{\Kpar}[1]{\mathcal{K}^{\parallel}_{#1}}
\newcommand{\vKprp}[1]{\bmath{\mathcal{K}}^{\perp}_{#1}}
\newcommand{\vgeff}{\vg^{\perp}_{\mathrm{eff}}}
\newcommand{\geff}{g^{\parallel}_{\mathrm{eff}}}
\newcommand{\vhZ}{\hat{\bmath{Z}}}

\newcommand{\du}{\delta u}

\newcommand{\vhR}{\hat{\bmath{R}}}

\newcommand{\embargo}[1]{}

\renewcommand{\and}{\mathrm{and}\ }

\newcommand{\hruleskip}{\sskip\hrule\sskip\noindent}
\newenvironment{optional}{\hruleskip\small\noindent}{\hruleskip}
\newcommand{\beo}{\begin{optional}}
\newcommand{\eeo}{\end{optional}\noindent}

\newenvironment{nb}{\sskip\begin{adjustwidth}{0.36cm}{}\noindent\emph{NB:}\ }{\end{adjustwidth}\sskip}
\newcommand{\bnb}{\begin{nb}}
\newcommand{\enb}{\end{nb}}

\newenvironment{offset}{\sskip\begin{adjustwidth}{0.36cm}{}\noindent}{\end{adjustwidth}\sskip}
\newcommand{\bos}{\begin{offset}}
\newcommand{\eos}{\end{offset}}

\newcommand{\underbox}[3]{\underbrace{#1}_{\parbox{#2}{\begin{center}\small #3\end{center}}}}

\begin{document}

\title[Interchange-driven Alfv\'enic turbulence]{Transitions from high to low transport and spontaneous imbalance in interchange-driven Alfv\'enic turbulence}
\author[W~A~Clarke et al.] 
{W~A~Clarke,$^{1,2,3}$
A~A~Schekochihin,$^{1,4}$
T~Adkins,$^{5,6,7}$
P~G~Ivanov,$^{3,1}$
M~A~Barnes,$^{1,2}$
D~N~Hosking,$^{5,6}$
and
J~Squire$^{8}$ 
}

\address{$^1$Rudolf Peierls Centre for Theoretical Physics, University of Oxford, Oxford OX1 3PU, UK}
\address{$^2$University College, Oxford OX1 4BH, UK}
\address{$^3$United Kingdom Atomic Energy Authority, Culham Science Centre, Abingdon~OX14~3DB, UK}
\address{$^4$Merton College, Oxford OX1 4JD, UK}
\address{$^5$School of Physics \& Astronomy, University of Edinburgh, Edinburgh EH9 3FD, UK}
\address{$^6$School of Mathematics, University of Edinburgh, Edinburgh EH9 3FD, UK}
\address{$^7$Princeton Plasma Physics Laboratory, Princeton, NJ 08543-0451, USA}
\address{$^8$Department of Physics, University of Otago, Dunedin 9016, New Zealand}

\ead{william.clarke@univ.ox.ac.uk}

\begin{abstract}
In this paper, we present and study a fluid model of the buoyancy-driven dynamics of an unstably stratified, magnetised plasma. The dynamical equations that we derive describe two distinct physical scenarios spanning fusion and astrophysical interest, viz., magnetically confined plasma in $Z$-pinch geometry, and a magnetically threaded stratified atmosphere under gravity. For each of these systems, we derive the common set of governing equations from magnetohydrodynamics (MHD), while also showing that the same equations emerge for the fusion system as a collisional limit of gyrokinetics with strong electron- or ion-temperature-gradient (ETG/ITG) drive. We show that the dynamics are governed by the nonlinear competition between unstable interchange modes, Alfv\'en waves, zonal flows, and (hyper)dissipation. The model has a single dimensionless parameter, $\Lambda$, which, for the unstable atmosphere, is the ratio of the Brunt--V\"ais\"al\"a frequency to the Alfv\'en frequency, and for the $Z$-pinch plasma, represents the normalised pressure gradient. In the limit of large~$\Lambda$, energy is injected both into two-dimensional (2D) interchange modes and directly into three-dimensional (3D) fluctuations near the parallel outer scale, and is transferred to small scales via an Alfv\'enic turbulent cascade. We find that the leading coherent channel for nonlocal energy transfer out of 2D modes into Alfv\'enic perturbations is a secondary Kelvin--Helmholtz-type instability of the 2D interchange modes that persists at parallel wavenumbers for which Alfv\'enic propagation is slower than advection by the primary flow. Below a critical value of $\Lambda$, Alfv\'enic propagation becomes effectively instantaneous, and the dynamics collapse into a 2D, electrostatic state. In this regime, the system saturates by marginalising the interchange instability: zonal flows suppress turbulence in high-shear regions, while the pressure gradient flattens where the shear is weak, forming a ``staircase'' profile. We demonstrate that heat transport in this regime is highly sensitive to the specific form of the dissipation operator: while standard Laplacian viscosity leads to the well-known predator--prey oscillations between turbulent bursts and zonal-flow suppression, higher-order dissipation allows the system to generate a zonal flow with strong shear but no net dissipative stress---a novel saturation mechanism where robust transport barriers can persist indefinitely. Finally, we show that if the 2D interchange motions are artificially suppressed (a simple model of line-tying), the system can undergo a subcritical transition to sustained turbulence. We argue that this state is enabled by fast (on dynamical time scales) magnetic reconnection---manifesting as a finite turbulent resistivity---and is characterised by a spontaneous symmetry breaking in the Alfv\'en waves' propagation direction giving rise to a distinctive saturated state of imbalanced Alfv\'enic turbulence. We develop a scaling theory for the resulting heat flux in this subcritical regime.
\end{abstract}

\maketitle
%
\ioptwocol

\section{Introduction}

\subsection{Context}
\label{sec:context}

The subject of this paper will be familiar to both astro- and fusion physicists. In the language of astrophysical fluid dynamics, we are interested in turbulence and transport in an unstably stratified, magnetised atmosphere, relevant, for example, to stellar convection. In fusion-plasma-physical terms, we consider magnetised interchange turbulence in a device with a curved, shear-free magnetic field and an electron (or ion) temperature gradient. Such settings include a simple $Z$-pinch and, in a more idealised sense, scrape-off layers in tokamaks (see, e.g.,~\cite{mandell21,mandell22,eich20,garcia05,scott05} and references therein), mirror machines, which have experienced a revival recently as alternative fusion concepts of interest (see, e.g.,~\cite{forest24,endrizzi23,francisquez23,schwartz24,oh24,shmigelsky24,sudnikov22}), and levitating-dipole schemes (see, e.g., \cite{garnier06,garnier09,boxer10,garnier24}). The equivalence between the astrophysical and fusion problems is due to the precise mathematical correspondence between the effects of gravity and magnetic curvature in a plasma-fluid context: both are body forces, and both produce an Archimedean buoyancy response to pressure-balanced fluid displacements. 

The goal of this paper is to examine the underlying physics of interchange-driven turbulence, with a view to elucidating the different transport regimes that it supports. Since our focus is on basic effects, rather than quantitative transport predictions, we consider the simplest possible case of a local Cartesian geometry. In the astrophysical context, this represents a slab with uniform gravity; in the fusion context, it corresponds to a local slice of a circular $Z$-pinch, where the perpendicular scale of the domain is much smaller than the parallel variation.~Our model equations and their properties are explained in detail in \secref{sec:model}, while \apref{app:eqns} documents their derivation from the equations of MHD and from gyrokinetics.~We note also that the model that we consider is the limiting case of ion-temperature-gradient (ITG) turbulence in a $Z$-pinch, reached on the higher-beta side of the transition from the electrostatic to electromagnetic regime~\cite{zhang26}---and thus our study offers an instructive point of view on the physical nature of the high-transport states that have recently preoccupied the part of the fusion community set on designing and building ``high-beta'' experimental devices (see,  e.g., \cite{pueschel13,rath22,giacomin24} and references therein). More generally, understanding how electromagnetic plasma turbulence saturates and how it differs from its electrostatic counterpart is a worthwhile task.

\subsection{Nonlinear saturation scenarios}
\label{sec:scenario}

Generally speaking, linearly unstable fluid systems
saturate nonlinearly in one of two distinct ways: either the system arranges itself to switch off the instability, in which case there is no input energy for the system to process, or the system accepts the input energy and so must transport it in real or Fourier space to where it can be dissipated. Solutions of the former kind are often computed via ``quasi-linear'' theory \cite{dodin22}, which involves linear modes coupling together to produce an effective modification of the local equilibrium that renders it marginal with respect to the underlying instability. In the case of a temperature-gradient-driven instability, that might involve an effective cancellation of the equilibrium temperature gradient (an option that we shall see our system take up partially in \secref{sec:dimits}). However, there is no guarantee that the modes that marginalise the equilibrium can be calculated from linear theory, and so we choose to call this scenario {\em quasi-nonlinear} saturation. In this scenario, there is, in general, no need for a nonlinear (turbulent) flux of energy in wavenumber space because the marginalisation of the renormalised equilibrium shuts down energy injection.

In the second possible scenario, the energy injection continues unabated,
but the energy is removed from the dominant injection scale (also known as the outer scale, or energy-containing scale) and passed on to different, usually smaller, scales via a turbulent cascade. The energy is eventually delivered into the arms of dissipation, where it is thermalised. In a manner of speaking, this type of turbulent state can also be thought of as marginal, except what is renormalised by nonlinearity is not the driving gradient but the dissipation
rate: all viscosities and diffusivities are turned into turbulent viscosities and diffusivities, exactly matching the injection at the outer scale and thus independent of the true values of their microscopic (``molecular'') counterparts (this indifference to microphysics is sometimes referred to as ``the zeroth law of turbulence''). 

In fusion plasmas, the second scenario is usually associated with high-transport, strongly
turbulent states (e.g., for ITG and electron-temperature-gradient (ETG) instabilities, see \cite{barnes11,banon11,adkins23,ivanov25,nies26,adkins26}),
whereas the first occurs, sometimes over transient quiescent
periods interrupted by turbulent bursts, in the low-transport, so-called Dimits~\cite{dimits00} states. These Dimits states
are achieved below a certain (nonlinear) critical value of the driving
gradient and are enabled by the generation of mean zonal flows and
temperature fields that marginalise the underlying
equilibrium~\cite{zhang26,diamond05,ricci06,kobayashi12,colyer17,ivanov20,ivanov22}. 
We demonstrate in this paper that the interchange instability in a slab can saturate both quasi-nonlinearly and via a turbulent cascade---indeed ours seems to be one of the simplest possible sets of equations to exhibit this duality.

In \secref{sec:high}, we explore the turbulent scenario, which features a fairly standard Alfv\'enic MHD cascade (\secref{sec:cascade}) familiar from the astrophysical literature (reviewed in~\cite{sch22}) but with the energy-injection scales and, therefore, transport scalings, determined self-consistently from the interchange physics. We propose that an electromagnetic secondary instability of the primary electrostatic interchange mode is the leading coherent channel of energy transfer from 2D interchange motions into Alfv\'enic perturbations. This is described in \secref{sec:sec3D} and derived carefully in \apref{app:instabilities}. In the saturated state, however, 3D fluctuations near the parallel outer scale are also energised directly by the background gradient (\secref{sec:cascade}).

In \secref{sec:low}, we show that, below a certain critical threshold, which can
be interpreted, variously, as a critical size of the system along the mean magnetic field, a critical
plasma~$\beta$, or a critical temperature gradient, the high-transport state gives way to
a low-transport one, achieved via the aforementioned quasi-nonlinear saturation. This low-transport state
turns out to be a Dimits state complete with zonal flows~\cite{diamond05,rogers00}, 
temperature staircases~\cite{dif10,dif15,dif17,villard13,villard14,rath16}, and turbulent
outbursts~\cite{kobayashi12} in broad outline similar to, but in some curious
details different from, the Dimits state of ITG turbulence previously described in~\cite{ivanov20,ivanov22}.

Finally, in \secref{sec:subcrit} (and \apref{app:imb}),
we demonstrate that our system can also exhibit a third type of saturation: a subcritical one, i.e., a nonlinear, finite-transport, turbulent state that occurs in a parameter regime that is linearly stable, but where
energy can still be extracted from the driving gradient if the system's evolution starts with a finite fluctuation level exceeding a certain threshold. In the (recent) past, such subcritical states in fusion plasmas have been associated with the presence of an equilibrium sheared flow (in a tokamak, a differential rotation of the flux surfaces), formally suppressing linear growth rates but allowing transient growth of perturbations \cite{highcock10,barnes11shear,highcock11,sch12subcrit,vanwyk16,vanwyk17,pringle17,christen22}. In contrast, here we find a peculiar subcritical state in an MHD system that has no transient growth linearly, and nothing in it that would give rise to non-normal modes, although it does require a certain restriction on the set of normal modes available to it (prohibition of 2D motions---suggesting that, in real systems, boundary conditions such as line-tying will matter). This subcritical MHD turbulence turns out to be imbalanced (between forward- and backward-propagating Alfv\'enic perturbations), spontaneously breaking the reflection symmetry of the governing equations and presenting a curious and theoretically promising case of imbalanced turbulence arising ``organically'' (rather than being artificially forced) in a system that is even simpler than
the paradigm of reflection-driven imbalanced MHD turbulence in the solar wind, popular in space-physical circles~\cite{chandran19,meyrand23}.

In \secref{sec:conc}, we shall draw some conclusions and discuss them. 

\section{Model equations and their properties}
\label{sec:model}

Let us start with a summary of our model, framing it in the astrophysical setting first. We assume that there is a strong, straight and locally uniform mean field pointing in the $z$ direction, $\vB_0=B_0\vz$. Gravity and the pressure, density, and entropy gradients are locally uniform and point in the negative $x$-direction (vertically downwards). Such an arrangement of gradients constitutes an unstable stratification---see \cite{hosking25} for a recent treatment of the stability of stratified, magnetised atmospheres. The dynamical equations that govern our system, derived in \apref{app:eqns}, are
\bea
\label{eq:Phi}  
\frac{\rmd}{\rmd t}\dperp^2\Phi = \vA\dpar\dperp^2\Psi - \frac{\dd a}{\dd y},\\
\label{eq:Psi}  
\frac{\dd\Psi}{\dd t} = \vA\dpar\Phi,\\
\frac{\rmd a}{\rmd t} = -N^2\frac{\dd\Phi}{\dd y}.
\label{eq:a}  
\eea
Here and everywhere in this paper, the subscripts $\perp$~or~$\parallel$ indicate that a quantity has been projected, respectively, onto the directions perpendicular or parallel to~$\vB_{0}$. The velocity and magnetic perturbations perpendicular to $\vB_{0}$ are described by the stream functions $\Phi$ and $\Psi$, respectively,
defined via
\beq\label{eq:streamfunctions}
\vuperp = \vz\times\vdperp\Phi,\quad
\vA\frac{\dvBperp}{B_0} = \vz\times\vdperp\Psi,
\eeq
where $\vA = B_0/\sqrt{4\pi\rho_0}$ is the Alfv\'en speed and $\rho_0 = m_in_i$ is
the equilibrium mass density (ion mass times ion number density).
The nonlinearities are contained in the convective time
derivative and the parallel spatial derivatives:
\beq
\label{eq:nlin}
\frac{\rmd}{\rmd t} = \frac{\dd}{\dd t} + \vuperp\cdot\vdperp,\quad
\dpar = \frac{\dd}{\dd z} + \frac{\dvBperp}{B_0}\cdot\vdperp.
\eeq
Note that in the case of parallel derivatives, the gradients are always along the exact, perturbed field $\vB = \vB_{0} + \dvBperp$, rather than $\vB_{0}$, because we are assuming that the perturbations are spatially anisotropic $\dpar \ll \dperp$ and $\partial_{z} \sim \dvBperp/B_{0}\cdot\vdperp$.

The scalar field $a = -g\drho/\rho_0$ is the ``buoyancy'', where $\drho/\rho_0$ is the density perturbation and $g = \cs^2/\gamma L_p$ is the acceleration due to gravity, whose expression in terms of the speed of sound $\cs$, the adiabatic exponent $\gamma$, and the pressure-gradient scale length $1/L_p=-\rmd\ln p_0/\rmd x$ is a consequence of the vertical force balance. The Brunt--V\"ais\"al\"a frequency is $N=\cs/\gamma\sqrt{L_pL_s}$, where $1/L_s=-\rmd\ln (p_0/\rho_{0}^{\gamma})/\rmd x$ is the entropy-gradient scale length\footnote{This is the high-$\beta$ form of the effective Brunt--V\"ais\"al\"a frequency of the reduced system; see \apref{app:sMHD} for $\beta\lesssim1$.}. Note that we have chosen to define the Brunt--V\"ais\"al\"a frequency so that $N^{2} > 0$ corresponds to instability, rather than the more conventional $N^{2} < 0$.

As discussed in \secref{sec:context}, precisely the same equations describe the strongly driven fluid dynamics of a $Z$-pinch plasma, with magnetic curvature taking on the role of gravity. In the anisotropic limit $\kperp \gg \kpar$, the $Z$-pinch becomes a ``curved slab'' (see \cite{zhang26,ivanov20,ivanov22,adkins22} for other models using this geometry), and \exsdash{eq:Phi}{eq:a} follow directly from reduced MHD, or from gyrokinetics with either a strong ETG or ITG drive\footnote{For the ITG case, the equations describe a closed-field-line $Z$-pinch with $\kpar R \sim 1$ (\apref{app:yujia_derivation}); for the ETG case, our derivation (\apref{app:toby_derivation}) applies only to the case where $\kpar R \ll 1$, i.e., to a system with curved, open field lines.}; for the ETG case, the mapping is
\beq
\label{eq:a_def}
a \leftrightarrow \frac{2\cs^2}{L_B}\frac{\dT_e}{T_{0e}},\quad
N^2\leftrightarrow\frac{2\cs^2}{L_B L_{T_{e}}},\quad
\cs^2 = \frac{ZT_{0e}}{m_i},
\eeq
where $\dT_e/T_{0e}$ is the electron-temperature perturbation, $1/L_B=-\rmd\ln B_{0}/\rmd x$ and $1/L_{T_{e}}=-\rmd\ln T_{0e}/\rmd x$ are the gradient scale lengths of the magnetic field and the electron temperature, respectively, and $Ze$ is the ion charge. Since $N^{2} \propto 1/L_{T_{e}}$, this parameter assumes the role of the background temperature gradient in the fusion context. We will use the terms ``buoyancy gradient'' and ``temperature gradient'' for the astrophysical and fusion contexts, respectively, to indicate the role of $N^{2}$. We shall frequently use the fusion language to interpret our results, although we stress that our conclusions also apply to a stratified atmosphere without equilibrium curvature. We use the notation ``$\leftrightarrow$'' to provide correspondences between the astrophysical and fusion settings.

In the fusion literature, the system \exsdash{eq:Phi}{eq:a} is perhaps best known as Strauss's reduced MHD equations for ``high-$\beta$'' tokamaks~\cite{strauss77}. As shown in \apref{app:eqns}, they can be derived systematically either from the equations of MHD (e.g.,~\cite{sch09,squire26transport,goedbloed04}) or gyrokinetics (e.g.,~\cite{abel13}) under a set of approximations restricting all dynamics to small-amplitude, anisotropic ($\dperp\gg\dpar$), low-frequency perturbations. Additionally, in gyrokinetics, one must take the usual ``fluid limit'', i.e., assume long wavelengths (to avoid kinetic and finite-Larmor-radius effects) and large collision frequency. Equations \exsdash{eq:Phi}{eq:a} are, in a sense, a universal limit of both gyrokinetics and MHD, inevitably arising when interchange drive and Alfv\'enic field-line bending are retained at leading order while the compressive parallel degree of freedom is asymptotically ordered out, although the subsidiary ordering that achieves this differs between the fusion and atmospheric realisations.

\subsection{Interchange instability and Alfv\'en waves}
\label{sec:lin}
\begin{figure}[t!]
	\centering
	\includegraphics[width=\linewidth]{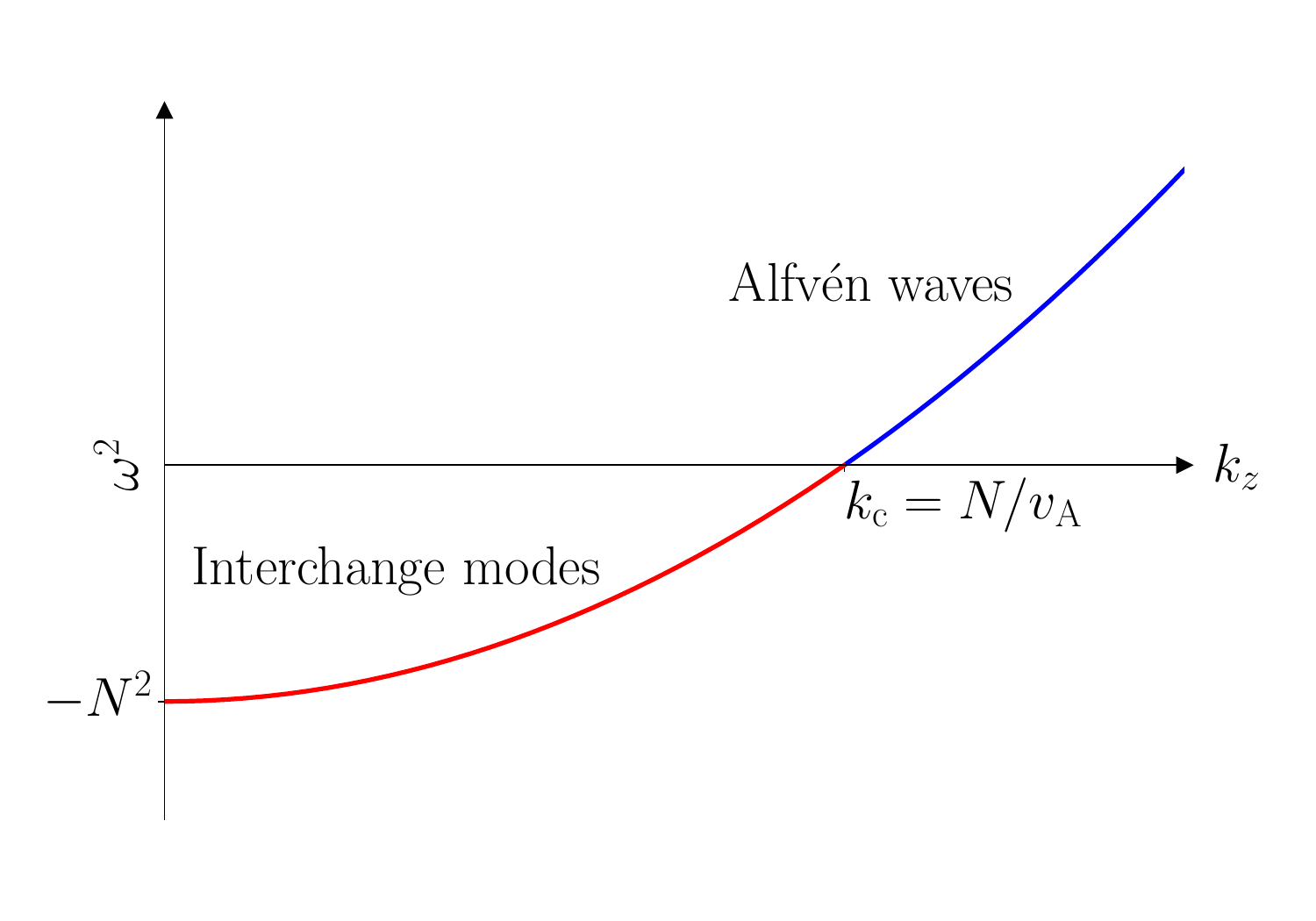}
	\caption{Plot of the dispersion relation \exref{eq:DR_ideal} in the case of unstable stratification $N^{2} > 0$ and $\kperp = k_{y}$. Interchange modes (red branch) have no real frequency and are purely growing, whereas Alfv\'en waves (blue branch) have no growth. The transition occurs at $k_{z} = k_{\rm c}$, defined in \exref{eq:unstab}.}
	\label{fig:dispersion_relation}
\end{figure}

The linear physics of the perturbations described by \exsdash{eq:Phi}{eq:a} is summarised by their simple dispersion relation: the frequency $\omega$ in terms of the wavenumber~$\vk$ is
\beq
\label{eq:DR_ideal}
\omega^2 = k_z^2\vA^2 - N^2\frac{k_y^2}{\kperp^2}.
\eeq
As long as $N^2>0$ (unstable stratification) and
\beq
|k_z| < \frac{N}{\vA} = \sqrt{\frac{\beta_e}{L_{T_{e}} L_B}} \equiv \kc,
\label{eq:unstab}
\eeq
where $\beta_{e} = 8\pi n_{0e}T_{0e}/B_{0}^{2}$, the modes are unstable to convective interchange, opposed at $k_z\neq 0$ by the magnetic tension (line-bending). At $|k_z|>\kc$, this restoring force wins and the modes turn into stable Alfv\'en waves. This is illustrated in \Figref{fig:dispersion_relation}.

In the $Z$-pinch literature, unstable $k_{z} = 0$ modes are also called ``sausage'' modes, and unstable modes with $|k_z|<\kc$ are simply the 3D branch of this same instability. The 3D interchange modes are a type of  ``$m = 1$'' ballooning mode that has been studied extensively \cite{kadomtsev66,freidberg14,shumlak95}.

\subsection{Elsasser fields}

In the stable regime (which, in \secref{sec:subcrit}, will turn out to be interesting in quite an unexpected way), the Alfv\'enic nature
of the linear and nonlinear dynamics is clarified by expressing \exsdash{eq:Phi}{eq:a} in terms of the Elsasser fields,
\beq
\zeta^\pm  = \Phi \pm \Psi, \quad
\vZ^\pm = \vuperp \pm \frac{\dvBperp}{\sqrt{4\pi\rho_0}}
= \vz\times\vdperp\zeta^\pm,
\eeq
as follows:
\bea
\nonumber
\lt(\frac{\dd}{\dd t}\mp \vA\frac{\dd}{\dd z}\rt)\dperp^2\zeta^\pm\\
\label{eq:zeta}  
\qquad + \lt\{\zeta^\mp,\dperp^2\zeta^\pm\rt\}
\pm \lt\{\dd_j\zeta^-,\dd_j\zeta^+\rt\}
= -\frac{\dd a}{\dd y},\\
\frac{\dd a}{\dd t} + \lt\{\frac{\zeta^+ + \zeta^-}{2},a\rt\} =
-N^2\frac{\dd}{\dd y}\frac{\zeta^+ + \zeta^-}{2},
\label{eq:a_zeta}  
\eea
where the bracket nonlinearity is defined for any functions $f$ and $g$ to be
\bea
\lt\{f,g\rt\} = \frac{\partial f}{\partial x}\frac{\partial g}{\partial y} - \frac{\partial f}{\partial y}\frac{\partial g}{\partial x},\nonumber
\eea
and the repeated index $j$ denotes the sum over $j=x,y$. Consequently,
$\lt\{\zeta^\mp,\dots\rt\} = \vZ^\mp\cdot\vdperp$ in \exref{eq:zeta} denotes advection by the counter-propagating wave packet. Thus, the Elsasser perturbations are sourced by buoyancy (in a symmetric fashion), propagate in opposite directions along the mean magnetic field, interact nonlinearly with each other (but not with themselves), and also both advect nonlinearly and source linearly the buoyancy (temperature) perturbations.

\subsection{Energetics}

The system has three quadratic norms (``energies'') that are conserved except for the source terms:
\bea
\label{eq:Zsq}
\frac{\dd}{\dd t}\frac{\lt\la|\vZ^\pm|^2\rt\ra}{2} = \lt\la\zeta^\pm\frac{\dd a}{\dd y}\rt\ra
= \lt\la Z^\pm_x a\rt\ra \equiv\eps^\pm,\\
\frac{\dd}{\dd t}\frac{\lt\la a^2\rt\ra}{2N^2} =
- \lt\la a\frac{\dd\Phi}{\dd y}\rt\ra
= \lt\la u_x a\rt\ra = \frac{\eps^+ + \eps^-}{2} \equiv \eps^{a},
\label{eq:asq}
\eea
where the angle brackets denote volume averages. The first two equations,~\exref{eq:Zsq}, reflect MHD's usual property of conserving both the energy (kinetic plus magnetic) and cross-helicity ($\lt\la\vuperp\cdot\dvBperp\rt\ra$) of the motions (equivalently, the two Elsasser fields interact nonlinearly but do not exchange energy).

Specialising to the fusion context, we can use \exref{eq:a_def} to recast \exref{eq:asq} in terms of temperature perturbations, so the source term in \exref{eq:asq} is proportional to the turbulent heat flux
\beq
\label{eq:Q_def}
Q = n_{0e}\lt\la u_x\dT_e\rt\ra = n_{0e}T_{0e}\frac{L_B}{2\cs^2}\lt\la u_x a\rt\ra, 
\eeq
where $n_{0e}=Zn_{0i}$ is the electron number density. The heat flux is the quantity that one usually wants to know as a function of local equilibrium parameters ($L_{T_{e}}$, $L_B$, $\beta_e$, etc.). In these terms, \exref{eq:asq} is
\beq
\frac{\dd}{\dd t}\frac{1}{2}\lt\la\frac{\dT_e^2}{T_{0e}^2}\rt\ra
= \frac{Q}{n_{0e}T_{0e}L_{T_{e}}}. 
\eeq
This makes it manifest that the temperature gradient is the free-energy source in our system. In addition to its role in plasma confinement for fusion devices, turbulent heat transport---which maps directly to buoyancy transport via the equation of state---plays an important role in the thermal regulation and convective stability of magnetised, stratified astrophysical environments. Examples include stellar magnetoconvection~\cite{rudiger89,kapyla04} and the heating of cool cores by active galactic nuclei in the intracluster medium~\cite{ruszkowski11}.

Since there is a source, there must be sinks to achieve a steady state\footnote{In the quasi-nonlinear saturation scenario (discussed in \secref{sec:steady}), the interchange instability is suppressed by the shear of self-generated zonal flows. However, our periodic boundary conditions constrain the flow shear to vanish in certain places in the domain. In these zero-shear regions, the instability cannot be completely marginalised, leaving a small residual heat flux that must be balanced by small-scale sinks.}. These occur at small scales, both perpendicular and parallel to the mean field, which are formally outside the physical approximations that led to our equations. With the expectation that the precise nature of the dissipation terms will not be important to the system's behaviour on large scales (in particular when it exhibits strong turbulence), we model them by a set of (hyper)diffusivities. In our numerical simulations, these are set to be the same for all fields\footnote{See \apref{app:ddiff} for a discussion of what can happen if that is not the case.} and are included as follows:
\beq
\frac{\dd}{\dd t} \to \frac{\dd}{\dd t} + \nu_\perp(-1)^n\dperp^{2n}
+ \nu_z(-1)^m\frac{\dd^{2m}}{\dd z^{2m}},
\label{eq:diss}
\eeq
where $n$ and $m$ are positive integers. Negative-definite dissipation terms must accordingly be added to the right-hand sides
of~\exsand{eq:Zsq}{eq:asq}. Note that combining those energy budgets results in
\bea
\frac{\dd}{\dd t}\lt(\frac{\lt\la|\vZ^+|^2 + |\vZ^-|^2\rt\ra}{2} - \frac{\lt\la a^2\rt\ra}{N^2}\rt)
= (\text{dissipation}).\nonumber\\[-12pt]
\label{eq:stability}
\eea
For a stably stratified system, where $N^2<0$, \exref{eq:stability} represents a nonlinear-stability theorem: the sum of the quadratic norms of the dynamic fields is bounded. There is no such restriction for $N^2>0$, as Alfv\'enic and buoyancy (temperature) perturbations can grow concurrently without violating~\exref{eq:stability}; moreover, the right-hand side of~\exref{eq:stability} is then not even sign-definite, because dissipating buoyancy perturbations increases the bracketed quantity on the left-hand side. When buoyancy and the magnetic field are dissipated at different rates, this allows even ideally stable modes to grow (see \apref{app:ddiff}).

\subsection{Numerical set-up}
\label{sec:num}

In all the numerical experiments presented below, the model equations~\exsdash{eq:Phi}{eq:a}, with the dissipation terms~\exref{eq:diss}, are solved in a triply periodic box of size $L_x\times L_y \times L_z$ using a pseudospectral method. The time evolution is implemented using a Crank--Nicolson scheme for the linear terms, and an Adams--Bashforth three-step method for the nonlinear terms. The code employed to do this is an extension of the one used in~\cite{adkins23,ivanov20,ivanov22}, modified to the system of equations \exsdash{eq:Phi}{eq:a}. Due to the presence of secondary instabilities requiring $k_x < k_y$ (see \secref{sec:dimits} and \apref{app:2D_sec}), we typically choose $L_x = 3L_y$. The choice of a rectangular box is customary for gyrokinetic simulations with a strong ETG drive, as it is required for unstable ``streamer'' modes to saturate \cite{strintzi07,dorland00,jenko00}.

If not for the presence of the dissipation terms, our equations would be scale-invariant in the direction perpendicular to the mean magnetic field. The box size~$L_y$ is used as the unit of length in the $x$ and $y$ directions. In the field-parallel direction, as we saw in~\exref{eq:unstab}, there is a special scale $\vA/N$, which is used as the unit of length in the $z$ direction. The unit of time is thus $1/N$. Once rescaled in this way, our system has, besides the hyperdiffusivities~\exref{eq:diss}, a sole dimensionless parameter encapsulating all properties of the underlying local equilibrium\footnote{In the quasi-nonlinear saturation scenario (\secref{sec:low}), we find regimes of transport that scale with $L_{x}$, meaning that there is another dimensionless parameter $L_{x}/L_{y}$. However, the behaviour of the system is largely independent of it provided that $L_{x}/L_{y}$ is sufficiently larger than unity for the system to access the 2D Kelvin--Helmholtz secondary instability (see \apref{app:2D_sec}) and generate zonal flows.}: 
\beq
\label{eq:Lambda_def}
\Lambda = \frac{NL_z}{\vA} \leftrightarrow L_z\sqrt{\frac{\beta_e}{L_B L_{T_{e}}}}.
\eeq
Thus, in all that follows, increasing the parallel size of the system will be functionally the same as increasing~$\Lambda$, and, in the fusion context, this is the same as increasing $\beta$, the temperature gradient, or the gradient and curvature of the magnetic field---a felicitous equivalence making the task of analysing the parameter space eminently manageable.

In all our simulations, we keep the resolution parameter $n/L$, where $n$ is the number of (dealiased) Fourier modes and $L$ is the box length, fixed for each dimension. Typically, we use $n_{x} = 255$, $n_{y} = 85$, $L_{x} = 3L_{y}$, and $L_{y} = 1$. We have found these to be reasonable values for which our simulations converged. As our physically meaningful parameter is $L_{z}$ [see \exref{eq:Lambda_def}], we scan in $L_{z}$ and $n_{z}$ while keeping $n_{z}/L_{z}$ fixed, as well as $n_{x}/L_{x} = n_{y}/L_{y} \approx 85$. Changing $\nu_{\perp}$ and $\nu_{z}$, we have found no qualitative difference in the saturated state of our system in 3D provided the hyperdiffusivities remained small enough to allow a turbulent cascade to occur. In simulations where there were cascades, we typically aimed to have an inertial range of at least one decade in wavenumbers; i.e., the dissipative scale must satisfy $k_{\perp,z}^{\rm diss} \gtrsim 10k_{\perp,z}^{\rm o} $, where $ k_{\perp,z}^{\rm o}$ is the wavenumber at the outer scale, perpendicular or parallel to the mean magnetic field. By definition, the dissipative scale is determined by
\bea
\nu_{\perp,z}\lt(k_{\perp,z}^{\rm diss}\rt)^{a_{\perp,z}} \sim \tau_{\rm nl}^{-1}\lt(k_{\perp,z}^{\rm diss}\rt),\quad a_{\perp,z}=2n,\ 2m,
\eea
where $\tau_{\rm nl}^{-1}(k_{\perp,z})$ denotes the nonlinear decorrelation rate at a given wavenumber. Since $\tau_{\rm nl}^{-1}(k_{\perp,z}) > N$ when $k_{\perp,z}$ is in the inertial range, safe values for the dissipation coefficients can be calculated as follows
\bea
\nu_{\perp,z}\lt(10k_{\perp,z}^{\rm o}\rt)^{a_{\perp,z}} \lesssim N < \tau_{\rm nl}^{-1}\lt(10k_{\perp,z}^{\rm o}\rt)\nonumber\\
\hence\nu_{\perp,z} \lesssim N\lt(10k_{\perp,z}^{\rm o}\rt)^{-a_{\perp,z}}. 
\eea
A concerned reader might think that ours is a very modest (by modern standards) inertial range, but our goal is not to calculate spectral scalings precisely: we are primarily interested in heat transport, which is dominated by the outer-scale motions and hence does not require a large inertial range to achieve convergence. For our 2D simulations, we show in \secref{sec:dimits_dissipation} that, while $\nu_{\perp}$ has no qualitative effect on the dynamics (provided there are still unstable modes in the system), the hyperdiffusive exponent has a dramatic effect on the long-term behaviour.

\begin{figure*}[t!]
	\centering
	\includegraphics[width=\linewidth]{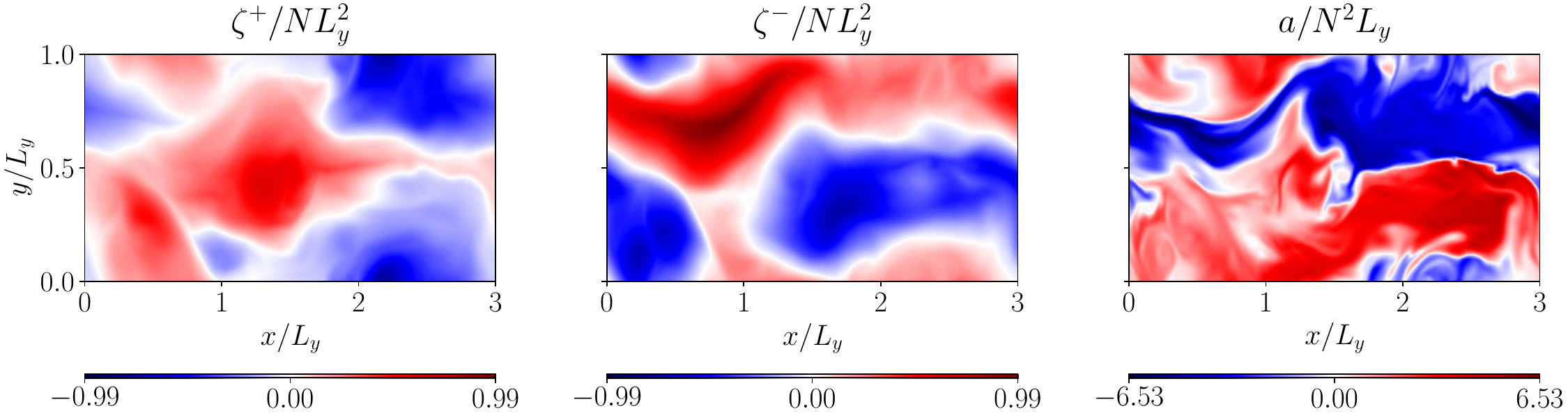}
	\caption{Snapshot of the fields in the saturated, high-transport state, taken from a simulation with $n_{x} = 255$, $n_{y} = 85$, $n_{z} = 511$, $L_{x} = 3$, $L_{y} = 1$, $L_{z} = 20$ (in units of $\vA/N$), $\nu_{\perp} = 1.56\times10^{-8}$, $\nu_{z} = 2\times10^{-6}$, and $n = m = 2$ [see \exref{eq:diss}]. This is a slice taken perpendicular to the mean magnetic field. The characteristic perpendicular scale of all the fields is the box scale $L_{y}$. This is an example of ``balanced'' turbulence, in which $\zeta^{+} \sim \zeta^{-}$.}
	\label{fig:elsasser_fields_balanced}
\end{figure*}

\section{High-transport state: interchange-driven Alfv\'enic turbulence}
\label{sec:high}

As promised in \secref{sec:scenario}, we shall now explore how our system
can saturate in a strongly turbulent state and make predictions of the transport level that such a state will support, i.e., predict the dependence
of the turbulent heat flux \exref{eq:Q_def} on equilibrium parameters. In order to do this, we must first determine the scales, in the perpendicular and parallel directions, into which the unstable system predominantly injects energy and from which this energy is removed by a turbulent cascade.

\subsection{Perpendicular outer scale}
\label{sec:outer}

Since ours are MHD equations, they are scale-invariant in the cross-field direction, except for dissipation terms. Assuming a forward, turbulent cascade of energy---where the ``zeroth law of turbulence'' ensures that small-scale dissipation does not affect the physics at the outer scale---the only plausible perpendicular outer scale is the system's size, $\Lperp$ (see \Figref{fig:elsasser_fields_balanced}).

We note that it is not \textit{a priori} obvious that a saturated state should exist at all. Indeed, the interchange instability \exref{eq:DR_ideal} is fastest at $k_x=0$, but a mode with only $k_{y} \neq 0$ (a ``streamer'') is an exact nonlinear solution of our equations---the nonlinearities~\exref{eq:nlin} always require the participating fields to vary in both $x$ and $y$ directions. It turns out, however, that a pure streamer is
unsustainable in our system: there is a secondary instability that will always break it down in the $x$ direction\footnote{Once this secondary instability breaks up the primary mode and establishes a turbulent cascade, these streamers cannot reform at smaller scales. This is because the interchange growth rate (excluding dissipation), given by \exref{eq:DR_ideal}, does not increase with $\kperp$, whereas for a Kolmogorov-style cascade (for which we provide evidence in \Figref{fig:perpspectra}), the nonlinear rate scales as $\tau_{\rm nl}^{-1} \sim \kperp\uperp \propto \kperp^{2/3}$. Therefore, turbulence always dominates interchange modes in the inertial range ($\kperp\Lperp > 1$).}, provided the box size $L_{x}$ is large enough compared to $L_{y}$, as we anticipated in \secref{sec:num}; note that $\Lperp$ is therefore set by the size of the simulation in the $y$ direction:
\bea
\Lperp = L_{y}.
\eea
The secondary instability arises from the Reynolds stress in~\exref{eq:Phi} and is a variant of the Kelvin--Helmholtz instability, a well-known agent of streamer break-up and saturation in plasma turbulence~\cite{ivanov20,rogers00,strintzi07,jenko06}. We shall discuss it a little more quantitatively in \secref{sec:dimits}, where it will be a key player in producing a nonlinear state dominated by zonal flows; it is derived carefully in \apref{app:2D_sec}. 

\subsection{Parallel outer scale: critical balance}
\label{sec:CB}

While scale invariance pins the perpendicular outer scale at the system size (with the above proviso that $L_x > L_y$), the situation is quite different in the parallel direction. 

As we saw in \secref{sec:lin}, the interchange instability has its largest growth rate for 2D perturbations, $k_z=0$, which do not involve line bending at all and are, therefore, electrostatic ($\Psi = 0$). However, if we, for a moment, imagine a system that is unconstrained in the field-parallel direction, it is clear that a nonlinear, saturated, turbulent state cannot consist of such perturbations. Since all nonlinearities in our system involve shearing and stretching in field-perpendicular directions, there has to exist some means of parallel communication in order for parallel coherence of the turbulent structures to be maintained. In a reduced-MHD system such as ours, this can only be done by parallel-propagating waves (Alfv\'en waves), but, according to~\exref{eq:DR_ideal}, no waves can propagate at $k_z<\kc$. We expect, therefore, that the modes with $k_z < \kc$, destabilised by interchange, will be chopped down to the parallel correlation scale
\beq\label{eq:lpar}
\lpar \sim \kc^{-1} = \frac{\vA}{N},
\eeq
as the perpendicular planes separated by longer parallel distances become causally disconnected. This establishes the parallel outer scale of a possible saturated state. 

We henceforth refer to \exref{eq:lpar} as the ``causality constraint''. It is a standard tenet of fluid, MHD, and plasma turbulence theory that first arose in the astrophysical literature~\cite{sch22,sch09,GS95,GS97,boldyrev05,nazarenko11}; for ITG turbulence in a fusion plasma, it was first used in~\cite{barnes11} and confirmed both numerically~\cite{barnes11,adkins23,nies26,adkins26} and, perhaps, experimentally~\cite{ghim13}. It is usually referred to as the principle of {\em critical balance}---the balance is between the nonlinear decorrelation time and the parallel propagation time:
\beq
\tcorr^{-1} \sim \frac{\uperp}{\lambda} \sim \frac{\vA}{\lpar} \sim N,
\label{eq:CB}
\eeq
where $\lambda$ is the perpendicular correlation scale of the motions. As we argued in \secref{sec:outer}, due to the cross-field scale invariance of our MHD equations, this scale should be the same as the system size: $\lambda\sim\Lperp$. This immediately implies that the typical saturated amplitude of the turbulent motions must be  
\beq
\uperp \sim N\Lperp.
\label{eq:u_sat}
\eeq

\begin{figure}[t!]
	\centering
	\includegraphics[width=\linewidth]{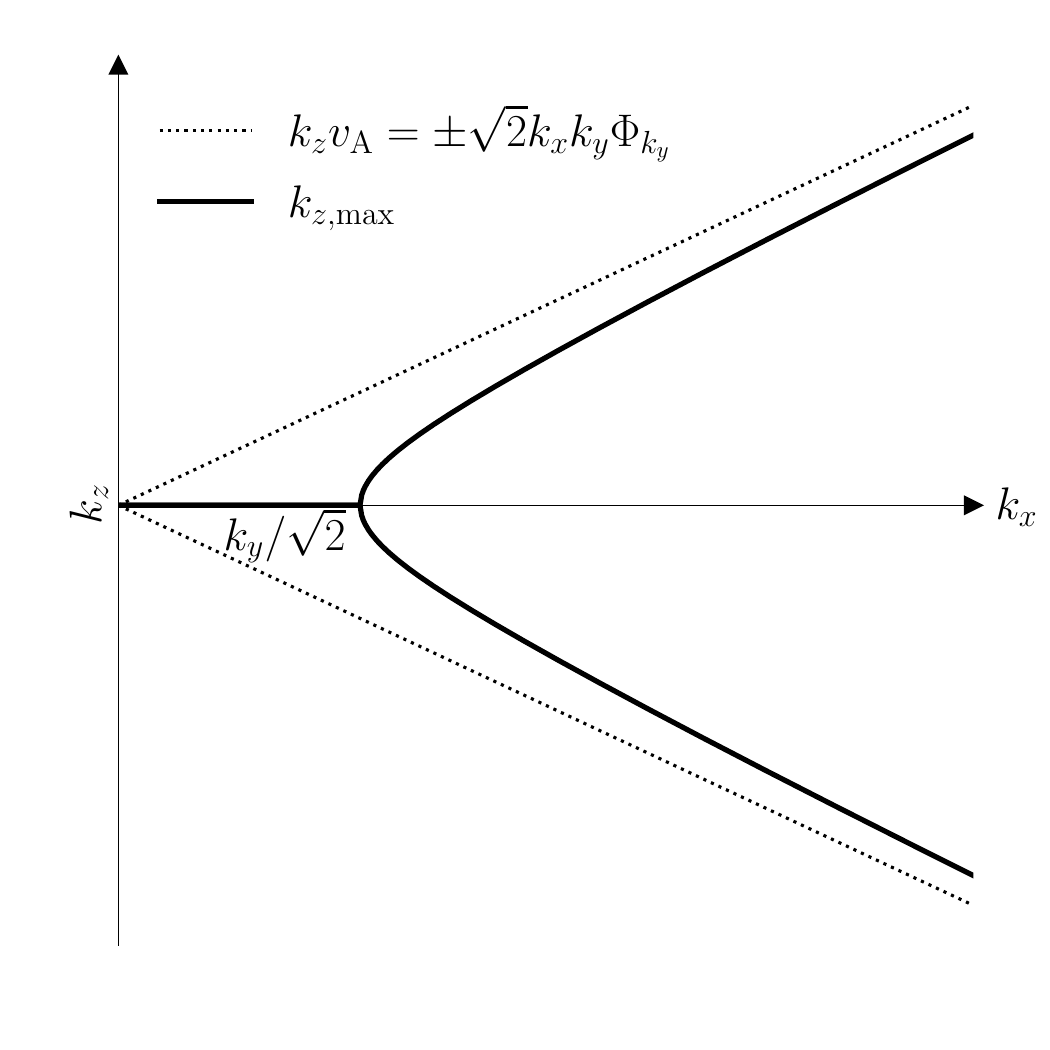}
	\caption{Plot of $k_{z,\mathrm{max}}$ (bold black line) given by~\exref{eq:kzmax} (in the four-wave truncation). We treat $k_{z}$ as a function of $k_{x}$ because $k_{y}$ is a parameter associated with the primary mode. The black dotted lines are the upper stability boundary $k_{z}\vA = \omU = \sqrt{2}k_{x}k_{y}\Phi_{k_{y}}$ [see \exref{eq:sec_SB}], which $k_{z,\mathrm{max}}$ approaches asymptotically.}
	\label{fig:secondarycontour}
\end{figure}

\subsection{3D secondary}
\label{sec:sec3D}

We are able to back up the phenomenological argument of \secref{sec:CB} via a somewhat more quantitative calculation.~Namely, we now show that, in addition to the standard 2D Kelvin--Helmholtz zonal secondary, there exists a 3D electromagnetic secondary instability of the primary interchange mode, which persists up to a parallel wavenumber set by the competition between advection by the primary flow and Alfv\'enic propagation. The relevant dispersion relation is derived in \apref{app:sec_setup}, and its 3D modes are analysed in \apref{app:3D_sec}; here we outline the key ideas.

We restrict our system to four modes: a primary mode (an unstable interchange mode) $\propto e^{ik_{y}y + \gamma_{1}t}$, a zonal-like mode $\propto e^{i\lt(k_{x}x + k_{z}z\rt) + \gamma_{2}t}$, and two ``sidebands'' $\propto e^{i\lt(k_{x}x \pm k_{y}y + k_{z}z\rt) + \gamma_{2}t}$, retaining the possibility of $z$ dependence in the secondary modes. The secondary modes are assumed to have a growth rate much larger than that of the primary, $\gamma_{2} \gg \gamma_{1} = N$, while their amplitudes remain much smaller than that of the primary. Taking the appropriate Fourier components of \exsdash{eq:Phi}{eq:a}, we arrive at a system of linear equations in terms of the amplitude of the primary mode, the wavenumbers $k_{x},\ k_{y},\ k_{z}$, and the secondary growth rate $\gamma_{2}$, neglecting $\gamma_{1}$ in comparison and, therefore, all linear terms---except those associated with parallel propagation. In other words, our formal ordering of timescales is
\beq\label{eq:secCB}
\gamma_{2} \sim \kpar\vA \sim \kperp\uperp \gg N = \gamma_{1},
\eeq
where $\uperp$ is the amplitude of the perpendicular velocity for the primary mode. We find that, within the four-wave truncation and for given $k_{x}$ and $k_{y}$, $\gamma_{2}$ is maximised at $k_{z} = k_{z,\mathrm{max}}$ [see \exref{eq:kzmax_simple}], where
\beq\label{eq:kzmax}
k_{z,\mathrm{max}}^{2}\vA^{2} = \frac{k_{y}^{2}\lt|\Phi_{k_{y}}\rt|^{2}\lt(4k_{x}^{4} - k_{y}^{4}\rt)}{2\lt(k_{x}^{2} + k_{y}^{2}\rt)}.
\eeq
Therefore, in this model, the 3D secondary is more unstable than the 2D one for $k_{x} > k_{y}/\sqrt{2}$ (\Figref{fig:secondarycontour}). Unsurprisingly, $k_{z}\vA$ given by \exref{eq:kzmax} satisfies the critical-balance ordering \exref{eq:secCB} [or \exref{eq:CB}].

Within the four-wave model, the simple physical picture of these dynamics is as follows: suppose that a packet of three Alfv\'en waves (a zonal-like mode and two sidebands) attempts to propagate in a perpendicular sheared flow, with the zonal mode being downstream from the sideband modes. If the propagation of these waves along the magnetic field is slower than their advection by the flow, viz., $k_{z}\vA < k_{\perp}\uperp$, then the zonal magnetic field responsible for the zonal Alfv\'en wave's propagation is advected downstream to act on the sideband-velocity perturbations before its tension acts to restore the initial zonal-velocity perturbation. When the field arrives to act on the sideband modes, it turns out that this tension is destabilising, driving a sideband flow that is then propagated by the primary-mode flow back to the zonal mode and hence driving the instability. The growth of these secondary modes results in flows with shear along, as well as across, the magnetic field, which break the coherence of the primary interchange mode in the $z$ direction while also shearing it in each perpendicular plane. Without the four-wave truncation, tension does not enhance the growth rate in the case of a sinusoidal profile (see \apref{app:wu_connection}); what survives is the condition $k_zv_{\rm A}\lesssim k_\perp u_\perp$ for the secondary perturbations to remain coherent with the primary flow.

It is known that a flow perpendicular to a magnetic field can be Kelvin--Helmholtz unstable at finite $k_z$, until it is stabilised by field-line bending. In particular, \cite{wu03} solved the same linear problem with electron inertia included, and the long-wavelength modes that they found numerically are the counterpart of our 3D secondary\footnote{The main subject of their paper is a different mechanism to ours: the over-reflection and amplification of inertial Alfv\'en waves at a resonant layer of the flow. Such a phenomenon is also present in atmospheric contexts where the resonance involves a gravity wave instead \cite{booker67, lindzen74}.}. What is new here, to our knowledge, is the role of this instability: as a secondary instability of the interchange mode, it transfers energy from the 2D primary directly into Alfv\'enic perturbations with $k_z\vA\lesssim\kperp\uperp$, and so provides a dynamical route to critical balance. In \apref{app:wu_connection}, we solve our secondary instability eigenvalue problem without the four-wave truncation, discuss the merits and shortcomings of the four-wave truncation, and relate our calculation to that of \cite{wu03}. In \apref{app:triads}, we test our theory against the energy transfer out of the primary mode measured in simulations.
\begin{figure*}[t!]
	\centering
	\includegraphics[width=\linewidth]{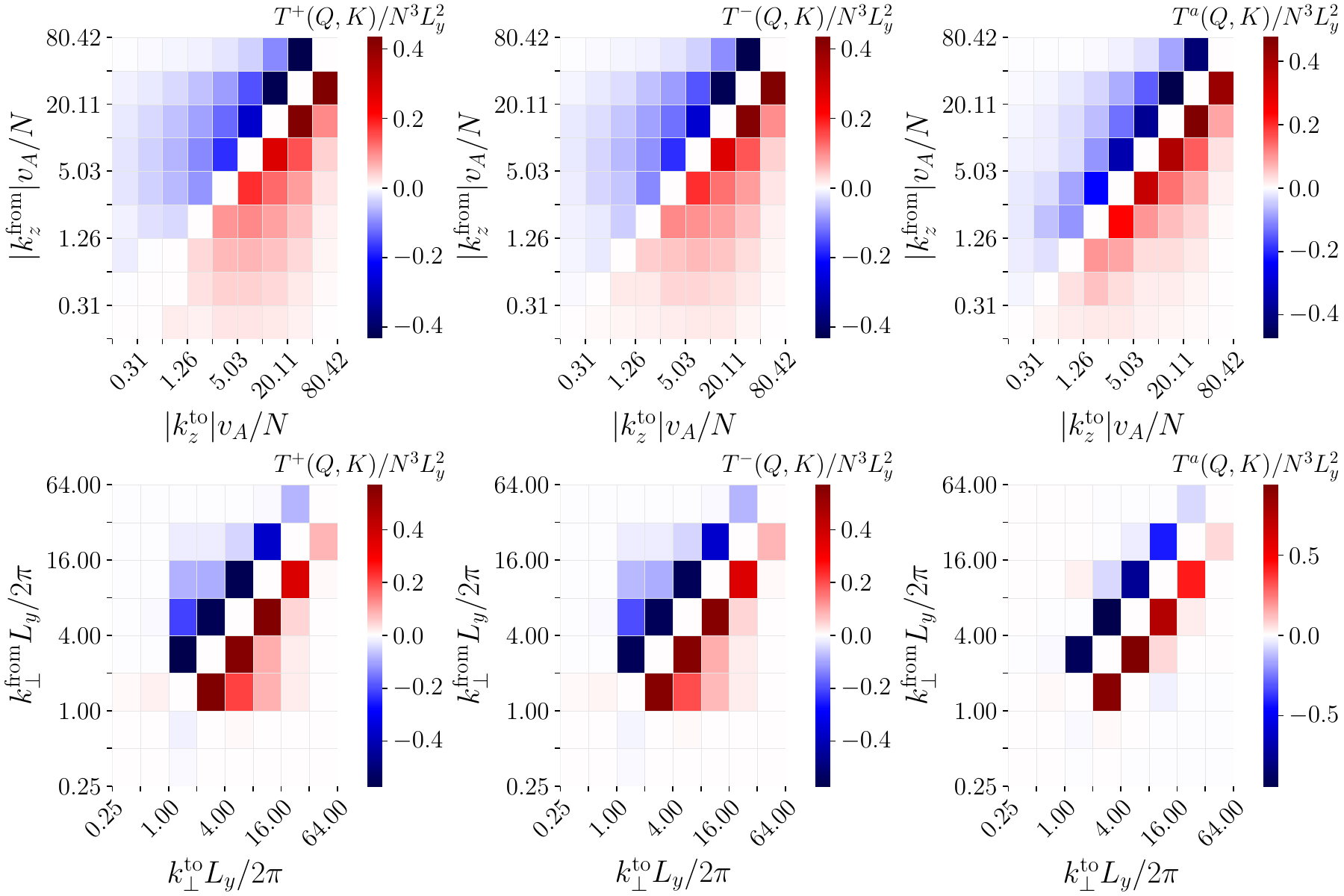}
	\caption{Normalised rates \exref{eq:ElsTransfer_main} of the transfer of the energies \exsand{eq:Zsq}{eq:asq} between modes grouped into~$k_{z}$ (top row) and~$\kperp$ (bottom row) wavenumber shells, going out of modes with $k_{z}^{\mathrm{from}}$ (or $k_\perp^{\rm from}$) and into modes with $k_{z}^{\mathrm{to}}$ (or $k_\perp^{\rm to}$). This figure uses data from the same simulation as shown in \Figref{fig:elsasser_fields_balanced}. The wavenumber shells are logarithmically (base-$2$) spaced, so local interactions appear as energy transfers between nearest-neighbour shells. The shell with boundaries $K$ and $2K$ contains all modes such that $K \leq k_{z}\vA/N < 2K$ (or $K \leq \kperp L_{y}/2\pi < 2K$). In the top row, the smallest shell (with upper boundary $k_{z}\vA/N = 0.31$) contains just 2D modes ($k_{z} = 0$). This convention is used in all of our figures involving $k_{z}$-wavenumber shells. Around $k_{z}^{\mathrm{from}}\vA/N = 1$ in the top row, there is a transition from nonlocal transfer (for which darker coloured shells are not grouped around the diagonal) to local transfer. In the bottom row, energy transfer is local from the outer scale wavenumber $\kperp L_{y}/2\pi \sim 1$ onwards.}
	\label{fig:zplus_transfers}
\end{figure*}

Let us now estimate the primary mode's saturation amplitude. To do this, we balance 
\beq\label{eq:primsecgrowthbalance}
\gamma_{2} \sim \gamma_{1} = N.
\eeq
Although this breaks the assumption \exref{eq:secCB} that the primary mode is quasistationary, in reality the primary mode would be obliterated almost instantly if $\gamma_{2} \gg \gamma_{1}$, and so our result is valid only for a fleeting moment after the threshold \exref{eq:primsecgrowthbalance} is breached, whereupon nonlinear dynamics set in fully. This is standard logic in such secondary-instability calculations \cite{strintzi07,jenko06}. Substituting the expression for $\gamma_{2}$ maximised with respect to $k_{z}$ [$\gamma_{\rm3D,max}$ in \exref{eq:sec3D_max}] into \exref{eq:primsecgrowthbalance}, we find 
\beq\label{eq:Phi_sec_ampl}
\lt|\Phi_{k_{y}}\rt|^{2} \sim \frac{N^{2}\lt(k_{x}^{2}+k_{y}^{2}\rt)}{k_{y}^{6}} \sim \frac{N^{2}}{\kperp^{4}},
\eeq
where the last balance follows from $k_{x}\sim k_{y} \sim \kperp$. Expectedly, \exref{eq:Phi_sec_ampl} is identical to \exref{eq:u_sat} upon substituting $\uperp \sim\kperp\lt|\Phi_{k_{y}}\rt| $. This provides quantitative support for the qualitative arguments made in \secref{sec:CB}. Moreover, we can substitute \exref{eq:Phi_sec_ampl} into \exref{eq:kzmax} to find 
\beq\label{eq:secCB2}
k_{z,\mathrm{max}}^{2}\vA^{2} \sim N^{2} .
\eeq
The four-wave model gives $k_{z}\vA \sim N$, the same scaling as the parallel outer scale \exref{eq:lpar}. It is this scaling, rather than the precise value of $k_{z,\mathrm{max}}$, that we identify with the scale on which the primary mode loses parallel coherence. Thus, the 3D secondary can, in this context, be thought of as the dynamical manifestation of the causality principle underpinning critical balance.

\subsection{MHD cascade}
\label{sec:cascade}
The generation of 3D modes by the secondary instability corresponds to a transfer of Elsasser energy~\exref{eq:Zsq} nonlocally in $k_{z}$, from $k_{z} = 0$ to the outer scale $N/\vA$ [which we deduced from causality arguments \exref{eq:lpar} and via the secondary instability \exref{eq:secCB2}]. At $k_{z} > N/\vA$, Alfv\'en waves can propagate and couple to one another, so we expect local transfer of energy consistent with a constant-flux MHD cascade. This is exactly what happens in our simulations, where the transition from nonlocal to local transfer occurs at $k_{z} \sim N/\vA$. In \apref{app:triads}, we attribute this nonlocal transfer to the secondary instability: the largest single channel out of the box-scale 2D mode has the four-wave secondary geometry, and it deposits energy into 3D modes out to $k_{z}\vA\approx N$, dropping off sharply beyond. In \Figref{fig:zplus_transfers}, we plot the time-averaged transfer rates of the energies \exsand{eq:Zsq}{eq:asq} from wavenumber shell $Q$ to $K$ [see \exsand{eq:ElsTransfers}{eq:aTransfers}]
\bea
T^{\pm}(Q,K) = -\Re\lt[\lt\la\vZ_{K}^{\pm}\cdot\lt(\vZ^{\mp}\cdot\vdperp\rt)\vZ_{Q}^{\pm}\rt\ra\rt], \label{eq:ElsTransfer_main}\\
T^{a}(Q,K) = -\frac{1}{N^{2}}\Re\lt[\lt\la a_{K}\lt(\vuperp\cdot\vdperp\rt)a_{Q}\rt\ra\rt]. \label{eq:aTransfer_main}
\eea
In the top row of \Figref{fig:zplus_transfers}, the shells partition the wavenumber space based on the parallel wavenumber $k_{z}$ of a mode. The transition from nonlocal to local energy transfer occurs where the darker coloured shells start to cluster around the main diagonal (wavenumbers $2.52 < k_{z}\vA/N < 5.03$). In the bottom row, where we instead group the energy transfer rates into $\kperp$ wavenumber shells, we observe local energy transfer (large transfer rates clustered around the main diagonal) for modes at all scales $\kperp \geq 2\pi/L_{y}$. Our four-wave secondary-instability model predicts that $\gamma_{2}$ is maximised when $k_{x} \sim k_{y}$ [see \exsand{eq:kxmax_2D}{eq:sec3D_max} and \Figsand{fig:2D3Dsec_comparison}{fig:secondary_heatmaps}], so local (in $\kperp$) transfer of energy is predicted for the most unstable (box-scale) interchange modes. For smaller-scale modes, the local coupling is consistent with a standard MHD cascade.
\begin{figure*}[t!]
	\centering
	\includegraphics[width=\linewidth]{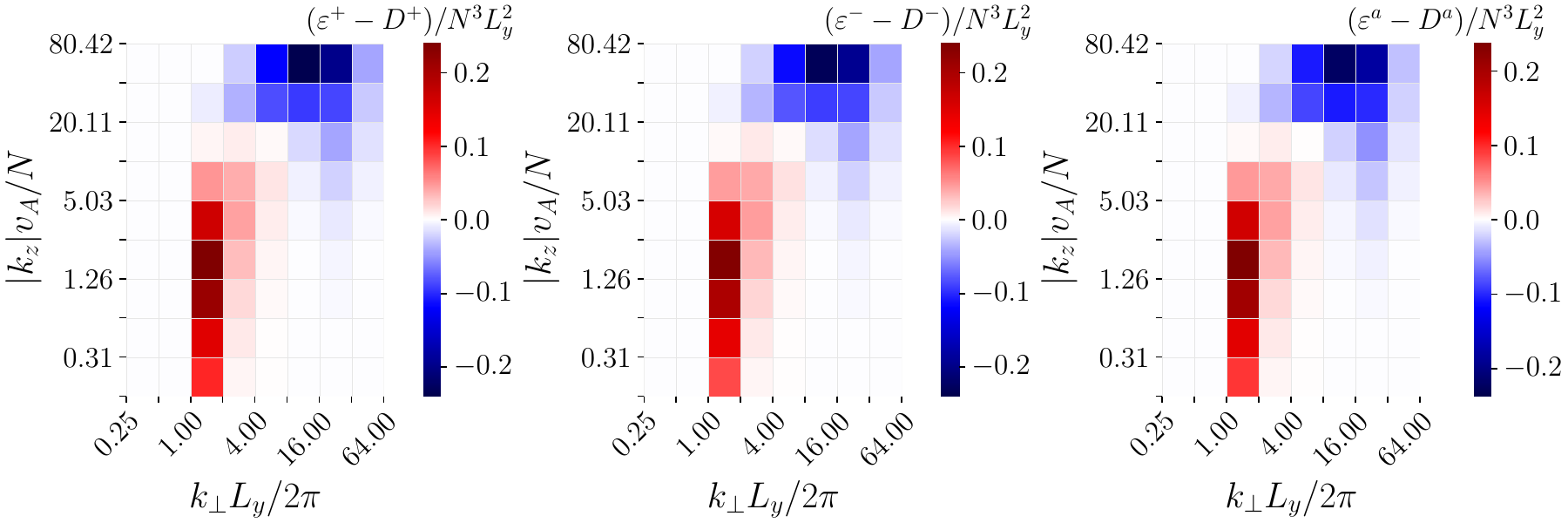}
	\caption{Normalised rates of injection [red, see \exsand{eq:Zsq}{eq:asq}] minus dissipation [blue, see \exsand{eq:Zpm_diss}{eq:a_diss}] for each wavenumber shell, calculated from the same simulation as shown in \Figref{fig:elsasser_fields_balanced}.}
	\label{fig:hf_injection_dissipation_balanced}
\end{figure*}

To complement this analysis, in \Figref{fig:hf_injection_dissipation_balanced}, we show the net rates of energy injection (which is positive in every shell where it is significant), $\eps^{\pm}$ and $\eps^{a}$ in \exsand{eq:Zsq}{eq:asq}, minus their dissipation rates
\bea
D^{\pm} = \nu_{\perp}\la|\dperp^{n}\vZ^{\pm}|^{2}\ra + \nu_{z}\left\la\bigg|\frac{\dd^{m}\vZ^{\pm}}{\dd z^{m}}\bigg|^{2}\right\ra,\label{eq:Zpm_diss}\\
D^{a} = \frac{1}{N^{2}}\lt(\nu_{\perp}\la|\dperp^{n}a|^{2}\ra + \nu_{z}\left\la\bigg|\frac{\dd^{m}a}{\dd z^{m}}\bigg|^{2}\right\ra\rt).\label{eq:a_diss}
\eea
In the perpendicular direction, the dominant energy injection is into the box-scale modes $\kperp\Lperp/2\pi \sim 1$, as anticipated in \secref{sec:outer}. In the parallel direction, the largest injection is into the wavenumbers that are just around the stability threshold \exref{eq:unstab}, $k_{z} \sim N/\vA$, which, as we anticipated in \secsand{sec:CB}{sec:sec3D}, corresponds to the parallel scale to which the most unstable modes should be chopped up by the causality constraint imposed by critical balance (equivalently, by the 3D secondary).

Notably, \Figref{fig:hf_injection_dissipation_balanced} shows that a significant amount of energy is injected from the background gradient directly into linearly stable modes with $|k_{z}| > N/\vA$, just above the threshold~\exref{eq:unstab}. This is the first indication of the subcritical energy injection that we study in \secref{sec:subcrit}.\footnote{In \apref{app:ddiff}, we give two linear examples of how ideally stable modes can extract energy from the gradient: heat diffusing relative to the field lines (the tDDI) or the field lines slipping relative to the heat (the mDDI).} Although the saturated energy budget is thus not dominated by a sequential transfer from the 2D primary into 3D fluctuations, the secondary instability remains dynamically important as a leading coherent drain of energy from the 2D modes. \apref{app:triads} shows that its four-wave geometry is the largest individual transfer channel out of the box-scale primary.

\begin{figure}[t!]
	\centering
	\includegraphics[width=\linewidth]{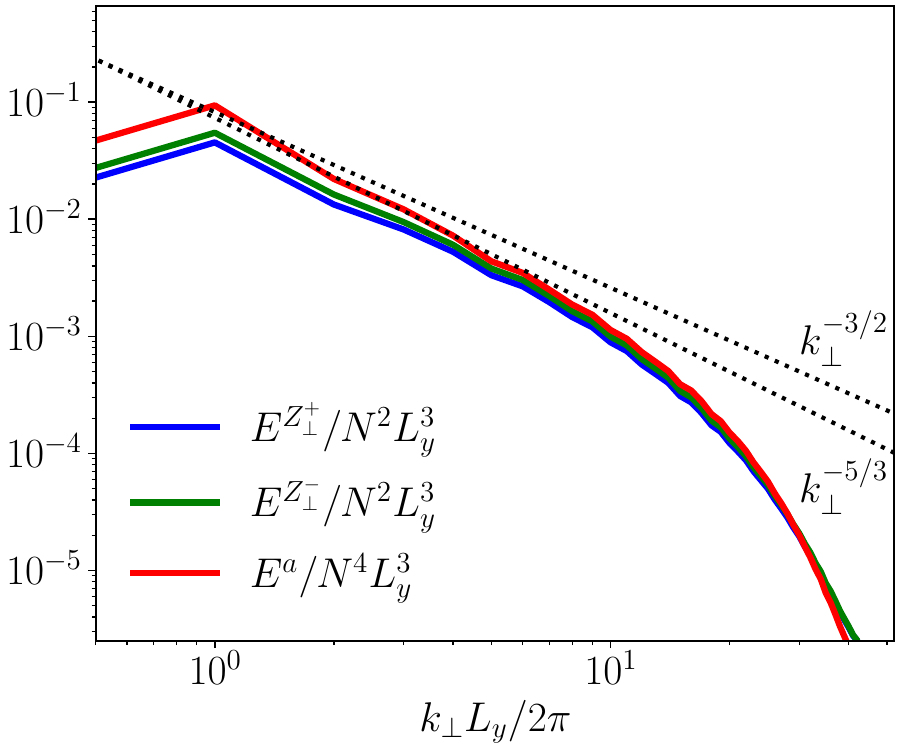}
	\caption{Perpendicular spectra of the fields $\vZ^{+}$ (blue), $\vZ^{-}$ (green), and $a$ (red), normalised as indicated in the legend, for the same simulation as shown in \Figref{fig:elsasser_fields_balanced}. The inertial-range slopes that appear in the theories of MHD turbulence are given for reference.}
	\label{fig:perpspectra}
\end{figure}

\Figref{fig:hf_injection_dissipation_balanced} shows that the locations of greatest injection (with $|k_{z}|\vA \approx 2N$) and dissipation ($|k_{z}|\vA \approx 60N$) are reasonably well separated, given the modest resolution of our simulations. The energy-transfer plots in \Figref{fig:zplus_transfers} show that this gap is bridged by a local cascade, as expected for an MHD-turbulent system. The theory of such a cascade is well developed and well known (see \cite{sch22} for a review). While certain aspects of it remain under discussion, e.g., the precise scaling of the spectra in the inertial range, these are not our concern here, as we are ultimately interested in heat transport, which is dominated by the outer-scale motions---dynamics adequately captured by the resolution in our simulations. In \Figref{fig:perpspectra}, the perpendicular wavenumber spectra of all three fields in a representative run are provided for the reader's reassurance---they display behaviour consistent with a dissipation-arrested inertial range (with an approximately Kolmogorov slope), commonly seen in MHD (or indeed hydrodynamic) turbulence. Note that, in the inertial range, the buoyancy field is advected ``passively'' by the velocity field associated with the Alfv\'enic motions [see \exsand{eq:a}{eq:a_zeta}], which is why its spectrum in \Figref{fig:perpspectra} has the same slope as the spectra of the Elsasser fields.

The two Elsasser fields have essentially
the same amplitude in \Figref{fig:perpspectra}. To explain this, note that energy is extracted by our system from the background gradient into the buoyancy field $a$, as per \exref{eq:asq}, and thence injected into the Alfv\'en waves via the buoyancy force, as per \exref{eq:Zsq}---a fairly complicated process dynamically, involving the interchange instability (\secref{sec:lin}), the 3D secondary (\secref{sec:sec3D}), and direct injection into linearly stable 3D modes (\Figref{fig:hf_injection_dissipation_balanced}) acting in concert. For the turbulent cascade, however, the important feature of this process is that the two Elsasser fields are ``forced'' in the same way [see \exref{eq:zeta}]---a symmetry that produces a ``balanced'' Alfv\'enic turbulence, sparing us the need to be concerned with an imbalanced cascade, which is a much less well-understood phenomenon than its balanced counterpart (both in the inertial range and at the outer scale) \cite{sch22}. This symmetry will be broken in an interesting way in the subcritical regime discovered in \secref{sec:subcrit}.

\subsection{Electromagnetic interchange transport}
\label{sec:QB}

Now that we understand how, and where, energy is injected into our turbulence by the interchange drive, we have the justification for a very simple, essentially dimensional, derivation of the turbulent heat flux~\exref{eq:Q_def}.

Generically, the Fickian (diffusive) heat flux in a turbulent system is
\beq
\label{eq:Q_Dturb}
Q \sim \frac{nTD}{L_T},
\eeq
where the turbulent heat diffusivity is
\beq
D \sim \uperp^2\tcorr,
\label{eq:Dturb}
\eeq
and $\tcorr$ is the decorrelation time of the turbulent motions at the outer scale. The decorrelation is due to nonlinearity, and so $\tcorr$ is the nonlinear-interaction, or ``eddy-turnover'', time, which, according to~\exref{eq:CB}, is the same as the Brunt--V\"ais\"al\"a time. Using this, and the estimate~\exref{eq:u_sat} for the saturated velocities, in~\exref{eq:Dturb}, 
we have
\beq\label{eq:heatdiffusivity}
D \sim N\Lperp^2.
\eeq
Therefore, the heat flux~\exref{eq:Q_Dturb} is\footnote{Note that this scaling is independent of~$B_0$ (equivalently, of~$\beta$) and of~$L_z$---such a situation is, in fact, worse (in terms of the magnetic field's ability to confine the plasma) than what is referred to as ``Bohm transport'', where $Q$ scales with $B_{0}^{-1}$. To explain why $\QB$ is independent of $B_{0}$, we note that the number of flux tubes able to undergo interchange motions scales with~$B_{0}$, while the volume of plasma in each flux tube scales with~$B_{0}^{-1}$, so changing $B_{0}$ has no effect on 2D dynamics (interestingly, radial transport in highly collisional scrape-off layers for some devices---JET and Alcator C-Mod---has been observed to not scale with the toroidal magnetic field strength \cite{Counsell99}). The magnetic field's inability to confine plasma in our case is in contrast to the ``gyro-Bohm'' scaling of transport, which is the standard in electrostatic plasmas described by gyrokinetics and believed to be the prevailing type of transport in tokamak (and stellarator) cores. There, the cross-field scale invariance is broken by the finiteness of the particles' Larmor radii, whereas the parallel direction, at least in the limit $\beta\to 0$, is scale-invariant, leading to transport scalings independent of~$\Lperp$ but dependent on~$L_z$~\cite{barnes11,adkins23,ivanov25,nies26,adkins26,dimits00,adkins22}.}
\beq
Q \sim \frac{nTN\Lperp^2}{L_T} \equiv \QB \leftrightarrow nT\cs\frac{\Lperp^2}{L_B^{1/2}L_T^{3/2}}.
\label{eq:QB}
\eeq

This scaling of the heat flux, implying stiff transport ($Q$ rises faster than linearly with $L_T^{-1}$), is a consequence of the system's ability to saturate in an MHD-turbulent state. Nonetheless, the result depends only on the assumption that the dynamics at the outer scale dominate the energetics, and that the turbulence provides a forward channel to carry this energy to small scales where it is dissipated. The dimensional scaling itself is agnostic to the spectral details of the underlying MHD cascade; indeed, one can obtain the same result directly from~\exref{eq:Q_def}, where the typical fluctuation amplitudes $u_x$ and $a$ follow from balancing the nonlinearities and the injection terms in~\exsand{eq:a}{eq:Phi}:
\bea
\vuperp\cdot\vdperp a \sim N^2u_x &\hence a \sim N^2\Lperp,\label{eq:ascaling1}\\
\vuperp\cdot\vdperp\dperp^2\Phi \sim \frac{\dd a}{\dd y} &\hence 
\uperp^2 \sim a\Lperp \sim N^2\Lperp^2,\label{eq:uperpscaling1}
\eea
whence, after substitution into \exref{eq:Q_def}, \exref{eq:QB} immediately follows. While the magnetic-field perturbations do not need to be explicitly invoked, the only way our system can accommodate a forward throughput of energy is via an Alfv\'enic MHD cascade, and so the physical considerations establishing this cascade (where $\vuperp/\vA\sim\dvBperp/B_0$) underpin the legitimacy of the whole argument.

\begin{figure}[t!]
	\centering
	\includegraphics[width=\linewidth]{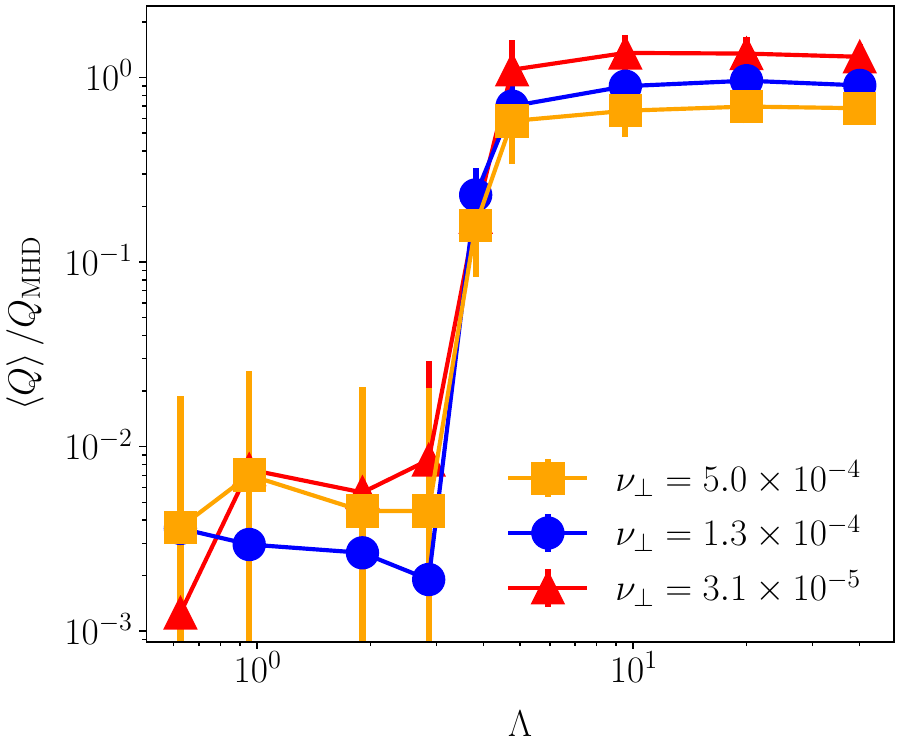}
	\caption{Dependence of the (box-averaged) heat flux~$Q$, given by~\exref{eq:Q_def}, normalised to the MHD scaling $\QB$ [see \exref{eq:QB}], on the parameter $\Lambda$ [defined in \exref{eq:Lambda_def}], for different values of the perpendicular diffusivity [see~\exref{eq:diss}]. The angle brackets denote a time average in the saturated state. Parallel dissipation was set to 0 for this scan, and the form of the perpendicular dissipation was regular viscosity [$n = 1$ in \exref{eq:diss}].}
	\label{fig:parboxscan}
\end{figure}

Numerical simulations confirm the soundness of these considerations: \Figref{fig:parboxscan} shows~$Q$, computed according to its definition~\exref{eq:Q_def} and normalised by the MHD scaling~\exref{eq:QB}, plotted against the sole dimensionless parameter~\exref{eq:Lambda_def}.
It is clear that $Q/\QB$ manifestly does not depend on~$\Lambda$---but only above an order-unity critical value, $\Lambda_{\rm c} \approx 4$ (in fusion parlance, this is close to the ideal MHD ballooning limit $\Lambda = 2\pi$), below which there is a sharp transition to much lower transport. Physically, this threshold represents a critical $\Lambda$ above which the immense fluxes would rapidly degrade the driving buoyancy (or temperature) gradient; a real system cannot be maintained above this critical value without a prohibitively large source of input power to balance the losses. In practice, astrophysical and fusion plasmas will tend to self-organise to be near $\Lambda_{\rm c}$ or below it. We note, however, that the inclusion of kinetic physics might soften this sharp transition to high fluxes, potentially decreasing $\Lambda$ achievable for a given power balance\footnote{~For instance, in gyrokinetic simulations of ITG-dominated turbulence in the W7-X stellarator, transport is observed to increase monotonically with $\beta$, rather than transitioning abruptly \cite{mulholland23,mulholland25}. This softening occurs because subdominant kinetic ballooning modes (KBMs) increasingly erode zonal flows as $\beta$ rises. The fluxes ramp up continuously until $\beta$ reaches the kinetic ballooning limit---which is itself lower than the ideal MHD ballooning limit---at which point saturation is lost entirely.}.

While the critical value of $\Lambda$ is consistent for different values of $\nu_{\perp}$, the dependence of the low-transport state on dissipation physics is quite complicated, as we are about to see.

\section{Low-transport state: quasi-nonlinear saturation}
\label{sec:low}

\subsection{Electrostatic Dimits state}
\label{sec:dimits}
\begin{figure*}[t!]
	\centering
	\includegraphics[width=\linewidth]{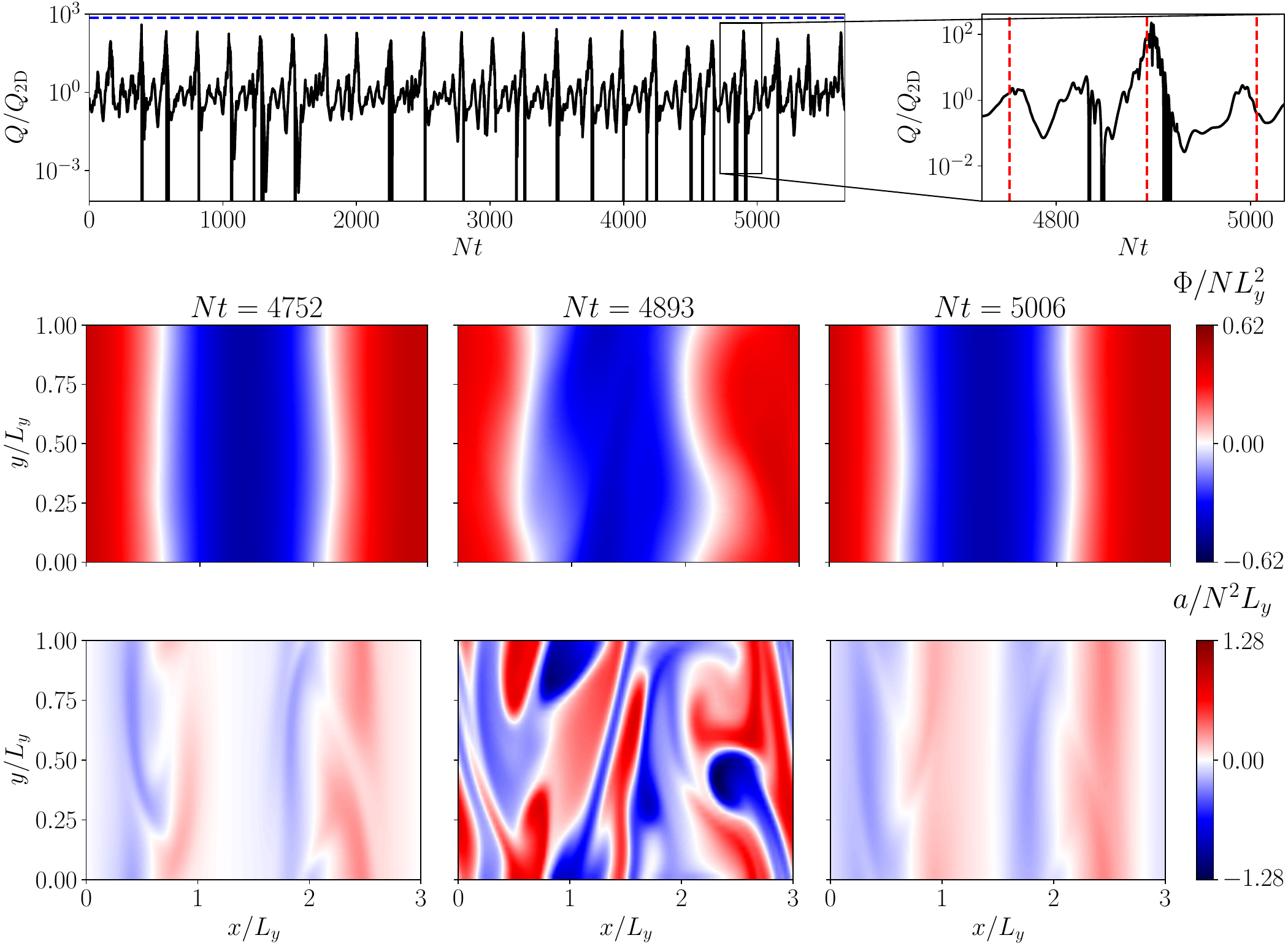}
	\caption{Top row: a time trace of the heat flux, $Q$, normalised to the estimate $Q_{2\mathrm{D}}$ \exref{eq:heatflux2D}. The horizontal blue dashed line corresponds to $Q = \QB$, given by \exref{eq:QB}. Inset: a magnification of the time period when a turbulent burst occurs. The three vertical, red dashed lines correspond to the three times: $Nt = 4752$, $Nt = 4893$, and $Nt = 5006$, for which the snapshots are shown in the middle and bottom rows. Middle row: snapshots of $\Phi/NL_{y}^{2}$, demonstrating zonally dominated, quasi-nonlinear saturation of the system at $Nt = 4752$ and $Nt = 5006$. There is a weakening of the zonal structure during the turbulent burst at $Nt = 4893$. Bottom row: snapshots of $a/N^{2}L_{y}$ taken at the same times, showing the buoyancy (temperature) ``staircase'' during the quiescent periods, and a burst of interchange turbulence at $Nt = 4893$, when $Q \sim \QB$. This 2D simulation had the parameters $n_{x} = 107$, $n_{y} = 35$, $L_{x} = 3$, $L_{y} = 1$, and $\nu_{\perp} = 1.4\times10^{-3}$ with $n = 1$ (Laplacian viscosity).}
	\label{fig:hf_over_burst}
\end{figure*}
The transition to low transport occurs when the parallel size of the system (in relative terms encoded by the parameter~$\Lambda$) becomes so small that there are no unstable modes left except the 2D ($k_z=0$) interchanges [quantitatively, it occurs somewhat below this point: at $\Lambda_{\rm c}\approx4$ in \Figref{fig:parboxscan}, rather than at $\Lambda=2\pi$ suggested by \exref{eq:unstab}]. The causal coherence of these 2D motions is no longer a problem in such a ``shallow'' box, as Alfv\'enic communication is effectively instantaneous across it, in comparison with the typical interchange rate~$N$. Consequently, critical balance \exref{eq:secCB2} cannot be satisfied, so the 3D secondary instability no longer plays a part in the dynamics. The system is now essentially both 2D and electrostatic (hydrodynamic), meaning that it must find an alternative route to saturation. In this regime, it chooses a quasi-nonlinear saturation scenario (discussed in general terms in \secref{sec:scenario}), very similar qualitatively to what happens in the low-transport ``Dimits'' state of the curvature-driven ITG instability analysed in~\cite{ivanov20}.

\begin{figure}[t!]
	\centering
	\includegraphics[width=\linewidth]{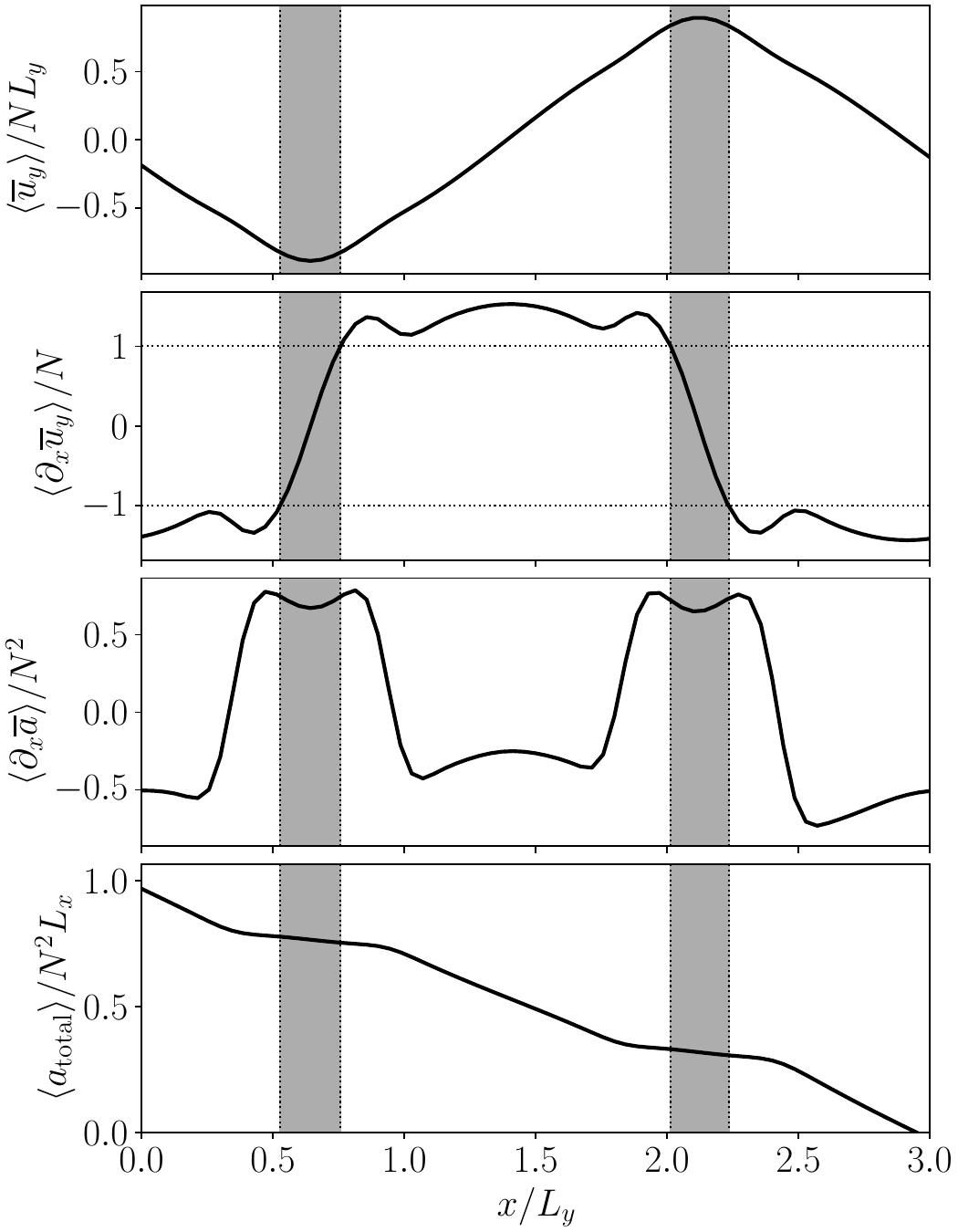}
	\caption{Time-averaged (over a small portion $\sim 0.1$ of the quiescent period) radial profiles of (top) the zonal flow $\zuy$, (second row) the zonal shear rate $\partial_{x}\zuy$, (third row) the zonal perturbed buoyancy (temperature) gradient $\partial_{x}\overline{a}$, and (bottom) the total buoyancy (temperature) $a_{\rm total} = a_{0} + a$, calculated relative to its value at the edge of the domain. The shaded grey regions correspond to $|\partial_{x}\zuy| \leq N$, and so indicate regions of low shear and buoyancy (temperature) flattening. These plots are for a 2D simulation with parameters $n_{x} = 71$, $n_{y} = 23$, $L_{x} = 3$, $L_{y} = 1$, and $\nu_{\perp} = 2.8\times10^{-3}$ with $n = 1$ (Laplacian viscosity).}
	\label{fig:zonal_profiles_staircase}
\end{figure}

In this state, the primary interchange modes are broken up by the 2D Kelvin--Helmholtz secondary instability, derived in \apref{app:2D_sec}. The resulting nonlinear state develops a Reynolds stress that effectively acts as a negative viscosity (a common occurrence in 2D fluid systems, e.g., \cite{kraichnan76,gama94}), giving rise to a mean, quasi-stationary pattern of zonal flows (see the middle row, left and right snapshots in \Figref{fig:hf_over_burst}) whose shear saturates at a level sufficient to suppress the interchange instability. This occurs everywhere except in the regions where the zonal flows change direction and, therefore, have zero shear (such regions are unavoidable in a periodic system). Unstable modes, localised to these regions (hereafter called ``convection zones''), drive turbulence, which saturates by flattening the local temperature gradient and rendering the unstable mode marginal. Just as the flow shear must have positive and negative regions in a periodic box, so too must the zonal buoyancy (temperature) gradient. Consequently, the total buoyancy (temperature) gradient---consisting of the sum of the zonal and background gradients---is flattened in regions of zero shear and steepened elsewhere. The overall buoyancy (temperature) profile thus acquires a characteristic ``staircase'' shape that is a familiar occurrence in tokamak turbulence~\cite{dif10,dif15,dif17,villard13,villard14,rath16}. This situation is illustrated in \Figref{fig:zonal_profiles_staircase}.

Having scanned in the perpendicular aspect ratio $L_{x}/L_{y}$, we have observed in these simulations that the spatial scale of the saturated zonal flow---and the physical mechanism selecting it---depends crucially on the form of the dissipation, as the system can either fall into a bursty cycle or a quiescent steady state. To understand these distinct saturation scenarios, let us consider the zonally averaged stream function
\beq
\zPhi(x) = \frac{1}{L_{y}L_{z}}\int \!\!\! \int\Phi(x,y,z)\rmd y\rmd z,
\eeq
whose dynamics are set by the zonal average of \exref{eq:Phi}:
\beq
\frac{\partial}{\partial t}\frac{\partial^{2}\zPhi}{\partial x^{2}} =\frac{\partial^{2}}{\partial x^{2}}\overline{\frac{\partial\Phi}{\partial y}\frac{\partial\Phi}{\partial x}} - \nu_{\perp}(-1)^{n}\frac{\partial^{2(n+1)}\zPhi}{\partial x^{2(n+1)}},\label{eq:zonalvort}
\eeq
where we have included the dissipation \exref{eq:diss} explicitly. Integrating \exref{eq:zonalvort} in $x$ and setting the integration constant to zero due to spatial periodicity, we find the evolution equation for the zonal flow $\zuy = \partial\zPhi/\partial x$:
\beq
\frac{\partial\zuy}{\partial t} = -\frac{\partial}{\partial x}\lt(\Pit + \Pid\rt),
\eeq
where $\Pit = \overline{u_{x}u_{y}}$ and $\Pid = \nu_{\perp}(-1)^{n}\dd_{x}^{2n-1}\zuy$ are, respectively, the turbulent and dissipative (viscous) stresses---radial fluxes of ($y$-directed) momentum. Integrating once more, we have
\beq
\frac{\partial\zPhi}{\partial t} = -\lt(\Pit + \Pid\rt),\label{eq:zonalPhi}
\eeq
where the integration constant, corresponding to the total momentum flux $\Pi = (1/L_{x})\int_{0}^{L_{x}}\Pit\rmd x$, vanishes due to up-down symmetry (inherited from gyrokinetics \cite[Transformation I]{parra11}). For our system, this symmetry consists in the transformation
\beq
(x,y,z,\Phi,\Psi,a)\rightarrow(-x,y,-z,-\Phi,\Psi,-a), \label{eq:updownsym}
\eeq
which leaves our equations invariant and takes $\Pit \rightarrow -\Pit$, so its average, $\Pi$, should vanish in a statistical sense (assuming ergodicity).

Consider \exref{eq:zonalPhi} in the shear zones, where turbulence is suppressed, so $\Pit \approx 0$ and we have
\beq
\frac{\partial\zPhi}{\partial t} \approx -\Pid = \nu_{\perp}(-1)^{n+1}\frac{\partial^{2n}\zPhi}{\partial x^{2n}}.\label{eq:zPhi_decay}
\eeq
In the case of Laplacian viscosity ($n = 1$), the right-hand side of this equation is proportional to the velocity shear $\dd_{x}^{2}\zPhi = \dd_{x}\zuy \neq 0$. However, periodicity prohibits solutions with constant shear across the box. It is then manifest in \exref{eq:zPhi_decay} that the zonal flow will decay viscously. In contrast, for hyperviscous dissipation ($n\geq 2$), \exref{eq:zPhi_decay} can have steady-state solutions with non-zero shear around certain locations in $x$, namely $\zPhi \propto (x - x_{0})^{j}$ with $2 \leq j \leq 2n-2$ ($\zuy$ must be odd as it changes sign in the shear zones, implying that $\zPhi$ is even) for some $0 \leq x_{0} \leq L_{x}$. These two cases lead to two distinct saturation scenarios, which we now discuss.

\subsection{Bursty state}
\label{sec:bursty}
\begin{figure}[t!]
	\centering
	\includegraphics[width=\linewidth]{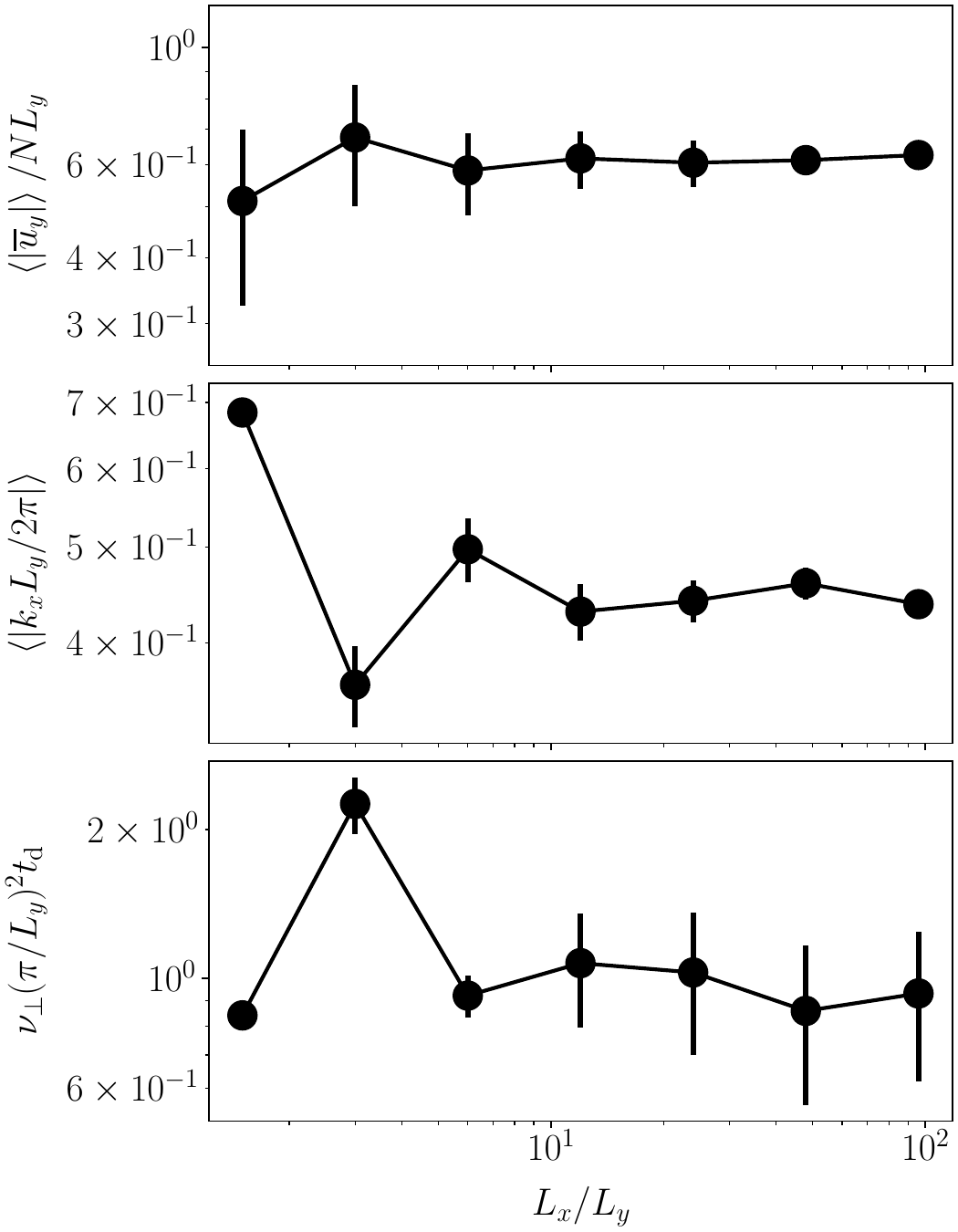}
	\caption{Scalings with the aspect ratio $L_{x}/L_{y}$ of the normalised zonal flow velocity (top), the characteristic wavenumber of the zonal flow (middle), and the time between bursts $\td$ normalised to the viscous decay time for a zonal flow with~$k_{x}=\pi/L_{y}$ (bottom). The characteristic wavenumber was calculated by time-averaging~$\big(\int k_{x}^{2}|\zuy|^{2}dk_{x}/\int|\zuy|^{2}dk_{x}\big)^{1/2}$. This scan was from $L_{x} = 1.5$ and $n_{x} = 53$ up to $L_{x} = 96$ and $n_{x} = 3455$, while keeping the following parameters constant: $L_{y} = 1$, $n_{y}=35$, and~$\nu_{\perp} = 1.4\times 10^{-3}$ with $n=1$ (Laplacian viscosity).}
	\label{fig:LxLyscan_n1}
\end{figure}
\begin{figure}[t!]
	\centering
	\includegraphics[width=\linewidth]{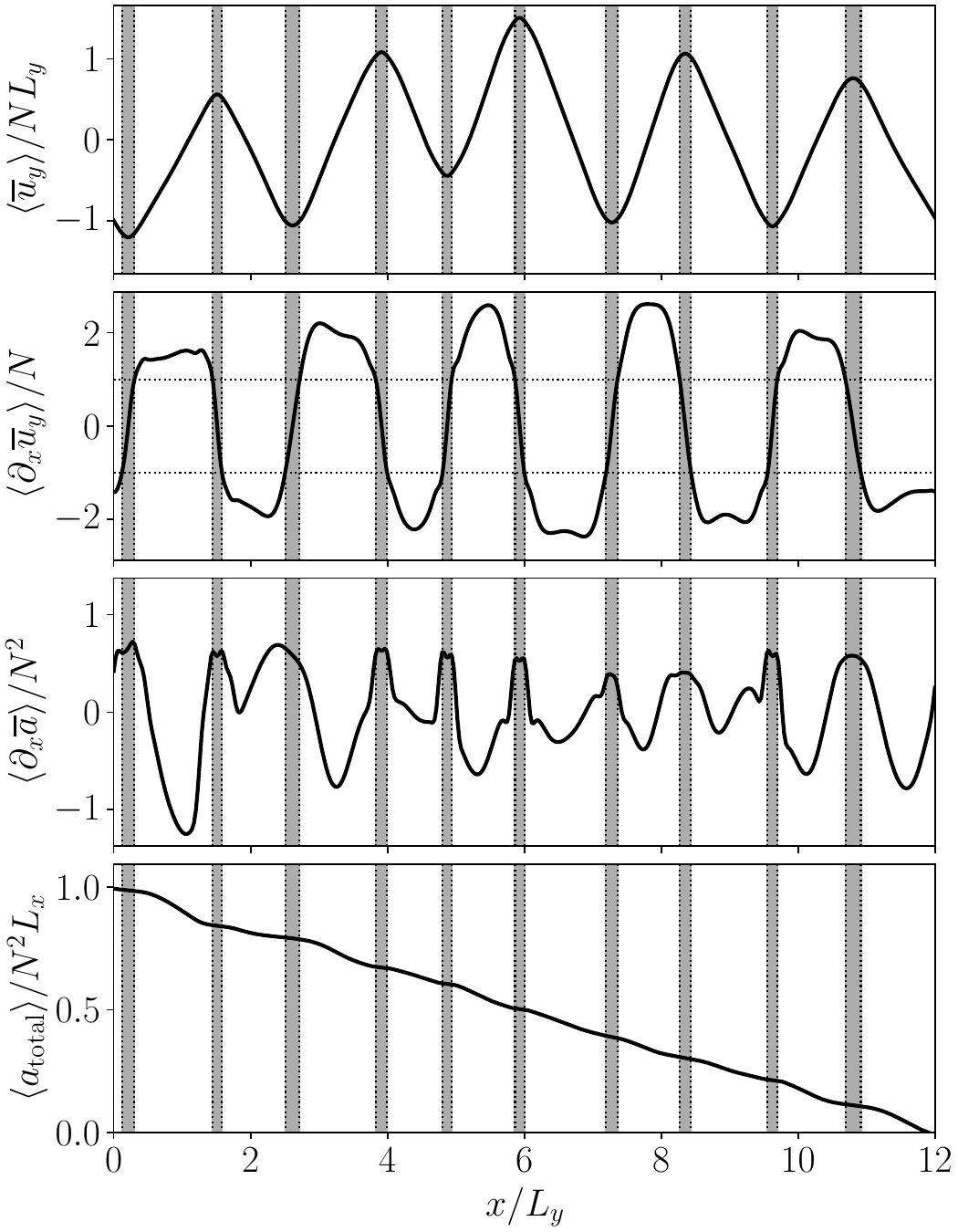}
	\caption{The same type of plots as \Figref{fig:zonal_profiles_staircase}, generated from a snapshot from the simulation with $L_{x}/L_{y} = 12$ in \Figref{fig:LxLyscan_n1}. This simulation had $L_{x} = 12$ and $n_{x} = 431$.}
	\label{fig:zonal_profiles_staircase_LxLy12}
\end{figure}

Consider the case of $n = 1$. Since, according to \exref{eq:zPhi_decay}, the zonal flow and, therefore, its shear that suppressed the interchange instability, must decay, the system evolves through a sequence of such decay periods followed by turbulent bursts, which lead to restoration of the zonal flows. This is the famous ``predator--prey'' cycle, analogous to that found in \cite{ivanov20} and in many previous papers (see, e.g., \cite{diamond05,kobayashi12} and references therein). The instance of it presented here may well be the simplest example of such behaviour. The system's bursty time evolution is presented in \Figref{fig:hf_over_burst} and the profiles of the zonal fields achieved during the inter-burst periods in \Figref{fig:zonal_profiles_staircase}. The shear is nearly constant in the shear zones, and its magnitude is comparable to the growth rate of the interchange instability
\beq
\frac{\partial\zuy}{\partial x} \approx N,\label{eq:quench_rule}
\eeq
as required in order to achieve suppression of the latter. This is known in fusion contexts as the ``quench rule''~\cite{waltz94}. In the convection zones, where the flow reverses, the instability is instead quenched by the flattening of the buoyancy (temperature) profile,
\beq
\frac{\partial\za}{\partial x} \approx N^{2}\ \leftrightarrow\ \frac{\partial\zdT}{\partial x} \approx \frac{T}{L_{T}}.\label{eq:temp_flat}
\eeq

The secondary instability is responsible for injecting energy back into the zonal flows following their decay and the resulting burst of interchange turbulence, and for a monochromatic primary interchange mode, the secondary instability growth rate is maximised when~$k_{x}\approx 0.64 k_{y}$  \exref{eq:kxmax_2D} ($0.59k_{y}$ without truncation; see \Figref{fig:secondary_heatmaps}). Since the box-scale~$k_{y} = 2\pi/L_{y}$ interchange mode is the fastest growing, our analysis predicts that the zonal flow should have~$k_{x} \sim \pi/L_{y}$. This is indeed what we observe in simulations (see the middle panel in \Figref{fig:LxLyscan_n1}), and radial profiles are simply those shown in \Figref{fig:zonal_profiles_staircase} repeated~$\sim L_{x}/2L_{y}$ times (see \Figref{fig:zonal_profiles_staircase_LxLy12}). This implies, via \exref{eq:quench_rule}, a scaling for the maximum zonal-flow velocity:
\beq
\zuy \sim NL_{y}.\label{eq:zonalflowscaling}
\eeq 
From~\exref{eq:zPhi_decay} with $n = 1$, we can also estimate the time~$\td$ between bursts:
\bea
\frac{\partial\zPhi}{\partial t} = \nu_{\perp}\frac{\partial^{2}\zPhi}{\partial x^{2}} \sim \nu_{\perp}\lt(\frac{\pi}{L_{y}}\rt)^{2}\zPhi, \nonumber
\eea
which leads to
\beq
\td \sim \frac{L_{y}^{2}}{\nu_{\perp}}.\label{eq:ZF_decay_time}
\eeq
Our simulations confirm the predictions \exsand{eq:zonalflowscaling}{eq:ZF_decay_time} (respectively, the top and bottom panels of \Figref{fig:LxLyscan_n1}).
\begin{figure}[t!]
	\centering
	\includegraphics[width=\linewidth]{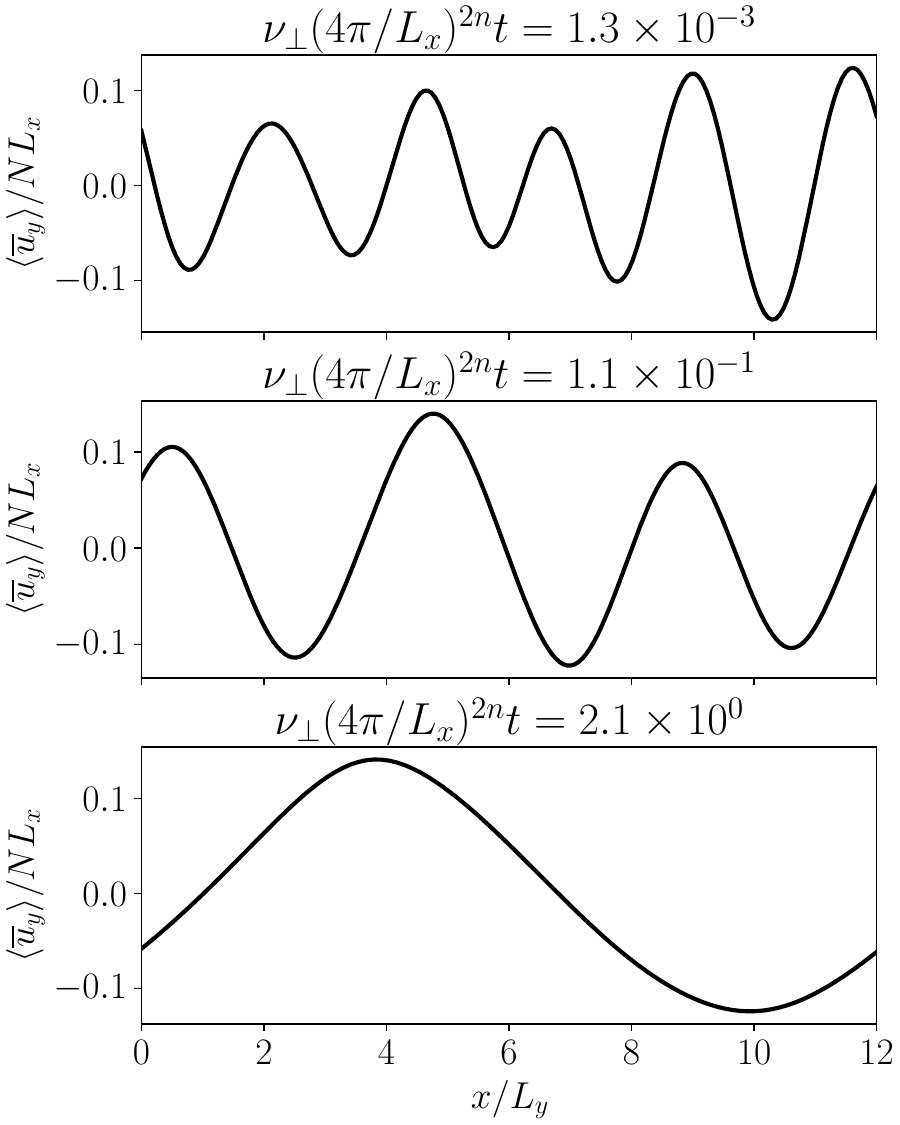}
	\caption{Snapshots of the normalised zonal flow profile taken during the ``merging'' phase of a 2D simulation with $n = 3$ hyperdissipation. The snapshot times are normalised to the dissipation time of the zonal mode at the scale $L_{x}/2$. The other parameters were $L_{x} = 12$, $L_{y} = 1$, $n_{x} = 191$, $n_{y} = 15$, and $\nu_{\perp} = 2\times10^{-6}$.}
	\label{fig:LxLy12_n3_zonalflowmerging}
\end{figure}

\subsection{Steady state}
\label{sec:steady}
Now consider the hyperdissipative case, $n\geq 2$. As in the $n = 1$ case, secondary perturbations with $k_{x} \sim k_{y}/2$ are excited following the initial burst of interchange instability. As the zonal flow decays, it adopts a piecewise polynomial profile~$\zuy \propto (x-x_{0})^{j-1}$ that almost entirely arrests its dissipation [see \exref{eq:zPhi_decay}]. However, we observe in all of our simulations that the peaks of the zonal flow with $k_{x} \sim k_{y}/2$ merge, giving way to a box-scale $\sim L_{x}$ zonal flow after about one hyperdissipative time of the half-box-scale mode $\sim (L_{x}/2)^{2n}/\nu_{\perp}$---see \Figref{fig:LxLy12_n3_zonalflowmerging} for an example. The existence of this new saturation mechanism is unsurprising: simulations with $n \geq 2$ avoid complete decay of the zonal flows, and are hence constantly ``forced'' by interchange modes localised to the convection zones, rather than by large-scale bursts of turbulence as in the case of $n = 1$. As a result, energy can condense into the largest available mode---as is characteristic of a 2D hydrodynamic inverse cascade \cite{kraichnan67}---rather than the system reselecting the $k_{x} \sim k_{y}/2$ zonal mode after each turbulent burst.
\begin{figure}[t!]
	\centering
	\includegraphics[width=\linewidth]{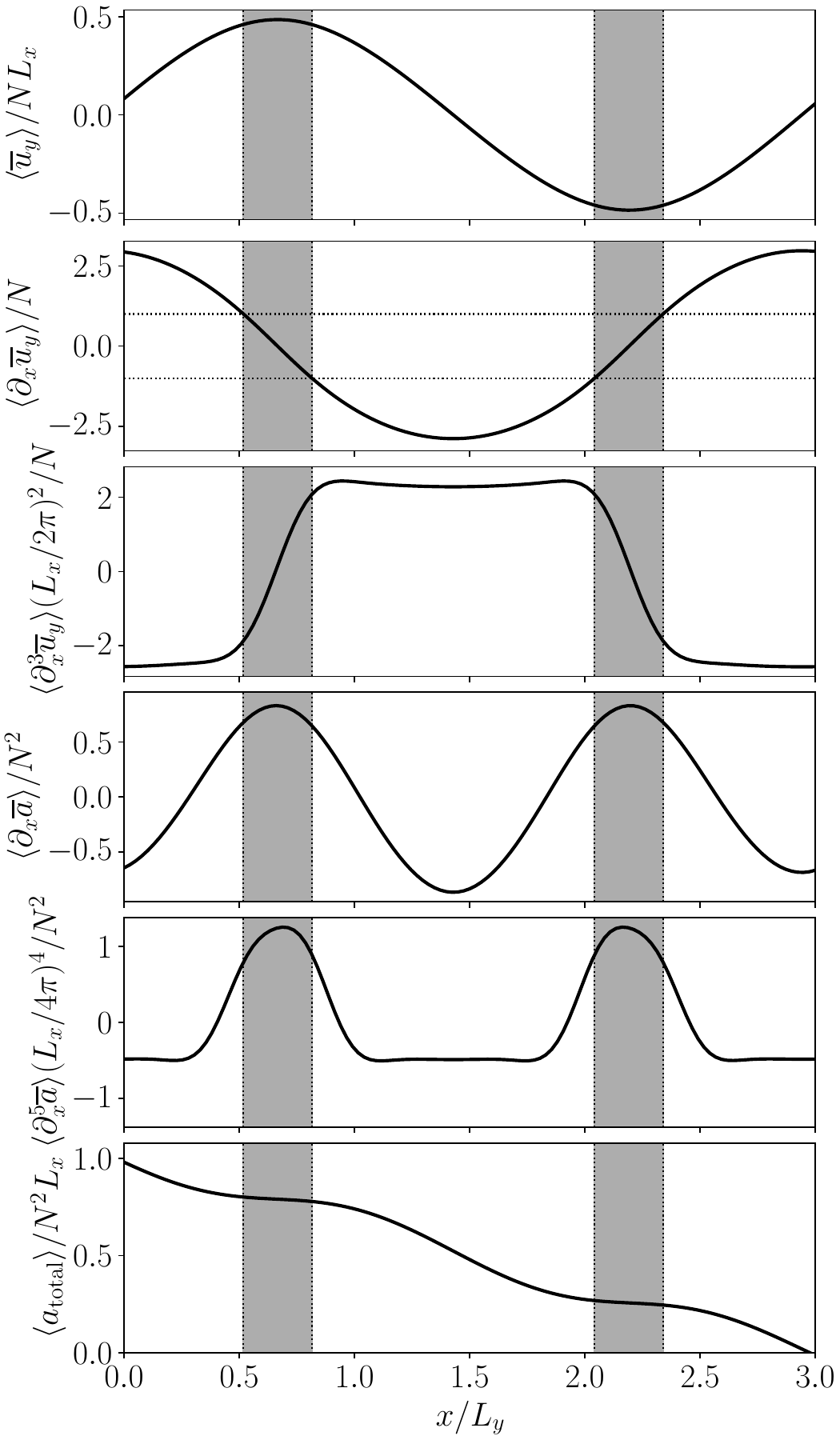}
	\caption{The same type of plot as \Figref{fig:zonal_profiles_staircase} (with grey shaded regions corresponding to the low-shear zones where $|\partial_{x}\zuy| \leq N$), but from a simulation with hyperdissipation $n = 3$. According to \secref{sec:steady}, this implies that $\zuy \propto (x-x_{0})^{3}$ in the shear zones, whereas \exref{eq:buoyancy_flux} implies that $\za \propto (x-x_{0})^{5}$. We confirm these predictions by checking that the derivatives $\partial_{x}^{3}\zuy$ and $\partial_{x}^{5}\za$ are constant in the shear zones. The choice of $4\pi$ in the normalisation of the plot in the second-to-last row corresponds to $\za$ having a perpendicular scale that is half that of the zonal flow. This comes from the same simulation as the third orange point from the left in \Figref{fig:2D_visc_scan}, which had the parameters $n_{x} = 119$, $n_{y} = 39$, $n_{z} = 1$, $L_{x} = 3$, $L_{y} = 1$, and $\nu_{\perp} = 1.1\times 10^{-7}$ with $n = 3$ (hyperviscosity).}
	\label{fig:zonal_profiles_staircase_n3_new}
\end{figure}
\begin{figure}[t!]
	\centering
	\includegraphics[width=\linewidth]{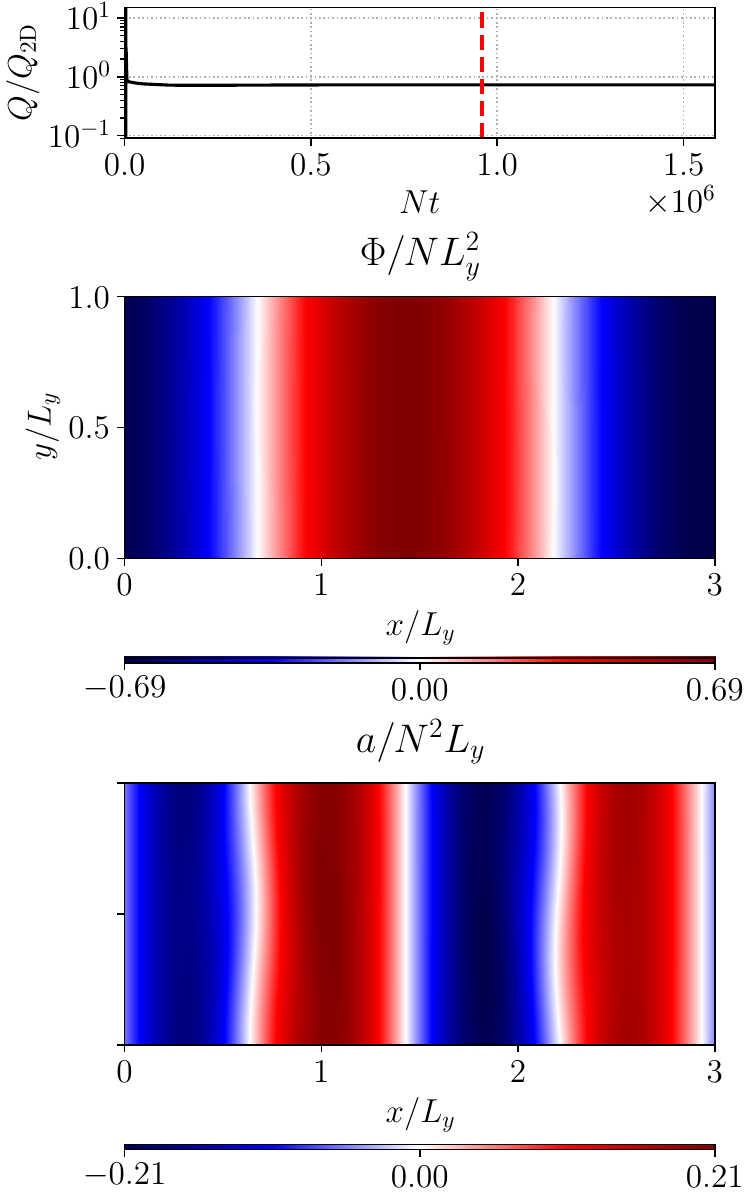}
	\caption{Top row: time trace of the heat flux, $Q$, normalised to $Q_{2\mathrm{D}}$ \exref{eq:heatflux2D}. The red dashed vertical line corresponds to the time at which the snapshot of the fields in the bottom row was taken. This comes from the same simulation as shown in \Figref{fig:zonal_profiles_staircase_n3_new}.}
	\label{fig:n3_snapshot}
\end{figure}

Once the zonal flow reaches the box scale, its profile in the shear zones is $\zuy \propto (x - x_{0})^{2n - 3}$, the maximum-allowable-degree polynomial (i.e., $j = 2n-2$, in the notation of the discussion at the end of \secref{sec:dimits}). One possible explanation is that the hyperdissipation ensures as smooth a transition as possible between shear zones and convection zones by aggressively dissipating any sharp spatial gradients. To match the maximum number of derivatives at these boundaries, the flow's profile must be a polynomial with as high a degree as possible. This maximal boundary smoothness produces the steepest possible Fourier spectral tail, meaning that energy condensation at the box scale is maximised. This is indeed what happens, as demonstrated in \Figref{fig:zonal_profiles_staircase_n3_new}. The system need not go through bursts: it saturates in a steady state of very low transport---qualitatively the same state as the quiescent periods in the case of Laplacian viscosity (compare \Figsand{fig:hf_over_burst}{fig:n3_snapshot}).
\begin{figure}[t!]
	\centering
	\includegraphics[width=\linewidth]{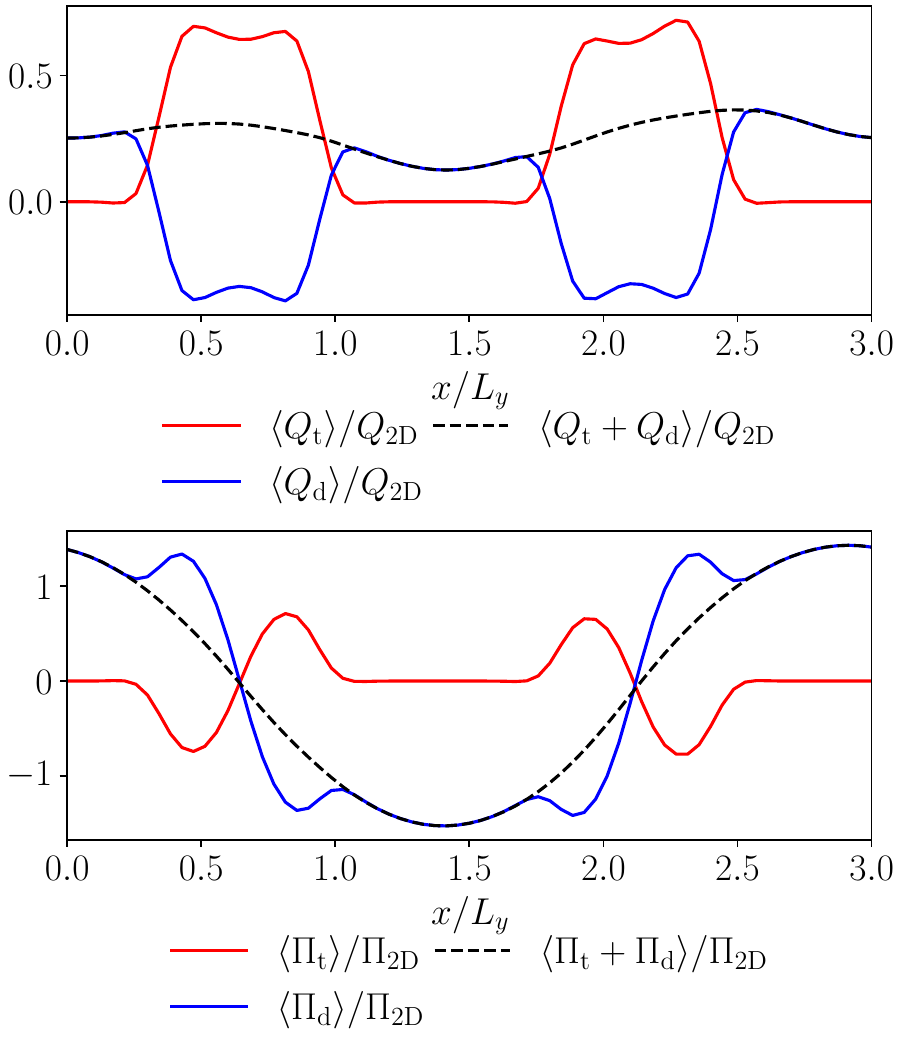}
	\caption{Time-averaged (over $\sim 1/5$ a quiescent period) radial profiles of: (top) the radial heat flux; and (bottom) the radial fluxes of $y$-directed momentum, taken from the same $n = 1$ simulation as \Figref{fig:zonal_profiles_staircase}. Turbulent quantities are in red, whereas diffusive quantities are in blue. The normalisation $Q_{\rm 2D}$ is defined in \exref{eq:heatflux2D}, and $\Pi_{\rm 2D} \equiv \nu_{\perp}N/L^{2n-2}$, where $L = L_{y}$ and $L_{x}$ for $n = 1$ and $n \geq 2$ respectively, follows from \exsand{eq:zPhi_decay}{eq:quench_rule}.}
	\label{fig:radial_Q_Pi_n1}
\end{figure}
\subsection{Electrostatic interchange transport}

\label{sec:dimits_dissipation}
The electrostatic transport is low in the sense that the heat flux depends on the diffusivity. Since this parameter is formally small and included solely for numerical regularisation, the transport vanishes in the ideal limit. The simplest way to work out how the heat flux scales with diffusivity is as follows. The zonal average of \exref{eq:a}, including dissipation \exref{eq:diss}, is
\beq
\frac{\partial\za}{\partial t} = -\frac{\partial}{\partial x}\lt(\Gammat + \Gammad\rt),\label{eq:za}
\eeq
where the turbulent and dissipative buoyancy (heat) fluxes are, respectively, $\Gammat = \overline{u_{x}a}$ and $\Gammad = \nu_{\perp}(-1)^{n}\dd_{x}^{2n-1}\za$. Let us assume that the zonal profile $\za(x)$ is approximately in steady state---this is certainly true for $n\geq 2$ and is also approximately true for $n = 1$ during the quiescent periods between the turbulent bursts. Then \exref{eq:za} implies
\beq
\Gammat + \Gammad = \Gamma = \mathrm{const},
\eeq
where $\Gamma$ is the total flux, independent of $x$, related to the heat flux \exref{eq:Q_def} via a dimensional normalisation constant: $Q = nTL_{B}\Gamma/2c_{s}^{2}$. Since $\Gammat = 0$ in the shear zones, we have
\beq
\Gamma = \nu_{\perp}(-1)^{n}\frac{\partial^{2n-1}\za}{\partial x^{2n-1}} = \mathrm{const},\label{eq:buoyancy_flux}
\eeq
implying, incidentally, that $\za\propto (x-x_{0})^{2n-1}$ in the shear zones, which is confirmed by our simulations (see \Figref{fig:zonal_profiles_staircase_n3_new} for an example with $n = 3$ hyperdissipation and \Figref{fig:zonal_profiles_staircase} for $n = 1$).

As we argued above, the role of the zonal field $\za(x)$ in the convection zones is to flatten the background buoyancy (temperature) gradient, leading to the estimate \exref{eq:temp_flat}. If we assume that the widths of the convective and shear zones do not have any nontrivial scaling with $\nu_{\perp}$ and are simply finite fractions of $L_{x}$, we may conclude that $\dd_{x}\za \sim N^{2}$ also in the shear zones (a steepening of the background gradient to compensate for its flattening in the convection zones and keep the mean gradient across the box the same). Then \exref{eq:buoyancy_flux} implies\footnote{~This is the same linear scaling of the heat flux with collisionality (dissipation) as found in ETG-driven, electrostatic, gyrokinetic simulations of MAST plasmas \cite{colyer17}.}
\beq
\Gamma \sim \frac{\nu_{\perp}N^{2}}{L^{2(n-1)}} \hence Q \sim \frac{nT}{L_{T}}\frac{\nu_{\perp}}{L^{2(n-1)}}\equiv Q_{2\mathrm{D}},\label{eq:heatflux2D}
\eeq
where $L = L_{y}$ for $n=1$ and~$L = L_{x}$ for~$n \geq 2$. Both for the quiescent periods of the simulations using Laplacian ($n=1$) diffusion and for the saturated state of the hyperdiffusive ($n\geq 2$) simulations, this scaling is indeed well satisfied (see \Figsdash{fig:radial_Q_Pi_n1}{fig:2D_visc_scan}). Effectively, this is ``non-turbulent'' transport, where the system has found a way to saturate in a quiescent steady state, with the zonal fields adjusting the background equilibrium to make it stable.
\begin{figure}[t!]
	\centering
	\includegraphics[width=\linewidth]{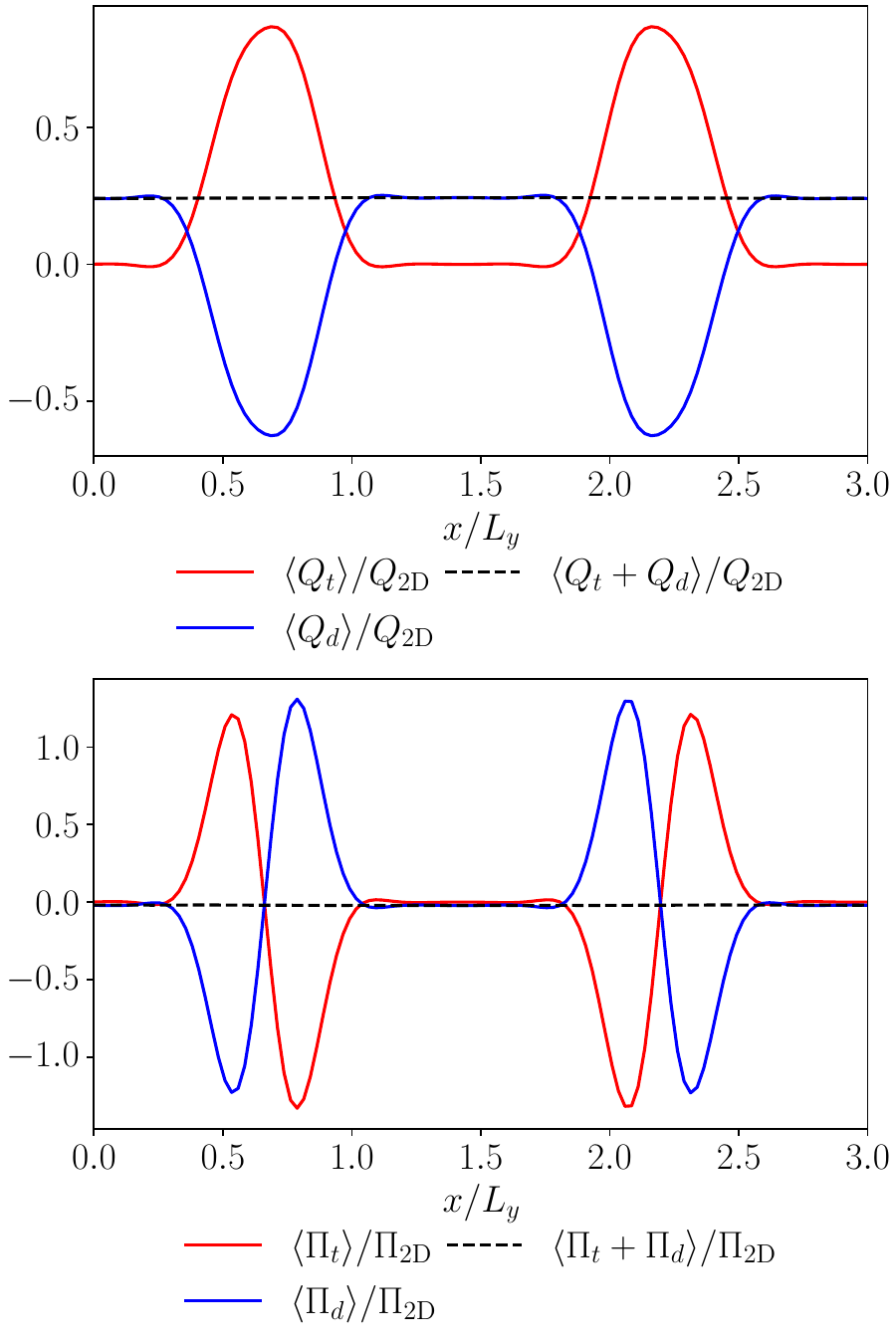}
	\caption{The same as \Figref{fig:radial_Q_Pi_n1}, this time for the case of $n = 3$ time-averaged over the steady state, taken from the same simulation as \Figsand{fig:zonal_profiles_staircase_n3_new}{fig:n3_snapshot}. In the shear zones, there is no flux of $y$-directed momentum, $\Pit = \Pid = 0$, in contrast to the $n = 1$ case, where the shear zones support a finite, dissipative flux of momentum. We find no qualitative difference in these profiles for different hyperviscosities with $n\geq 2$.}
	\label{fig:radial_Q_Pi_n3}
\end{figure}
\begin{figure*}[t!]
	\centering
	\includegraphics[width=\linewidth]{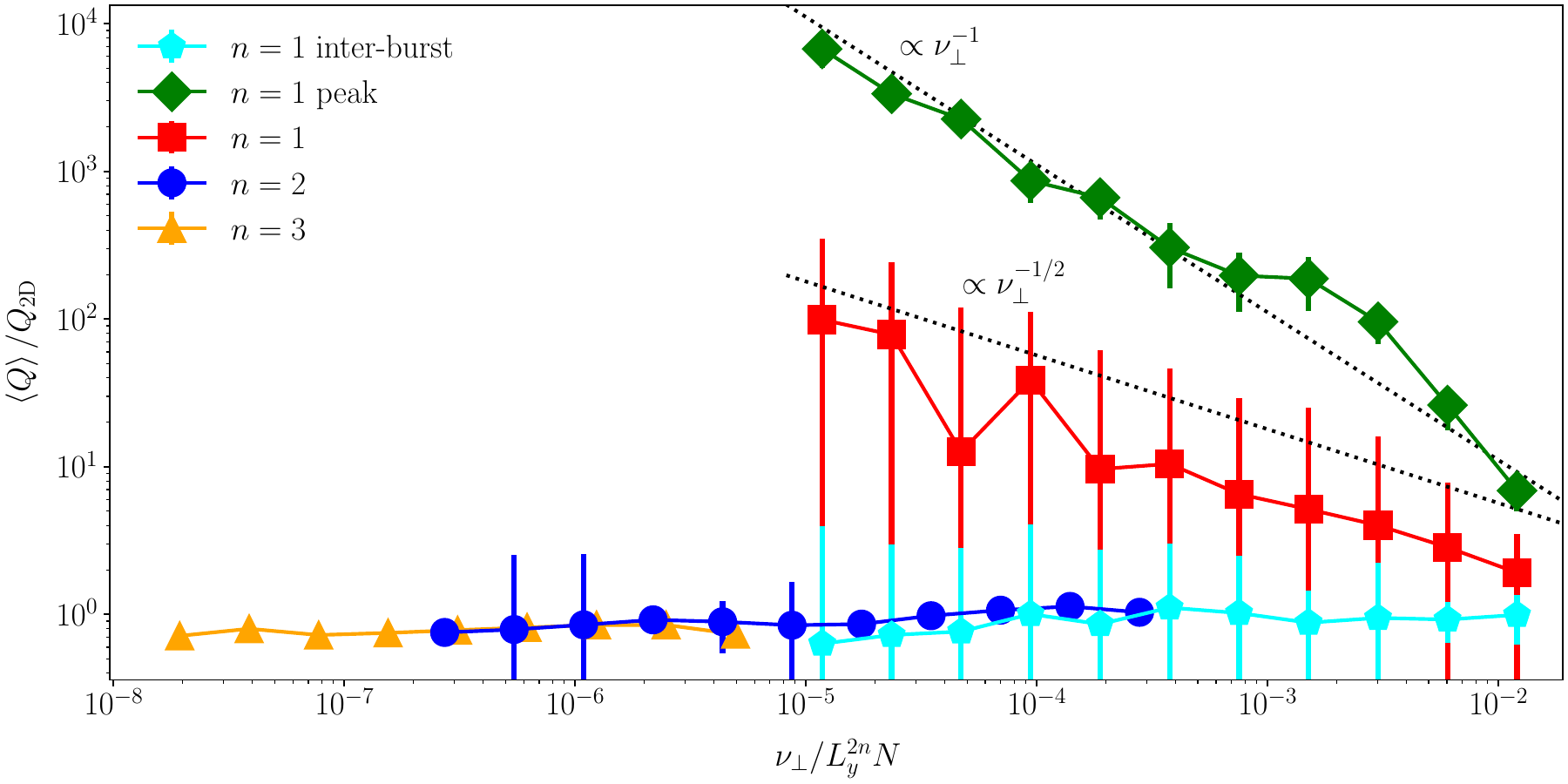}
	\caption{Scaling of the normalised heat flux, $Q/Q_{\rm 2D}$ [see \exref{eq:heatflux2D}], with the perpendicular hyperdissipative coefficient $\nu_{\perp}$ for different $n$. For the $n = 1$ (Laplacian) viscosity, we measure the total average heat flux (red), the average peak heat flux of the bursts of turbulence (green) and the average heat flux during the quiescent periods (cyan). The $\propto \nu_{\perp}^{-1}$ black dotted line corresponds to $Q\sim \QB$ (because $\QB/Q_{\rm 2D} \propto \nu_{\perp}^{-1}$), and the $\propto\nu_{\perp}^{-1/2}$ black dotted line corresponds to \exref{eq:Q2Dburst}. All simulations were run in a 2D domain with $L_{x} = 3$ and $L_{y} = 1$. For each $n$, scans were performed by repeatedly doubling $\nu_{\perp}$, while also keeping the grid-scale dissipation rates $\nu_{\perp}(n_{x,y}/L_{x,y})^{2n}$ approximately constant. The highest resolutions employed at the lowest viscosities were $(n_{x}, n_{y}) = (1151, 383)$ for $n = 1$ ($\nu_{\perp} = 1.7 \times 10^{-5}$); $(255, 85)$ for $n = 2$ ($\nu_{\perp} = 3.9 \times 10^{-7}$); and $(143, 47)$ for $n=3$ $(\nu_{\perp} = 2.7 \times 10^{-8})$.}
	\label{fig:2D_visc_scan}
\end{figure*}

However, the scaling \exref{eq:heatflux2D} does not adequately match the simulations with $n = 1$, which exhibit a $Q \propto \nu_{\perp}^{1/2}$ scaling of the heat flux (see \Figref{fig:2D_visc_scan}) when averaged over many predator--prey cycles. This is because the heat flux in such a system is a time average of the flux during the quiescent periods [which does obey the scaling \exref{eq:heatflux2D}---see the ``inter-burst'' data points in \Figref{fig:2D_visc_scan}] and the flux during the turbulent bursts, which is independent of $\nu_{\perp}$ and is simply $Q \sim \QB$ (the ``peak'' data points in \Figref{fig:2D_visc_scan}), the strong turbulent transport that we saw earlier in \exref{eq:QB}. Namely,
\beq
Q \sim \frac{\QB t_{\mathrm{b}} + Q_{2\mathrm{D}}L_{y}^{2}/\nu_{\perp}}{t_{\mathrm{b}} + \td} \sim \frac{\QB t_{\mathrm{b}}}{L_{y}^{2}/\nu_{\perp}}, \label{eq:Qburst}
\eeq
where $t_{\mathrm{b}}$ is the duration of the bursts and the duration of the quiescent periods is $\td$, the zonal-flow decay time \exref{eq:ZF_decay_time}. Except for very large values of $\nu_{\perp}$, we have assumed $\td \gg t_{\mathrm{b}}$, which we shall confirm in a moment.

\begin{figure}[t!]
	\centering
	\includegraphics[width=\linewidth]{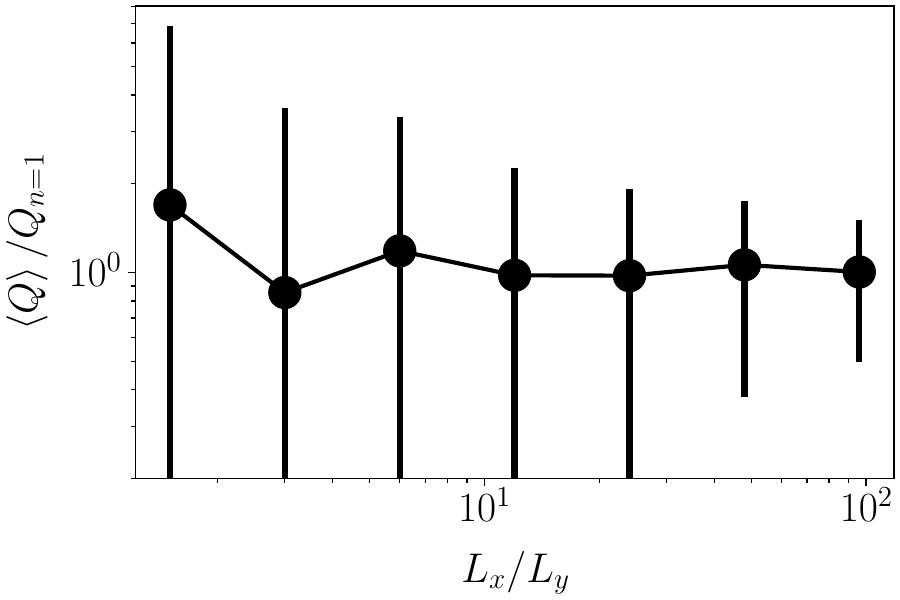}
	\caption{Scaling with the box aspect ratio $L_{x}/L_{y}$ of the heat flux $Q$ normalised by $Q_{n=1}$ given in \exref{eq:Q2Dburst}. These data points are from the same scan as \Figref{fig:LxLyscan_n1}.}
	\label{fig:LxLyscan_n1_heatflux}
\end{figure}

To estimate $t_{\mathrm{b}}$, consider what will happen in a turbulent burst. The zonal flows having decayed, the reinvigorated interchange instability will stir up (2D) turbulence over times $\sim N^{-1}$. The Reynolds stress associated with this turbulence will then regenerate the zonal fields on the same timescale. The resulting zonal shear will start suppressing the turbulence in the shear zones by tilting the turbulent structures roughly according to
\beq
k_{x}(t) \sim k_{y}\frac{\partial\zuy}{\partial x}t,
\eeq
where $\partial_{x}\zuy \sim N$ [see \exref{eq:quench_rule}]. This will push their characteristic wavenumber towards the dissipative range, increasing the dissipation rate until it is comparable to the growth rate, at which point viscosity will take over and suppress the turbulence. The time that it takes for this process to occur will, arguably, determine the duration of the turbulent burst\footnote{~The decay time due to shearing of an initial field of (2D) turbulence would in fact scale as $\nu_{\perp}^{-1/3}$ \cite{kelvin87}, but we argue that the estimate \exref{eq:burst_time_scaling} is a better one for the duration of a turbulent burst as it seems that it takes longer for the shear suppression of the driving instability to be set up than for the remaining perturbations to be wiped out after that.}:
\beq
\nu_{\perp}k_{x}^{2}(t = t_{\mathrm{b}}) \sim N \hence t_{\mathrm{b}} \sim \frac{L_{y}}{\sqrt{N\nu_{\perp}}}. \label{eq:burst_time_scaling}
\eeq
Note that $t_{\rm d}/t_{\rm b} \sim L_{y}\sqrt{N/\nu_{\perp}} \gg 1$, which justifies our estimate \exref{eq:Qburst}. Using \exref{eq:burst_time_scaling} in \exref{eq:Qburst}, we find
\beq
Q \sim \QB\frac{\nu_{\perp}^{1/2}}{L_{y}N^{1/2}} \sim \frac{nTc_{s}^{1/2}L_{y}\nu_{\perp}^{1/2}}{L_{B}^{1/4}L_{T}^{5/4}} \equiv Q_{n=1}. \label{eq:Q2Dburst}
\eeq
The heat flux in \Figref{fig:2D_visc_scan} (the red $n = 1$ data points) is consistent with a $\nu_{\perp}^{1/2}$ scaling\footnote{~In the $n=1$ runs with $\nu_\perp/NL_{y}^{2} = 1.2\times10^{-5}$, $2.4\times10^{-5}$ and $9.4\times10^{-5}$, most bursts are followed by a transient lasting several $t_{\rm b}$, in which a box-scale vortex row ($k_y=2\pi/L_y$) coexists with the zonal flow and maintains an intermediate heat flux before the quiescent decay. These runs select a zonal flow of wavelength $L_x/2$ rather than $L_x$. Where it occurs, this state raises the time-averaged heat flux by a factor $\sim3$ and accounts for most of the scatter about the $\propto\nu_\perp^{-1/2}$ line in \Figref{fig:2D_visc_scan}.}. \Figref{fig:LxLyscan_n1_heatflux} shows that, at fixed $\nu_\perp$ and $L_y$, $Q$ is approximately independent of $L_x$, i.e., the relevant perpendicular scale in \exref{eq:Q2Dburst} is $L_y$ rather than $L_x$.

\subsection{Discussion}

To conclude, the transition from low to high transport in our system, which happens at a certain order-unity value of~$\Lambda$---and, therefore, when the system's parallel size~$L_z$, its~$\beta$, or the temperature gradient exceed certain thresholds---is one of the simplest examples of such a phenomenon in unstable plasmas. Qualitatively speaking, when the phase space of the system is sufficiently constrained (as it is in the 2D case), the latter is unable to support vigorous turbulence and settles into a state of low transport, whereas when ample opportunities for nonlinear coupling open up (as they do in 3D), a turbulent cascade develops, accompanied by high transport.

It is an unavoidable speculation that the reason for the emergence of a zonal-flow-controlled state is that the hydrodynamic nonlinearity in 2D has a known tendency to cause an inverse cascade, pushing energy to larger, rather than smaller, scales \cite{kraichnan67,kraichnan80}. Indeed, the fact that the 2D secondary has its peak growth rate at a $k_x$ that is smaller than the wavenumber $k_y$ of the primary may be thought to be an elemental expression of this tendency. Furthermore, when confined to a finite box, randomly forced hydrodynamic 2D turbulence ends up producing coherent mean flows at the box scale (typically, a pair of counter-rotating vortices), which can sometimes be calculated analytically (see, e.g., \cite{laurie14,falkovich16,frishman17,frishman17jets,doludenko22,kolokolov24} and references therein). It is hard to avoid the conclusion that the zonal flows and buoyancy (temperature) staircases are the interchange-driven counterparts to those structures. The main difference is that, in a continuously forced system, large-scale friction is needed to achieve a saturated state, whereas in the case of our more ``organic'' energy injection, once the zonal structures are large enough, they are able to suppress the interchange drive self-consistently, in the manner described in \secref{sec:dimits}.

\section{Subcritical state: imbalanced, subcritical Alfv\'enic turbulence}
\label{sec:subcrit}
We have seen in the preceding sections that our system saturates in two very different states depending on whether it is allowed to have any unstable modes with $k_{z} \neq 0$: an MHD Alfv\'enic cascade if it is and an electrostatic low-transport state if it is not, i.e., if the only unstable mode in it is a 2D interchange\footnote{~As noted in \secref{sec:dimits}, this condition is necessary but not sufficient: in \Figref{fig:parboxscan}, the transition to low transport occurs at $\Lambda_{\rm c}\approx4$, somewhat below the 3D linear-stability boundary $\Lambda=2\pi$.}. The stability of 3D perturbations in the latter case is a consequence simply of the finite size of the system and the closed topology of the magnetic field lines: from~\exref{eq:unstab}, if the smallest parallel wave number in the system is larger than $k_{c}$, Alfv\'enic perturbations are stable:
\beq
k_{z,\mathrm{min}} = \frac{2\pi}{L_{z}} > \frac{N}{\vA} = k_{c} \iff \Lambda < 2\pi.
\eeq
In a $Z$-pinch, where $L_{z} = 2\pi R$, this is called the $m = 1$ stability criterion and is always satisfied at low $\beta$ \cite{kadomtsev66, freidberg14}. This, however, is a somewhat singular limit---e.g., a shearless ``screw pinch'', where field lines do not bite their tail but instead wind helically around the cylinder (however tightly) with constant pitch\footnote{~For readers interested in fusion, the magnetic pitch in a screw pinch is related to the safety factor $q$ by $\mu = 1/qR_{0}$, where $2\pi R_{0}$ is the length of the screw pinch along its axis \cite{freidberg14}.} $\mu = B_{z}/RB_{y}$, is always unstable to interchange modes with
\beq
k_{y} + \mu k_{z}R = k_{y} + k_{z}\frac{B_{z}}{B_{y}} = 0,\label{eq:fieldlinepitch}
\eeq
i.e., perturbations with vanishing parallel wavenumber when taken along the equilibrium field. This is known as Suydam's criterion \cite{kadomtsev66,suydam58,goedbloed10}. This suggests that a minor upset to closed-field-line topology can lead to qualitatively different behaviour (this theme recently emerged in an intriguing fashion in the context of rational surfaces in tokamaks \cite{volcokas23}).

\subsection{Numerical experiment and setup}
\begin{figure}[t!]
	\centering
	\includegraphics[width=\linewidth]{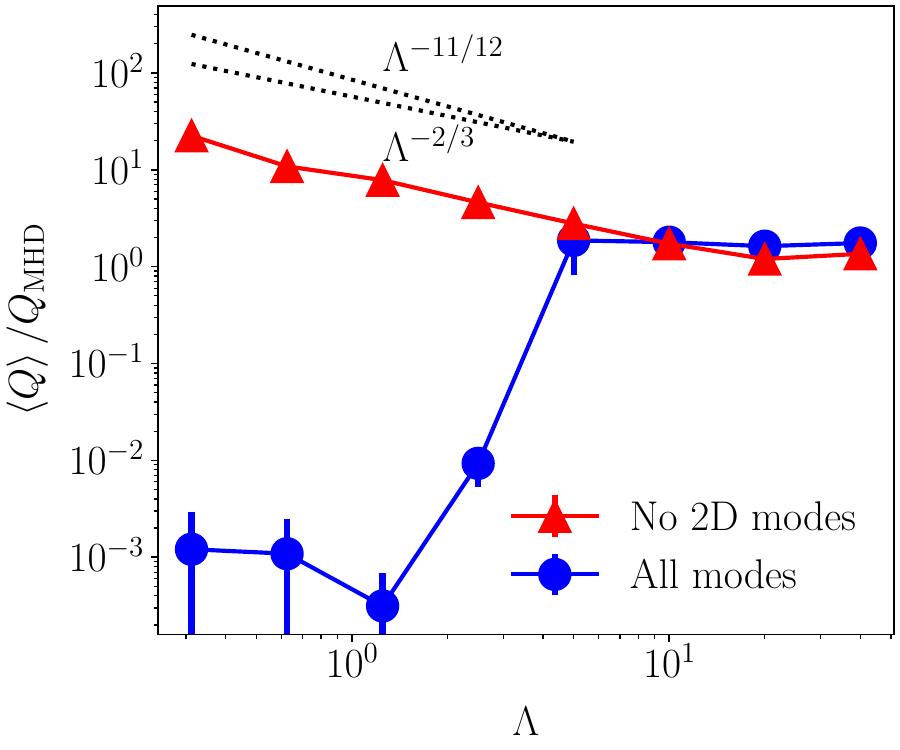}
	\caption{Dependence on $\Lambda$ of the averaged, normalised heat flux for simulations with $k_{z} = 0$ modes excluded (red) and with all modes included (blue). We show for reference the $\Lambda$ scalings \exref{eq:subcritQscaling} for two cases where we fit exponents for the field amplitudes (\Figref{fig:subcrit_field_scalings}) according to \exref{eq:Lam_scalings}; see \apref{sec:scalings} for details.}
	\label{fig:heatflux_subcrit}
\end{figure}

In a turbulent environment, magnetic topology is a fragile thing, so we would like to investigate whether a finite initial magnetic perturbation in our system can lead to a different saturated state than we have so far achieved starting with small-amplitude random noise as our initial perturbation. The straightforward answer to this question is no: we find no bistable states, whether $\Lambda$ is above or below the transition in \Figref{fig:parboxscan}---even below it, the unstable interchange motions always take over to settle the system in the electrostatic state described in \secref{sec:low}.

However, in order to isolate 3D physics, we have carried out a series of somewhat artificial numerical experiments where we set all $k_{z} = 0$ modes to zero at each timestep, thus prohibiting 2D interchange modes from being excited. Very crudely, this could be thought of as mimicking some boundary (or topological) constraint that prohibits interchange (e.g., tied field-line ends or magnetic shear). All of these simulations used $L_{x} = 3$, $L_{y} = 1$, $n_{x} = 255$, $n_{y} = 85$, $\nu_{\perp} = 1.25 \times 10^{-7}$, and hyperdissipation exponents $n = m = 2$ [see \exref{eq:diss}]. For $\Lambda \leq 10$, we kept $n_{z} = 171$ fixed and varied $L_{z}$ and $\nu_{z}$ together so that $\nu_{z}k_{z}^{2m}/k_{z}\vA \propto \nu_{z}/L_{z}^{3}$ remained constant (e.g., $\nu_{z} = 2.4 \times 10^{-6}$ for $\Lambda = 5$); for $\Lambda < 2\pi$, all the modes retained in these simulations are linearly stable Alfv\'en waves. For $\Lambda \geq 10$, we wanted to retain a population of Alfv\'en waves while also adding unstable 3D modes, so we kept $\nu_{z} = 1.92 \times 10^{-5}$ fixed and varied $n_{z}$ in proportion to $L_{z}$ ($n_{z} = 171$, $341$, and $683$ for $\Lambda = 10$, $20$, and $40$, respectively); the two prescriptions coincide at $\Lambda = 10$.
\begin{figure*}[t!]
	\centering
	\includegraphics[width=\linewidth]{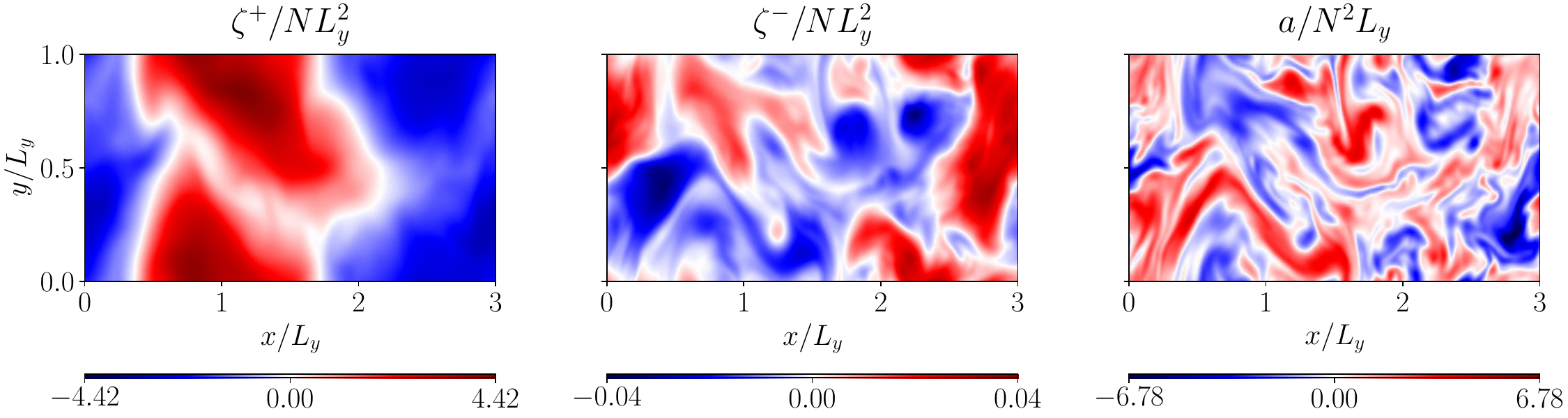}
	\caption{Snapshot of the fields in the plane perpendicular to the mean magnetic field in the subcritical, imbalanced saturated state of the simulation with $\Lambda = 1.25$ (the third red point from the left in \Figref{fig:heatflux_subcrit}). Note the different colour scales: $\zeta^{+} \gg \zeta^{-}$ (the turbulence is highly imbalanced).}
	\label{fig:elsasser_fields_imbalanced}
\end{figure*}

For $\Lambda > 2\pi$, the simulations with no $k_{z} = 0$ modes (the red line in \Figref{fig:heatflux_subcrit}) are supercritical: they still have linearly unstable modes with $k_{z} \neq 0$. These cases relax to a level of heat flux that is similar to the full simulations---unsurprising given where the dominant injection of energy takes place (see \Figref{fig:hf_injection_dissipation_balanced})---and no qualitative differences are evident in the spatial structure of the saturated state. For $\Lambda < 2\pi $, all modes except the excluded~$k_{z}=0$ ones are stable, and we encounter a state of subcritical turbulence where the system is able to extract energy nonlinearly from the equilibrium gradients, process it through a particular type of MHD cascade (more nuanced than in \secref{sec:cascade}; see \apref{app:imb} for more details), and dissipate it at small scales. We see evidence of a robust scaling of $Q$ with~$\Lambda$ in \Figref{fig:heatflux_subcrit}, which we discuss in \secref{sec:subcrit_theory} and \apref{app:imb}.

The saturated subcritical states in these simulations were obtained by the following procedure. We first carried out the simulation with $\Lambda = 5$, initialising the largest-scale modes ($n_{x} < 4$, $n_{y} = 0$, $1$, and $n_{z} = 1$, $2$) with large amplitudes, such that the initial heat flux exceeded the saturated heat flux of the full simulation (with 2D modes allowed) at the same parameters, and all other modes with small-amplitude random noise, as in all our other simulations. This initial condition was perfectly balanced, with $\Psi = 0$ (so~$\zeta^{+} = \zeta^{-}$). For~$\Lambda \leq 2.5$, the same initial perturbation decayed without triggering sustained turbulence. We therefore reached the subcritical turbulent states at smaller $\Lambda$ by continuation: each of these simulations was restarted from the saturated state of the simulation with the next-larger value of $\Lambda$, with $L_{z}$ and $\nu_{z}$ changed to their new values. This is consistent with the threshold amplitude for the subcritical transition increasing as $\Lambda$ decreases, although we have not attempted to measure that threshold. Simulations with $\Lambda \geq 10$ were started with the same initial condition as the one used for the $\Lambda = 5$ simulation, but because these simulations have linearly unstable modes, they can also reach the saturated state starting from low-amplitude random noise.

\subsection{Turbulence properties}

Equations \exsdash{eq:zeta}{eq:a_zeta} possess a parity symmetry\footnote{~Note the differences with \exref{eq:updownsym}: there is no radial reflection, and the swapping of Elsasser potentials in \exref{eq:paritysym} can also be written as $(\Phi, \Psi) \rightarrow (\Phi, -\Psi)$.} (cf. \cite[Transformation II]{parra11})
\beq
(x,y,z,\zeta^{+},\zeta^{-},a)\rightarrow(x,y,-z,\zeta^{-},\zeta^{+},a).\label{eq:paritysym}
\eeq
Therefore, one expects the populations of backward- ($\zeta^{+}$) and forward-propagating ($\zeta^{-}$) Alfv\'enic perturbations in the saturated state to be balanced, viz., $\big\la|\vZ^{+}|^{2}\big\ra \approx \big\la|\vZ^{-}|^{2}\big\ra$. A striking feature of the subcritical state, however, is that the parity symmetry is broken spontaneously: in all our simulations with $\Lambda < 2\pi$, the saturated state is imbalanced, with one of the Elsasser fields dominating. These simulations at first decay from their initial, large-amplitude state to a level of transport that is low compared to $\QB$ [given by \exref{eq:QB}]. Eventually, an imbalance emerges, and the heat flux grows and saturates at a value $Q > \QB$ (\Figref{fig:heatflux_subcrit}). Imbalanced turbulence develops even when the initial conditions are perfectly balanced ($\zeta^{+} = \zeta^{-}$, i.e., $\Psi = 0$), as they were for our simulation with $\Lambda = 5$. There is no way to determine, \textit{a priori}, in which direction the symmetry will be broken: e.g., two simulations with $\Lambda = 4$ with different initial conditions saturated with opposite signs of the imbalance.

\begin{figure}[t!]
	\centering
	\includegraphics[width=\linewidth]{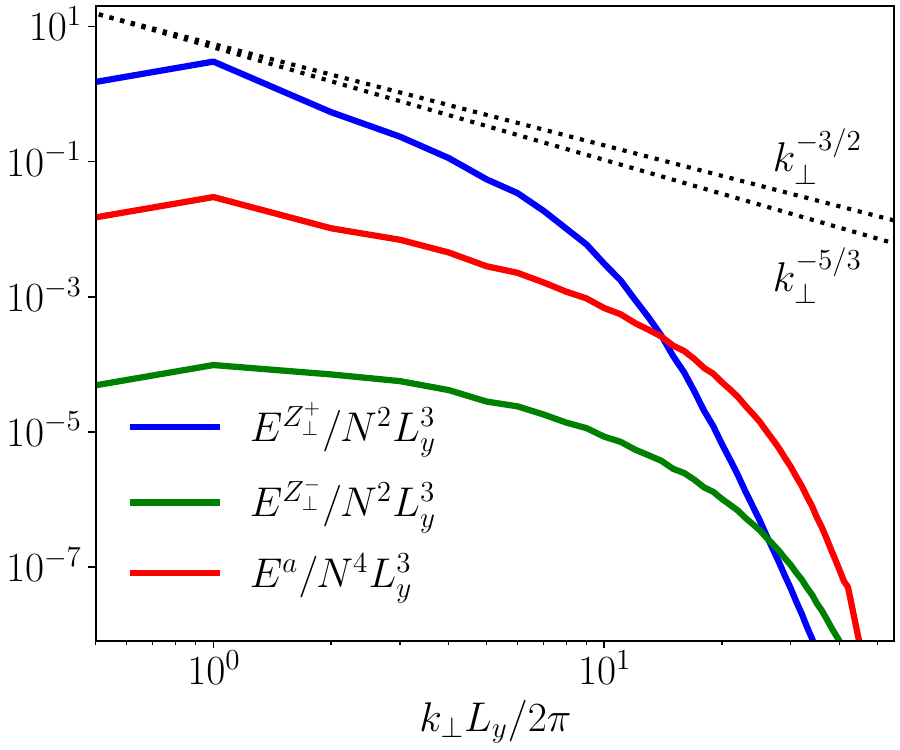}
	\caption{Perpendicular spectra of the fields $\vZ^{+}$ (blue), $\vZ^{-}$ (green), and $a$ (red), normalised as indicated in the legend, for the same simulation as \Figref{fig:elsasser_fields_imbalanced} ($\Lambda = 1.25$). The $\kperp^{-3/2}$ and $\kperp^{-5/3}$ slopes that appear in the theories of MHD turbulence are given for reference.}
	\label{fig:Lz1_25_perpspectra}
\end{figure}

\begin{figure}[t!]
	\centering
	\includegraphics[width=\linewidth]{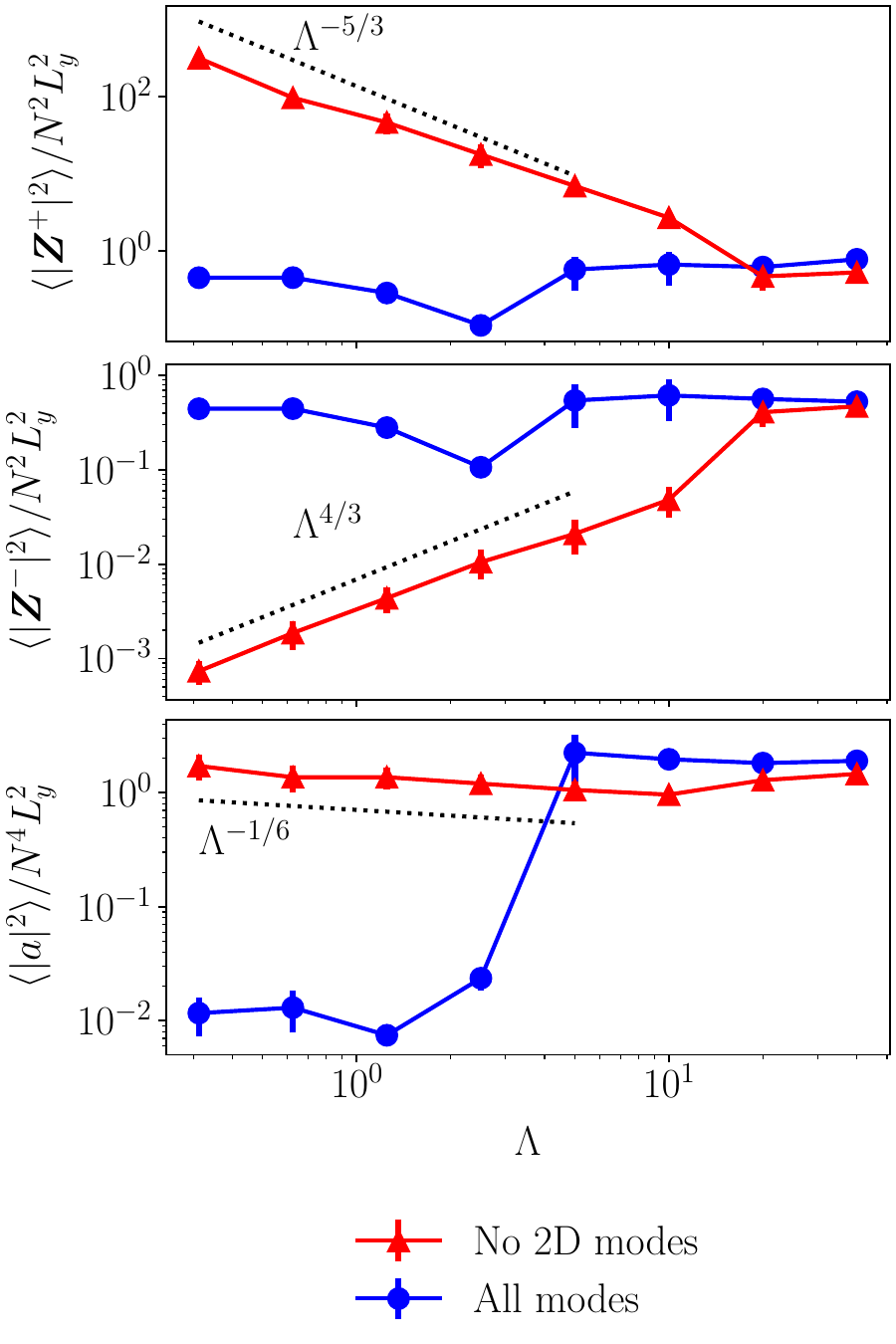}
	\caption{Dependence of $\bigl\la\lt|\vZ^{+}\rt|^{2}\bigr\ra$ (top), $\bigl\la\lt|\vZ^{-}\rt|^{2}\bigr\ra$ (middle), and $\lt\la a^{2}\rt\ra$ (bottom) on the normalised parallel box size $\Lambda$ defined in \exref{eq:Lambda_def}. The red lines correspond to simulations without $k_{z} = 0$ modes, the blue lines to simulations with all modes allowed. These data were taken from the same scan in $\Lambda$ as presented in \Figref{fig:heatflux_subcrit}.}
	\label{fig:subcrit_field_scalings}
\end{figure}

\begin{figure*}[t!]
	\centering
	\includegraphics[width=\linewidth]{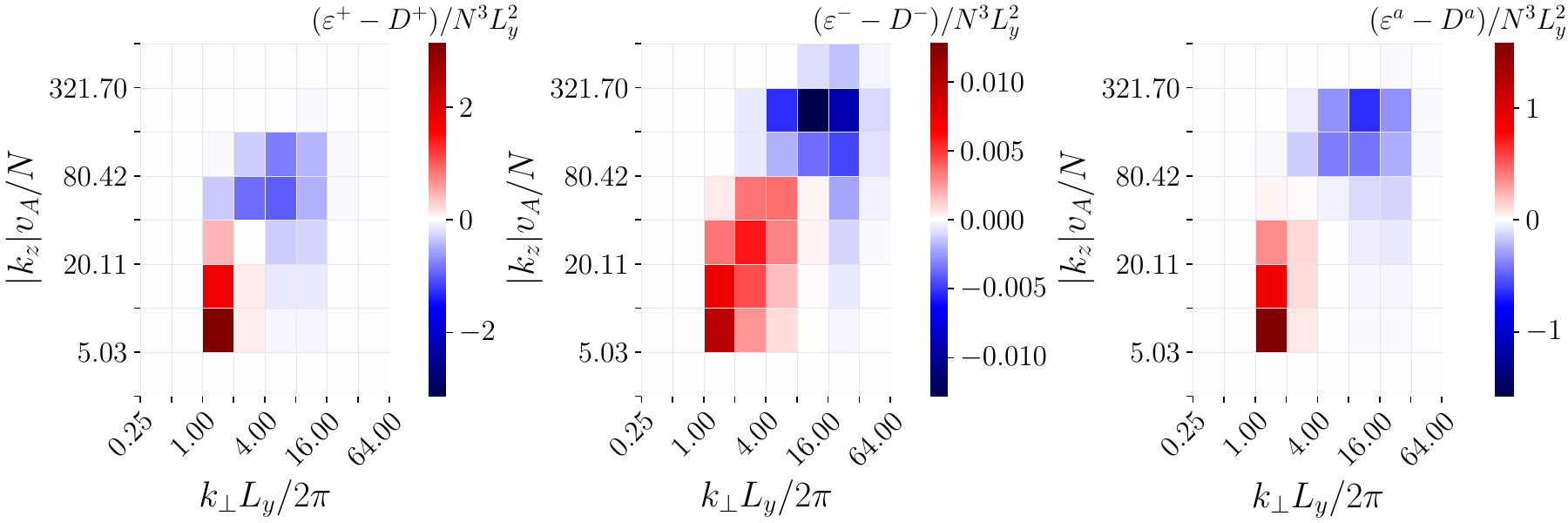}
	\caption{Net rates of injection minus dissipation, $\eps^{\pm} - D^{\pm}$ and $\eps^{a} - D^{a}$ [for the injection, see \exsand{eq:Zsq}{eq:asq}; for the dissipation, \exsand{eq:Zpm_diss}{eq:a_diss}], grouped into $\kperp$ and $k_{z}$ wavenumber shells (red where injection dominates, blue where dissipation dominates), for the simulation of subcritical turbulence with $\Lambda = 1.25$ (the third red point from the left in \Figref{fig:heatflux_subcrit}). There are no $k_{z} = 0$ modes; the smallest parallel wavenumber is $k_{z} = 2\pi/L_{z}$, i.e., $k_{z}\vA/N \approx 5.03$. The shells are logarithmically (base-$2$) spaced, as in \Figref{fig:zplus_transfers}.}
	\label{fig:hf_injection_dissipation_imbalanced}
\end{figure*}

As a result of this imbalance, the stronger Elsasser field, which, without loss of generality, we shall always assume to be $\zeta^{+}$, propagates backwards along the mean magnetic field at speed $\vA$ and advects the other fields, dragging them along the mean field as well. This is very obvious numerically: when we examine the dynamics in the frame moving with the stronger field, i.e., at $-\vA$ in the $z$-direction, we detect no systematic motion of either $\zeta^{-}$ or $a$ along the field. The stronger Elsasser field also has a larger perpendicular scale than the other two fields (\Figref{fig:elsasser_fields_imbalanced}) and a steeper spectrum (\Figref{fig:Lz1_25_perpspectra}). These properties of the turbulence are discussed in detail in \apref{app:imb}. Despite the extreme level of imbalance (the measured ratio $\big\la|\vZ^{+}|^{2}\big\ra/\big\la|\vZ^{-}|^{2}\big\ra$ scales as $\Lambda^{-2.5}$ for $\Lambda < 2\pi$ in \Figref{fig:subcrit_field_scalings}, and is $\approx 10^{4}$ at $\Lambda = 1.25$), the saturation appears to be of the turbulent (rather than quasi-nonlinear) type in the sense that injection and dissipation are separated in scale, as shown for $\Lambda = 1.25$ in \Figref{fig:hf_injection_dissipation_imbalanced}. Given our focus on transport, we leave detailed studies of the inertial range of this turbulence outside the scope of this work.

Importantly, for large values of~$\Lambda$, excluding the 2D modes has little effect on either the saturated level of transport (compare the rightmost two red and blue data points in \Figref{fig:heatflux_subcrit}) or the field amplitudes (\Figref{fig:subcrit_field_scalings}), and the scaling with $\Lambda$ flattens. This demonstrates that the electrostatic 2D modes do not play a major role in the 3D turbulent state, which remains balanced ($\big\la|\vZ^{+}|^{2}\ra/\la|\vZ^{-}|^{2}\big\ra \sim 1$). To explain this, note that, for $\Lambda \gg 2\pi$, 3D fluctuations near the parallel outer scale are directly energised at a rate comparable to, or larger than, the 2D modes (see \Figref{fig:hf_injection_dissipation_balanced}). This energy is then processed through the standard 3D Alfv\'enic cascade.

As $\Lambda$ decreases and the 3D instabilities become less dominant (e.g., at $\Lambda = 10$, where only the $k_{z} = 2\pi/L_{z}$ modes are 3D unstable), zeroing out the 2D modes causes both the transport and the field amplitudes to develop a strong dependence on $\Lambda$. This marks a transition to a state in which the system processes energy through an imbalanced Alfv\'enic cascade ($\big\la|\vZ^{+}|^{2}\big\ra/\big\la|\vZ^{-}|^{2}\big\ra \approx 55$) rather than a balanced one. For $\Lambda \leq 2.5$ (well into the electrostatic regime of \secref{sec:dimits}), comparing the saturated level of the weaker Elsasser field $\vZ^{-}$ in the simulations with zeroed-out $k_z=0$ modes vs.~the fully inclusive ones (see the middle panel of \Figref{fig:subcrit_field_scalings}, comparing the red and blue points at $\Lambda \leq 2.5$) reveals why this subcritical Alfv\'enic state cannot survive in the latter: in a direct competition, the 2D zonal flows inevitably grow to dominance and shear apart the 3D component of the weaker field. This destroys the high subcritical transport, and entirely cuts off Alfv\'enic communication, forcing the system into a state where $\vZ^{\pm} = \vuperp$.

\subsection{Scaling of the heat flux}
\label{sec:subcrit_theory}

The structure of the subcritical turbulent state described above 
can be made sense of via a relatively simple scaling argument described in \apref{app:imb}. The details, which include a subtle refinement of the critical balance---an interesting development especially in the context of the theoretical and numerical literature on imbalanced turbulence, which remains poorly understood (see the review in~\cite{sch22})---are not essential for the qualitative assessment that we offer here. The main takeaway is the remarkable, counterintuitive inverse scaling of the turbulent heat flux with the governing parameter~\exref{eq:Lambda_def}, viz.,
\beq
Q \sim \QB\Lambda^{-\alpha}, \label{eq:subcrit_Q}
\eeq
where $\QB$ is defined in~\exref{eq:QB} and the exponent $\alpha$ is positive and measured to be $\alpha \approx 0.7$ in \Figref{fig:heatflux_subcrit} (a fit over $0.3125 \leq \Lambda \leq 5$ gives $\alpha = 0.73 \pm 0.05$), but not quantitatively constrained by our theory in \apref{app:imb}. Let us now provide a qualitative explanation of how such a state is sustained.

In the absence of (hyper)dissipation, the system is linearly stable and populated by Alfv\'en waves somewhat slowed down by buoyancy. There is still a convectively unstable alignment of gradients in the background, but a hot blob rising upwards (or, in a plasma context, moving radially outwards) will drag with it a frozen-in magnetic field line, whose tension will eventually overcome the buoyancy of the blob and pull the latter back down, killing any heat transport. With dissipation included, however, magnetic reconnection allows field lines to break and reform on a dynamical time scale, providing a route for permanent transport.
In particular, a field line dragged upwards by a rising hot blob could reconnect quickly with another, higher-up field line, and the blob would not be returned to its original position by the restoring tension force. In turbulent environments, fast reconnection (turbulent resistivity) is a routine phenomenon (see, e.g., reviews by \cite{sch22,lazarian20,boozer25} and references therein), so such a scenario seems plausible.\footnote{~Reconnection is not the only way to make such displacements permanent: the blob may instead lose its heat to its surroundings by thermal diffusion before the tension returns it, while remaining on its field line. Thermal diffusion alone would be far too slow at the outer scale, but turbulent stirring of the buoyancy field creates fine-scale gradients across which it acts quickly---the scalar analogue of fast reconnection, in which the stirring brings magnetic flux close enough together for resistivity to act. The linear counterpart of this route is the thermal double-diffusive instability (\apref{app:tDDI}), which involves no slippage of the field lines. In our simulations, buoyancy and magnetic flux are stirred by the same flow and diffuse at the same rate, so the two routes cannot be separated; we analyse the diffusive instabilities of our system, and discuss their possible turbulent counterparts, in~\apref{app:ddiff}.} We shall provide further support for it in \secref{sec:fast_rec}. We note that the direct injection of energy into stable modes resembles that of \secref{sec:cascade} (as evident in \Figref{fig:hf_injection_dissipation_balanced}) and presumably has the same origin.

As $\Lambda$ decreases, the box becomes relatively shallower along the magnetic field, and the restoring tension force stronger (quicker). This implies that ever greater bending of the field lines (stronger turbulence) is required to provide displacements of hot blobs that have a chance of being made permanent by reconnection. Hence, at smaller $\Lambda$, there will be a greater fluctuation level and greater $Q/\QB$. Since $\Lambda\propto L_T^{-1/2}$ and $\QB\propto L_T^{-3/2}$, the scaling \exref{eq:subcrit_Q} gives us transport in the subcritical state that, while larger than in the electrostatic Dimits state, is not very stiff, $Q\propto L_T^{-1-(1-\alpha)/2}$. 

\subsection{Fast magnetic reconnection}
\label{sec:fast_rec}

Let us return to the hypothesis articulated in \secref{sec:subcrit_theory}, that the subcritical destabilisation of 3D motions and the resulting state of large transport were made possible by fast magnetic reconnection. We now present some evidence from our simulations that fast reconnection is indeed occurring in our system.
\begin{figure}[t!]
	\centering
	\includegraphics[width=\linewidth]{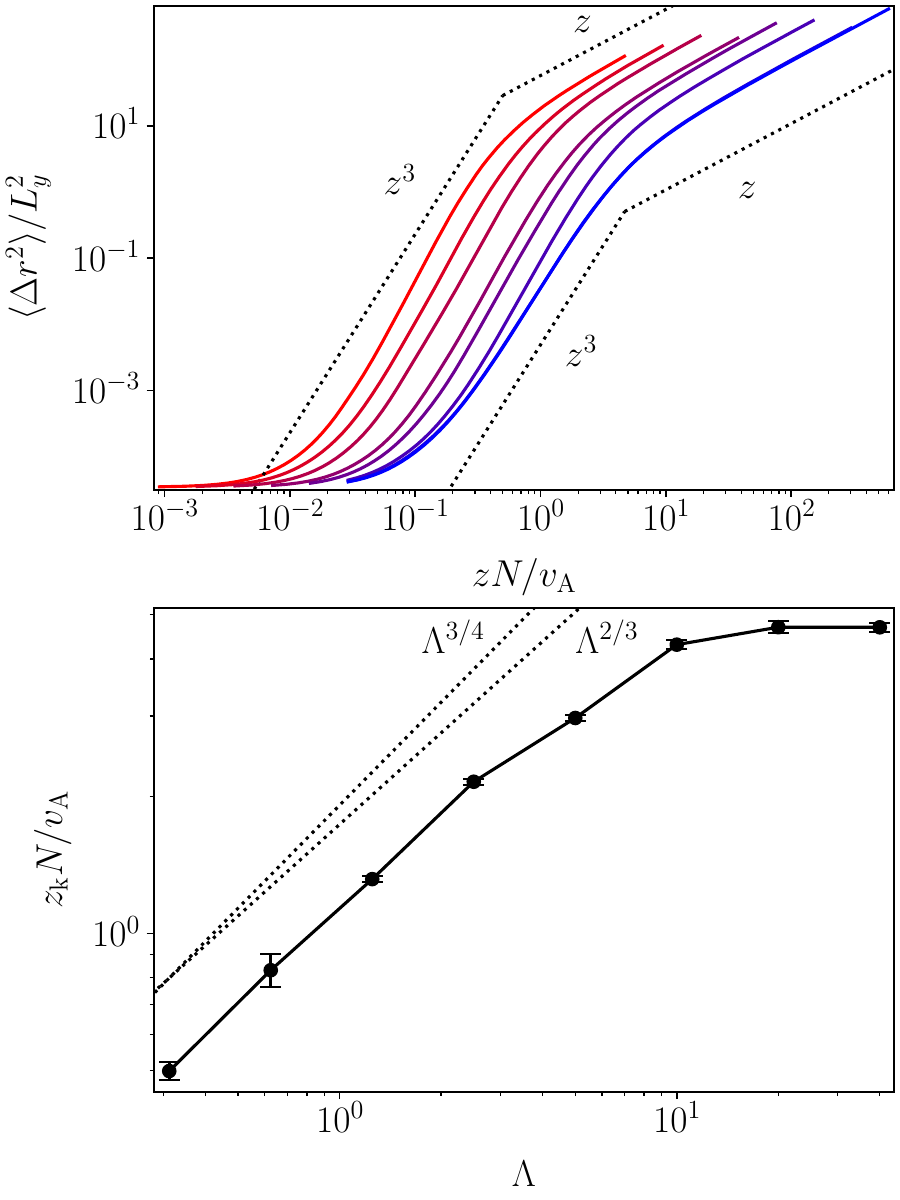}
	\caption{Separation of magnetic field lines for the same simulations without $k_{z} = 0$ modes as shown in \Figref{fig:heatflux_subcrit}. Top panel: the mean-square perpendicular separation $\la\Delta r^{2}\ra$ of pairs of field lines (averaged over $10^{5}$ pairs for each simulation, divided evenly between 5 to 11 snapshots of the turbulence, depending on the simulation) as a function of the distance $z$ along the mean field, for eight simulations with logarithmically spaced values of $\Lambda$, ranging from $\Lambda = 0.3125$ (red) to $\Lambda = 40$ (blue). The lines for $\Lambda = 20$ and $40$ essentially overlap. The field-line pairs start half a perpendicular grid spacing apart ($\Delta r_0\approx6\times10^{-3}L_y$ in all simulations) at random positions, and $\vB_\perp$ is interpolated trilinearly. Dotted lines show the $z^{3}$ (Richardson) and $z^{1}$ (diffusive) scalings. Bottom panel: the ``knee'' position $\zk$---separating Richardson superdiffusion from regular diffusion---for the same $\Lambda$ scan. The knee is defined as the point $\zk$ where the local slope $\rmd\ln\la\Delta r^{2}\ra/\rmd\ln z$ falls through $2$. Error bars are jackknife estimates of the standard error (over snapshots). Dotted lines show the $\Lambda^{3/4}$ and $\Lambda^{2/3}$ scalings of $\lpar$ discussed in \apref{sec:scalings}. Recall that, without $k_{z} = 0$ modes, the system is subcritical when $\Lambda < 2\pi$, meaning that only the rightmost three points are supercritical.}
	\label{fig:slope_scan_mag_rec}
\end{figure}

How one proves such a statement ``experimentally'' in a turbulent system is a complex question---searching for, and tracking in time, reconnection events in a chaotic environment does not appear to be a viable proposition. Here, we follow the view originating from \cite{lazarian99,eyink11rec,eyink13} and summarised in the form that we understand it, in Appendix D.7 of \cite{sch22}, that fast turbulent reconnection is equivalent to fast (independent of resistivity) separation of magnetic field lines---and in particular that, in MHD, they are expected to separate in the same way as Lagrangian fluid ``particles'' do. In standard strong Alfv\'enic turbulence, this separation is expected to follow from the Richardson law \cite{richardson26}: in our notation, the rms perpendicular distance between two Lagrangian particles starting within a small ($\ll \Lperp$, the perpendicular outer scale of the turbulence) distance of each other is
\beq
\Delta r(t) = \left\{ 
\begin{array}{ll}
	\varepsilon^{1/2} t^{3/2}, & \Delta r \lesssim L_{\perp}, \\
	(Dt)^{1/2}, & \Delta r \gtrsim L_{\perp},
\end{array} 
\right.\label{eq:deltar_t}
\eeq
where $\varepsilon$ (from which we drop the $+$ superscript) is the turbulent flux of the $\vZ^{+}$ energy \exref{eq:Zsq} and $D$ is the turbulent diffusivity \exref{eq:Dturb}. The time here is equivalent to distance along the field line by $t \sim z/\vA$ (in RMHD, the limit considered here, there is no difference between $z$ and the distance along the exact field line), so
\beq
\Delta r(z) = \left\{ 
\begin{array}{ll}
	\varepsilon^{1/2} \displaystyle\lt(\frac{z}{\vA}\rt)^{3/2}, & z \lesssim \lpar, \\
	\\
	\displaystyle\lt(\frac{Dz}{\vA}\rt)^{1/2}, & z \gtrsim \lpar,
\end{array} 
\right.\label{eq:deltar_z}
\eeq
where $\lpar$ is the parallel correlation scale of the turbulence. The same result can be obtained by starting from the equation for a field line,
\beq
\frac{\rmd \vr}{\rmd z} = \frac{\vB(\vr)}{B_{0}},
\eeq
from which it follows that
\beq
\frac{\rmd \Delta\vr}{\rmd z} \sim \frac{\dB_{\perp\Delta r}}{B_{0}},
\eeq
where $\dB_{\perp\Delta r}$ is the magnetic-field increment across the distance $\Delta r$---a quantity about which scaling assumptions can be made given a theory of the turbulence in the inertial range.

The validity of \exsand{eq:deltar_t}{eq:deltar_z} is unaffected by whether one assumes the standard Goldreich--Sridhar scheme for an Alfv\'enic cascade or one of its modifications arising from either dynamic alignment or local tearing (see Appendix D.7.4 of \cite{sch22}). While the generalisation to an imbalanced regime is uncertain, as no definitive theory is currently available, we shall take the view that a demonstration that field lines separate superdiffusively at small scales and diffusively at large scales provides a convincing case for fast reconnection.

\Figref{fig:slope_scan_mag_rec} shows that this does indeed happen in all of our simulations without 2D modes, whether supercritical ($\Lambda > 2\pi$) or subcritical ($\Lambda < 2\pi$). The superdiffusive separation in the inertial range appears broadly consistent with the Richardson scaling, $\Delta r \propto z^{3/2}$, whereas at larger $z$ the separation is diffusive, $\Delta r \propto z^{1/2}$. The transition between the two regimes---the ``knee'', at $z = \zk$, shown in \Figref{fig:slope_scan_mag_rec}---occurs when $z \sim 5\vA/N$ in supercritical cases, where $L_{z} > 2\pi\vA/N$, and $z \sim \lpar$ (where $\lpar \gtrsim L_{z}$ is the parallel correlation length) for the subcritical runs, where $L_{z} < 2\pi\vA/N$. Moreover, in the subcritical regime, we find $\zk \propto \Lambda^{0.70\pm0.01}$ for $\Lambda \leq 2.5$, between the scalings $\lpar\kc \propto \Lambda^{2/3}$ and $\Lambda^{3/4}$ predicted in \apref{sec:scalings}.

\section{Discussion}
\label{sec:conc}

We have presented a minimal model of the buoyancy-driven dynamics of an unstably stratified, magnetised plasma in slab geometry, which describes both a magnetised atmosphere under gravity and a plasma confined by curved magnetic field lines, such as a $Z$-pinch. Apart from the dissipation and the perpendicular aspect ratio of the domain, the model has a single parameter, $\Lambda$, defined in \exref{eq:Lambda_def}, which combines the size of the system along the magnetic field, the plasma~$\beta$, and the equilibrium gradients (equivalently, it is the ratio of the Brunt--V\"ais\"al\"a frequency~$N$ to the Alfv\'en frequency~$\vA/L_z$). Depending on the value of $\Lambda$ and on the topological constraints on the magnetic field, the system supports three distinct regimes:
\begin{itemize}
	\item \textbf{Supercritical, high-transport regime (\secref{sec:high})}: when $\Lambda$ exceeds a critical value $\Lambda_{\rm c}$ of order unity ($\Lambda_{\rm c}\approx4$ in \Figsand{fig:parboxscan}{fig:heatflux_subcrit}, somewhat below the value $\Lambda=2\pi$ above which 3D interchange modes become linearly unstable), Alfv\'en waves cannot cross the system before they are decorrelated by nonlinearity. The 2D interchange modes are then broken up by a Kelvin--Helmholtz-type secondary instability that persists at finite $k_z$ (see \secref{sec:sec3D} and \apref{app:3D_sec}). This secondary instability is the leading coherent channel of energy transfer out of the 2D modes into Alfv\'enic fluctuations, while 3D fluctuations near the parallel outer scale $\vA/N$, including linearly stable ones, are also energised directly by the background gradient. The energy is carried to small scales by a standard critically balanced Alfv\'enic MHD cascade. The heat flux \exref{eq:QB} is determined entirely by the interchange motions at the outer scale: the transport is stiff, $\QB\propto L_T^{-3/2}$, and independent of both $B_0$ and $L_z$.
	
	\item \textbf{Supercritical, low-transport regime (\secref{sec:low})}: when $\Lambda<\Lambda_{\rm c}$, Alfv\'en waves cross the box faster than they are decorrelated by nonlinear interactions. The system then transitions to a 2D, electrostatic state characterised by shear layers where zonal flows suppress the instability, interspersed by regions where the buoyancy (temperature) profile flattens, forming a staircase and marginalising the interchange instability. The transport depends on the form of the dissipation (and vanishes in the ideal limit). With Laplacian viscosity, the system goes through predator--prey cycles in which bursts of turbulence are followed by long periods of zonal-flow dominance, and $Q\propto L_T^{-5/4}\nu_\perp^{1/2}$ [see \exref{eq:Q2Dburst}]. With hyperviscosity, a robust zonal-flow pattern and the resulting staircase persist stably, and the transport is non-stiff and proportional to the dissipation coefficient, $Q\propto L_T^{-1}\nu_\perp$ [see \exref{eq:heatflux2D}].
	
	\item \textbf{Subcritical, high-transport regime (\secref{sec:subcrit})}: when $\Lambda<2\pi$ and 2D motions are forbidden (by zeroing out $k_z=0$ modes)---loosely analogous to tying the ends of field lines---all the remaining modes are linearly stable and none of them grows transiently, yet a sufficiently large perturbation triggers a transition to sustained turbulence. This subcritical turbulent saturated state spontaneously breaks the parity symmetry \exref{eq:paritysym} of our system and is strongly imbalanced, with $\la|\vZ^+|^2\ra/\la|\vZ^-|^2\ra \gg 1$. The heat transport is large but not very stiff, $Q\sim\QB\Lambda^{-\alpha}\propto L_T^{-1-(1-\alpha)/2}$, where $\alpha\approx0.7$. We argue that it is enabled by fast magnetic reconnection arising from the turbulent wandering of magnetic field lines~\cite{sch22,lazarian99,eyink11rec,eyink13}.
\end{itemize}

As stated in \secref{sec:context}, our focus has been on basic effects rather than on quantitative transport predictions: the model is local and shearless, driven by fixed gradients rather than fixed fluxes, and dissipated by (hyper)diffusion with the same coefficients for all fields; it also omits compressive, kinetic, and boundary effects. Its purpose is to identify the ways in which interchange-driven turbulence can saturate---by suppressing its own energy input, through zonal shear and local flattening of the gradient, or by sustaining that input and passing the energy to small scales through an Alfv\'enic cascade---and what selects between them: the parameter $\Lambda$ and the modes that the magnetic topology allows.

The most robust result is the simple MHD analogue of the low-to-high transport (``Dimits'') transition at $\Lambda=\Lambda_{\rm c}$. Since the heat flux $Q$ rises to a catastrophic MHD scaling in this transition, $\Lambda=\Lambda_{\rm c}$ acts as an effective limit on the combination of field-line length, $\beta$, and equilibrium gradients. This provides a simple MHD picture of the very large fluxes found in electromagnetic gyrokinetic simulations as $\beta$ approaches a similar limit~\cite{pueschel13,giacomin24}. The subcritical state found in \secref{sec:subcrit} is an example of imbalanced Alfv\'enic turbulence that arises spontaneously in a driven system, with both the energy injection and the degree of imbalance set by the dynamics rather than by external forcing. Alongside reflection-driven turbulence in the solar wind~\cite{chandran19,meyrand23}, it provides a test case for theories of imbalanced turbulence~\cite{sch22}, including the modified critical balance proposed in \apref{app:imb}, and of fast turbulent reconnection.

In the fusion context, our equations describe most directly shearless, closed-field-line configurations with unfavourable curvature: a strongly driven $Z$-pinch (\apref{app:ZMHD}), for which $\Lambda<2\pi$ is the ideal stability criterion for $m=1$ modes~\cite{kadomtsev66,freidberg14}---necessary, our results suggest, but not quite sufficient for low transport---and, approximately, the flux tubes close to the ring magnet of a levitated dipole~\cite{kobayashi09,kobayashi10}. They do not describe the core of a tokamak or stellarator, where magnetic shear and favourable average curvature stabilise ideal interchange modes. They are more loosely relevant to open-field-line systems, such as mirrors~\cite{forest24,endrizzi23} and scrape-off layers~\cite{garcia05,mandell22}, where field lines end on material surfaces; for these, \secref{sec:subcrit} suggests that suppressing flute-like ($k_z=0$) interchange motions, e.g., by line-tying, may not prevent high transport.

The most natural extension of this work is to finite~$\beta$. Our equations are obtained from MHD by ordering out the compressive (slow-mode) fluctuations along the magnetic field, which requires $\beta\gg1$ for a convectively unstable atmosphere and $\beta\ll1$, with a strong pressure gradient ($L_p\sim\beta R\ll R$), for the $Z$-pinch (\apref{app:MHD}). At $\beta\sim1$, these fluctuations couple to the Alfv\'enic and buoyancy dynamics at leading order [see \exsdash{eq:fullSMHD1}{eq:fullSMHD5} and \exsdash{eq:ZPMHD1}{eq:ZPMHD4}]. Both systems then admit equilibria that are linearly stable despite unfavourable gradients. A displaced flux tube must expand or contract to remain in total (thermal plus magnetic) pressure balance with its surroundings, which can stabilise 2D interchange modes. For 3D modes, parallel flows can redistribute plasma along the field lines and so bypass this constraint; these modes are stable under the same condition, $\Lambda<2\pi$, as in our model. Whether such equilibria can sustain subcritical turbulence could therefore be investigated without removing the 2D modes by hand, as we did in \secref{sec:subcrit}. In the fusion context, this question is relevant to levitated dipoles, which rely on compressibility for their interchange stability~\cite{garnier06,boxer10}; more general magnetic geometries could be studied using \exsdash{eq:fullMHD1}{eq:fullMHD5}.

In realistic plasmas, kinetic effects, such as a finite Larmor radius, may shift $\Lambda_{\rm c}$ and make the transition there gradual rather than abrupt (see footnote 10 in \secref{sec:QB}). The gyrokinetic limits derived in \apref{app:GK} provide a route for connecting the regimes found here with electromagnetic gyrokinetic turbulence in curved magnetic fields~\cite{adkins22,zhang26}.

\section*{Acknowledgments}
We thank Mantas Abazorius, Archie Bott, Steve Cowley, Yohei Kawazura, Henrik Latter, Michael Nastac, Sarah Newton, Felix Parra, Patrick Reichherzer, Juan Ruiz Ruiz, Leonard-Petru Turica, and Yujia Zhang for very useful discussions, which helped clarify some of the key physics. WAC also thanks Jonathan Patterson for his assistance in using the Hydra computing cluster at the University of Oxford Department of Physics. WAC was supported by an Oxford--Radcliffe Scholarship in Theoretical Physics from University College, Oxford, the UKAEA, and a James Fairfax--Oxford Australia Scholarship. The work of MAB, PGI, and AAS was supported in part by the UK EPSRC Programme Grant EP/R034737/1; the work of AAS and WAC was also supported in part by the Simons Foundation via the Simons Investigator award to AAS. The work of TA was supported in part by the Laboratory Directed Research and Development (LDRD) Program at the Princeton Plasma Physics Laboratory for the U.S.~Department of Energy under Contract No.~DE-AC02-09CH11466. The United States Government retains a non-exclusive, paid-up, irrevocable, world-wide license to publish or reproduce the published form of this manuscript, or allow others to do so, for United States Government purposes.

During the development and revision of this work, WAC used OpenAI ChatGPT (including GPT-5.6 Sol and GPT-6 Sol), Anthropic Claude (including Opus 5.5 and Opus 5.6), and Google Gemini (including 3.1 Pro) for checking algebra, discussing physical interpretation of results, assistance in designing and reviewing numerical diagnostics and code, and editing the manuscript.
\appendix
\renewcommand{\thesection}{Appendix~\Alph{section}}

\section{Derivations of model equations}
\label{app:eqns}

In this appendix, we derive \exsdash{eq:Phi}{eq:a} from MHD (\apref{app:MHD}) and from gyrokinetics (\apref{app:GK}). In \apref{app:MHD}, we start from a general set of reduced-MHD equations for pressure-balanced fluctuations in an inhomogeneous equilibrium~\cite{squire26transport} and specialise them, first, to an unstably stratified atmosphere with a straight magnetic field (\apref{app:sMHD}) and, second, to a $Z$-pinch (\apref{app:ZMHD}). In \apref{app:GK}, we show that the same equations also arise from two collisional fluid models derived from gyrokinetics in a curved slab, one with a strong ETG drive and hot ions~\cite{adkins22} (\apref{app:toby_derivation}), the other with a strong ITG drive and cold ions~\cite{zhang26} (\apref{app:yujia_derivation}).

\subsection{Derivations from MHD}
\label{app:MHD}

Our starting point is the system of equations derived in \cite{squire26transport} (see their Appendix A), which describes pressure-balanced, anisotropic fluctuations in a strong magnetic field $\vB_{0} = B_{0}\vb_{0}$ of arbitrary geometry, in the presence of gravity and of an equilibrium flow $\vU = U\vb_{0}$ along the field. It is obtained from the equations of ideal MHD,
\bea
\frac{\partial \rho}{\partial t} + \vdel\cdot\left(\rho\vu\right) = 0, \label{eq:MHD1}\\
\rho\lt(\frac{\partial\vu}{\partial t} + \vu\cdot\vdel\vu\rt) = -\vdel\lt(p + \frac{B^{2}}{8\pi}\rt) + \frac{\vB\cdot\vdel\vB}{4\pi}\nonumber\\
\qquad\qquad\qquad\qquad\qquad\qquad\quad - \rho\vdel\Phi_{\rm grav},\label{eq:MHD2}\\
\frac{\partial \vB}{\partial t} = \vdel\times\lt(\vu\times\vB\rt),\label{eq:MHD3}\\
\frac{\partial p}{\partial t} + \vu\cdot\vdel p = -\gamma p\vdel\cdot\vu,\label{eq:MHD4}
\eea
by the standard RMHD procedure~\cite{sch09}, generalised to an inhomogeneous equilibrium. Here $\Phi_{\rm grav}$ is the gravitational potential and $\gamma$ is the ratio of specific heats (in general, an order-unity quantity). The amplitudes of the fluctuations, their frequency and anisotropy, and the inverse scale lengths of the equilibrium (normalised by the perpendicular wavenumber of the fluctuations) are all ordered small:
\bea
\epsilon \sim \frac{\kpar}{\kperp} \sim \frac{\omega}{\kperp\vA} \sim \frac{\drho}{\rho_{0}} \sim \frac{\dpr}{p_{0}} \sim \frac{|\dvB|}{B_{0}} \sim \frac{|\vu|}{\vA}\nonumber\\
\qquad\qquad\qquad\qquad\qquad\ \ \sim \frac{\kappa}{\kperp} \sim \frac{\mathcal{K}}{\kperp} \ll 1, \label{eq:RMHD_ordering}
\eea
with $\beta\sim1$ and $U\sim\vA\sim\cs$, where $\vA = B_{0}/\sqrt{4\pi\rho_{0}}$ and $\cs = \sqrt{\gamma p_{0}/\rho_{0}}$. In \exref{eq:RMHD_ordering}, $\vu$ (and $\vuperp$ and $\upar$ hereafter) denotes the fluctuating velocity, i.e., the total velocity in \exsdash{eq:MHD1}{eq:MHD4} minus $U\vb_{0}$; $\kappa = |\vkappa|$ is the curvature of the equilibrium field lines, $\vkappa = \vb_{0}\cdot\vdel\vb_{0}$, and $\mathcal{K}$ stands for the inverse gradient scale length of any equilibrium quantity [formally defined in \exref{eq:RMHD_defs}]. Thus, the equilibrium varies on scales comparable to the parallel wavelength of the fluctuations and much larger than their perpendicular wavelength, and fast magnetosonic waves, whose frequencies are $\sim\kperp\vA\gg\omega$, are ordered out.

The equilibrium and fluctuating parts of all fields are separated by averaging over perpendicular scales intermediate between $\kperp^{-1}$ and the equilibrium scale length, and over times long compared with $\omega^{-1}$. At $\rmO(\epsilon)$, the averaged equations give the equilibrium force balance, whose components perpendicular and parallel to $\vb_{0}$ are
\bea
\vA^{2}\lt(\vkappa - \vKprp{B}\rt) - \frac{\cs^{2}}{\gamma}\vKprp{p} = -\vgeff, \label{eq:RMHD_forcebal}\\
-\frac{\cs^{2}}{\gamma}\Kpar{p} = -\geff, \label{eq:RMHD_forcebal_par}
\eea
where $\vgeff + \geff\vb_{0} = -U^{2}\lt(\vkappa + \Kpar{U}\vb_{0}\rt) - \vdel\Phi_{\rm grav}$ is the effective gravitational acceleration, which includes the centrifugal and linear accelerations of the flow; all $\mathcal{K}$'s are defined in \exref{eq:RMHD_defs}. The fluctuating parts of the $\rmO(\epsilon)$ equations give perpendicular pressure balance,
\beq
\frac{\dpr}{p_{0}} = -\frac{2}{\beta}\frac{\dBpar}{B_{0}}, \label{eq:RMHD_pressbal}
\eeq
and $\vdperp\cdot\vuperp = \vdperp\cdot\dvBperp = 0$, so we may write
\beq
\vuperp = \vb_{0}\times\vdel\Phi,\quad \frac{\dvBperp}{\sqrt{4\pi\rho_{0}}} = \vb_{0}\times\vdel\Psi, \label{eq:RMHD_potentials}
\eeq
which is a more general form of \exref{eq:streamfunctions}. At $\rmO(\epsilon^{2})$, the $\vb_{0}$ component of the curl of the momentum equation \exref{eq:MHD2}, which eliminates the second-order correction to \exref{eq:RMHD_pressbal}, and the perpendicular part of the induction equation \exref{eq:MHD3} give equations for the Alfv\'enic fluctuations ($\Phi$ and~$\Psi$). The parallel components of the momentum and induction equations, combined with the continuity \exref{eq:MHD1} and pressure \exref{eq:MHD4} (equivalently, entropy) equations, and with \exref{eq:RMHD_pressbal}, give equations for the compressive fluctuations ($\dBpar$, $\drho$, and $\upar$). In the case of no equilibrium flow, the equations become [equations (A38a,b) and (A43--A45) of \cite{squire26transport} with $U = 0$]
\bea
\frac{\rmd}{\rmd t}\dperp^{2}\Phi = \vA\dpar\dperp^{2}\Psi - \vA\Kpar{\vA}\dperp^{2}\Psi\nonumber\\
\quad - 2\vA^{2}\left(\vb_{0}\times\vkappa\right)\cdot\vdel\frac{\dBpar}{B_{0}} - \left(\vb_{0}\times\vgeff\right)\cdot\vdel\frac{\drho}{\rho_{0}}, \label{eq:fullMHD1}\\
\frac{\rmd\Psi}{\rmd t} = \vA\vb_{0}\cdot\vdel\Phi + \vA\Kpar{B}\Phi, \label{eq:fullMHD2}\\
\lt(1 + \frac{\vA^{2}}{\cs^{2}}\rt)\frac{\rmd}{\rmd t}\frac{\dBpar}{B_{0}} = \dpar\upar + \lt(\frac{\Kpar{p}}{\gamma} - \Kpar{B}\rt)\upar \nonumber\\
\qquad\qquad\qquad - \vuperp\cdot\lt(\vkappa + \vKprp{B} - \frac{\vKprp{p}}{\gamma}\rt), \label{eq:fullMHD3}\\
\lt(1 + \frac{\cs^{2}}{\vA^{2}}\rt)\frac{\rmd}{\rmd t}\frac{\drho}{\rho_{0}} = - \dpar\upar \nonumber\\
\quad + \vuperp\cdot\lt[\vkappa + \vKprp{B} + \frac{\cs^{2}}{\gamma\vA^{2}}\vKprp{p} - \lt(1 + \frac{\cs^{2}}{\vA^{2}}\rt)\vKprp{\rho}\rt]\nonumber\\
\qquad\qquad\qquad + \lt(\frac{\cs^{2}}{\gamma\vA^{2}}\Kpar{s} - \Kpar{\rho} + \Kpar{B}\rt)\upar, \label{eq:fullMHD4}\\
\frac{\rmd\upar}{\rmd t} = \vA^{2}\dpar\frac{\dBpar}{B_{0}} + \frac{\drho}{\rho_{0}}\geff + \vA^{2}\frac{\dvBperp}{B_{0}}\cdot\lt(\vKprp{B} - \vkappa\rt)\nonumber\\
\qquad\qquad\qquad\qquad\qquad\quad + 2\vA^{2}\Kpar{B}\frac{\dBpar}{B_{0}}, \label{eq:fullMHD5}
\eea
where
\bea
\frac{\rmd}{\rmd t} = \frac{\dd}{\dd t} + \vuperp\cdot\vdel, \quad \dpar = \vb_{0}\cdot\vdel + \frac{\dvBperp}{B_{0}}\cdot\vdel, \label{eq:RMHD_ops}
\eea
and, for any equilibrium quantity $G_{0}$, 
\bea
\Kpar{G} = \vb_{0}\cdot\vdel\ln G_{0},\quad \vKprp{G} = \vdperp\ln G_{0}, \label{eq:RMHD_defs}
\eea
and $\mathcal{K}_{s} = \mathcal{K}_{p} - \gamma\mathcal{K}_{\rho}$ (the entropy gradient, with $s = p/\rho^{\gamma}$), $\mathcal{K}_{\beta} = \mathcal{K}_{p} - 2\mathcal{K}_{B}$, and $\mathcal{K}_{\vA} = \mathcal{K}_{B} - \mathcal{K}_{\rho}/2$. Note that, by \exref{eq:RMHD_potentials},
\bea
\vuperp\cdot\vdel\Psi = -\vA\frac{\dvBperp}{B_{0}}\cdot\vdel\Phi\nonumber\\
\hence \frac{\rmd\Psi}{\rmd t} - \vA\vb_{0}\cdot\vdel\Phi = \frac{\dd\Psi}{\dd t} - \vA\dpar\Phi.\nonumber
\eea

Equations \exsand{eq:fullMHD1}{eq:fullMHD2} describe the Alfv\'enic fluctuations and \exsdash{eq:fullMHD3}{eq:fullMHD5} the compressive (slow-mode and entropy-mode) ones. The nonlinearities, contained in $\rmd/\rmd t$ and $\dpar$, are the same as in standard RMHD, to which \exsdash{eq:fullMHD1}{eq:fullMHD5} reduce in a homogeneous equilibrium (straight, uniform field, uniform $\rho_{0}$ and $p_{0}$, and no gravity), the compressive fluctuations then being passively advected by the Alfv\'enic ones~\cite{sch09}. In an inhomogeneous equilibrium, the field-line curvature, the (effective) gravity, and the equilibrium gradients couple the two sets of fluctuations linearly, and it is through these couplings that buoyancy enters. In what follows, we specialise \exsdash{eq:fullMHD1}{eq:fullMHD5} to two equilibria, in which buoyancy is provided by gravity (\apref{app:sMHD}) and by field-line curvature (\apref{app:ZMHD}), respectively.

\subsubsection{Unstably stratified MHD atmosphere.}
\label{app:sMHD}

Consider an atmosphere threaded by a straight, uniform magnetic field $\vB_{0} = B_{0}\vz$, in uniform gravity $-g\vx$ (i.e., $\Phi_{\rm grav} = gx$), with equilibrium pressure $p_{0}(x)$ and density $\rho_{0}(x)$ (see, e.g., section 16.2.8 of \cite{schKT}). We define the pressure, density, and entropy scale heights
\bea
\frac{1}{L_{p}} = -\frac{\rmd\ln p_{0}}{\rmd x},\quad \frac{1}{L_{\rho}} = -\frac{\rmd\ln\rho_{0}}{\rmd x},\nonumber\\
\frac{1}{L_{s}} = -\frac{\rmd\ln s_{0}}{\rmd x} = \frac{1}{L_{p}} - \frac{\gamma}{L_{\rho}}, \label{eq:Ls_def}
\eea
so $\vKprp{p} = -\vx/L_{p}$, $\vKprp{\rho} = -\vx/L_{\rho}$, and $\vKprp{s} = -\vx/L_{s}$. In this geometry, $\vkappa = \vKprp{B} = 0$, $\Kpar{G} = 0$ for all $G$, $\vgeff = -g\vx$, and $\geff = 0$, so the force balance \exref{eq:RMHD_forcebal} gives
\beq
g = \frac{\cs^{2}}{\gamma L_{p}}, \label{eq:forcebalance}
\eeq
the expression for $g$ quoted in \secref{sec:model}. Using $\vb_{0} = \vz$, $u_{x} = -\dd\Phi/\dd y$, and $\cs^{2}/\vA^{2} = \beta\gamma/2$, we find that \exsdash{eq:fullMHD1}{eq:fullMHD5} become
\bea
\frac{\rmd}{\rmd t}\dperp^{2}\Phi = \vA\dpar\dperp^{2}\Psi - \frac{\dd a}{\dd y}, \label{eq:fullSMHD1}\\
\frac{\dd\Psi}{\dd t} = \vA\dpar\Phi, \label{eq:fullSMHD2}\\
\frac{\rmd a}{\rmd t} = -N^{2}\frac{\dd\Phi}{\dd y} + \frac{g}{1 + \beta\gamma/2}\dpar\upar, \label{eq:fullSMHD3}\\
\lt(1 + \frac{2}{\beta\gamma}\rt)\frac{\rmd}{\rmd t}\frac{\dBpar}{B_{0}} = \dpar\upar + \frac{1}{\gamma L_{p}}\frac{\dd\Phi}{\dd y}, \label{eq:fullSMHD4}\\
\frac{\rmd\upar}{\rmd t} = \vA^{2}\dpar\frac{\dBpar}{B_{0}}, \label{eq:fullSMHD5}
\eea
where $\rmd/\rmd t$ and $\dpar$ are as in \exref{eq:nlin}, $a = -g\drho/\rho_{0}$ is the buoyancy field, and
\beq
N^{2} = \frac{g}{\LI},\quad \frac{1}{\LI} = \frac{1}{\gamma L_{s}} - \frac{1}{1 + \beta\gamma/2}\frac{1}{\gamma L_{p}}. \label{eq:L2def}
\eeq

Equations \exsand{eq:fullSMHD1}{eq:fullSMHD2} are the same as \exsand{eq:Phi}{eq:Psi}, and \exref{eq:fullSMHD3} becomes \exref{eq:a} if its last term, which couples the buoyancy to the parallel compressive dynamics, is negligible. For linear 2D perturbations ($\kpar = 0$), this term vanishes, so $N$ is the growth rate of interchange modes [see \exref{eq:DR_ideal} with $k_{y} = \kperp$]: it is the Brunt--V\"ais\"al\"a frequency of a magnetised atmosphere, including the stabilising effect of magnetic pressure, which, through pressure balance, limits the expansion of a rising flux tube across the field~\cite{goedbloed04,squire26transport}. At $\kpar\neq0$, we estimate $\dpar\upar$ from \exsand{eq:fullSMHD4}{eq:fullSMHD5} with $\omega\sim\kpar\vA$: \exref{eq:fullSMHD5} gives $\upar\sim\vA\dBpar/B_{0}$, so $\dpar\upar\sim\omega\dBpar/B_{0}$, whereupon \exref{eq:fullSMHD4} gives $\dpar\upar\sim[\beta/(1+\beta)]k_{y}\Phi/L_{p}$. Therefore, up to factors of order unity, the ratio of the last term on the right-hand side of \exref{eq:fullSMHD3} to the first is
\beq
\frac{\LI}{L_{p}}\frac{\beta}{(1 + \beta)^{2}}, \label{eq:decoupling}
\eeq
and \exsdash{eq:fullSMHD1}{eq:fullSMHD3} decouple from \exsand{eq:fullSMHD4}{eq:fullSMHD5} when this factor is small. This can happen in two ways.

The first is the high-$\beta$ limit. If $\beta\gg1$ and $\LI\sim L_{p}$, \exref{eq:decoupling} is $\sim1/\beta\ll1$, and \exref{eq:L2def} gives $1/\LI\approx1/\gamma L_{s}$, i.e.,
\beq
N^{2} = \frac{g}{\gamma L_{s}} = \frac{\cs^{2}}{\gamma^{2}L_{p}L_{s}},
\eeq
which is the usual Brunt--V\"ais\"al\"a frequency given in \secref{sec:model}, and \exsdash{eq:fullSMHD1}{eq:fullSMHD3} become \exsdash{eq:Phi}{eq:a}. Physically, at high $\beta$, pressure balance \exref{eq:RMHD_pressbal} makes the displacements effectively isobaric, so the buoyancy is set by the entropy perturbation, $a\approx(g/\gamma)\ds/s_{0}$, which is advected across the entropy gradient. In this limit, $\kpar\sim N/\vA\sim\beta^{1/2}/L_{p}\gg1/L_{p}$ and $\drho/\rho_{0}\sim\dBpar/B_{0}\sim\upar/\vA\sim\beta^{-1/2}\uperp/\vA$, i.e., the equilibrium gradients are weak compared to $\kpar$ and the compressive fluctuations are small compared with the Alfv\'enic ones, so this is a subsidiary limit of \exref{eq:RMHD_ordering}.

The second way to make \exref{eq:decoupling} small is to let $\beta\lesssim1$ and $1/\LI\gg\beta/L_{p}$. Since, by \exsand{eq:Ls_def}{eq:L2def},
\beq
\frac{1}{\LI} = \frac{\beta/2}{1 + \beta\gamma/2}\frac{1}{L_{p}} - \frac{1}{L_{\rho}},
\eeq
this requires the density-gradient contribution to dominate, so $1/\LI\approx-1/L_{\rho}$, and \exsdash{eq:Phi}{eq:a} are recovered with $N^{2}\approx-g/L_{\rho}$ in place of the expression given in \secref{sec:model}. Instability ($N^{2}>0$) then requires $1/L_{\rho}<0$, i.e., heavier fluid supported against gravity by lighter fluid: a magnetic Rayleigh--Taylor configuration rather than a convectively unstable atmosphere. This does not mean that a $\beta\lesssim1$ atmosphere with a flat density profile is stable [it has $N^{2}>0$, by \exref{eq:L2def}], only that its 3D dynamics involve the compressive fluctuations at leading order and are not described by \exsdash{eq:Phi}{eq:a}.

\subsubsection{MHD $Z$-pinch.}
\label{app:ZMHD}

We now set $\Phi_{\rm grav} = 0$, and consider a $Z$-pinch, $\vB_{0} = B_{0}(R)\vtheta$, in cylindrical coordinates $(R,\theta,Z)$, with all equilibrium quantities depending only on $R$. Then $\Kpar{G} = 0$ for all $G$, $\vgeff = 0$, $\geff = 0$, and $\vkappa = -\vhR/R$; we write $\vKprp{p} = -\vhR/L_{p}$ and $\vKprp{\rho} = -\vhR/L_{\rho}$. The force balance \exref{eq:RMHD_forcebal} becomes
\bea
\vKprp{B} = \vkappa - \frac{\beta}{2}\vKprp{p}\nonumber\\
\hence \frac{1}{L_{B}} \equiv -\frac{\rmd\ln B_{0}}{\rmd R} = \frac{1}{R} - \frac{\beta}{2L_{p}}. \label{eq:ZP_forcebal}
\eea
Using $\vuperp\cdot\vhR = \dd\Phi/\dd Z$, $\vA\dvBperp\cdot\vhR/B_{0} = \dd\Psi/\dd Z$, and $\vb_{0}\times\vkappa = \vhZ/R$, we find that \exsdash{eq:fullMHD1}{eq:fullMHD3} and \exref{eq:fullMHD5} become
\bea
\frac{\rmd}{\rmd t}\dperp^{2}\Phi = \vA\dpar\dperp^{2}\Psi - \frac{2\vA^{2}}{R}\frac{\dd}{\dd Z}\frac{\dBpar}{B_{0}}, \label{eq:ZPMHD1cyl}\\
\frac{\dd\Psi}{\dd t} = \vA\dpar\Phi, \label{eq:ZPMHD2cyl}\\
\lt(1 + \frac{2}{\beta\gamma}\rt)\frac{\rmd}{\rmd t}\frac{\dBpar}{B_{0}} = \lt[\frac{2}{R} - \frac{1}{\gamma L_{p}}\lt(1 + \frac{\beta\gamma}{2}\rt)\rt]\frac{\dd\Phi}{\dd Z}\nonumber\\
\qquad\qquad\qquad\qquad\qquad\qquad + \dpar\upar, \label{eq:ZPMHD3cyl}\\
\frac{\rmd\upar}{\rmd t} = \vA^{2}\dpar\frac{\dBpar}{B_{0}} + \frac{\beta\vA}{2L_{p}}\frac{\dd\Psi}{\dd Z}, \label{eq:ZPMHD4cyl}
\eea
where
\bea
\frac{\rmd f}{\rmd t} = \frac{\dd f}{\dd t} + \frac{\dd\Phi}{\dd Z}\frac{\dd f}{\dd R} - \frac{\dd\Phi}{\dd R}\frac{\dd f}{\dd Z},\nonumber\\
\dpar f = \frac{1}{R}\frac{\dd f}{\dd\theta} + \frac{1}{\vA}\lt(\frac{\dd\Psi}{\dd Z}\frac{\dd f}{\dd R} - \frac{\dd\Psi}{\dd R}\frac{\dd f}{\dd Z}\rt).\nonumber
\eea
The density perturbation is a spectator: without gravity coupling $\drho$ to the velocity fluctuations, \exref{eq:fullMHD4} decouples from the other four equations. Since the perpendicular extent of the domain is small compared to $R$, we may treat $R$ as constant in the prefactors and introduce local Cartesian coordinates via
\beq
\frac{\dd}{\dd x} = \frac{\dd}{\dd R},\quad \frac{\dd}{\dd y} = -\frac{\dd}{\dd Z},\quad \frac{\dd}{\dd z} = \frac{1}{R}\frac{\dd}{\dd\theta}, \label{eq:ZP_cart}
\eeq
so that $\vz = \vb_{0}$. Then \exsdash{eq:ZPMHD1cyl}{eq:ZPMHD4cyl} become
\bea
\frac{\rmd}{\rmd t}\dperp^{2}\Phi = \vA\dpar\dperp^{2}\Psi + \frac{2\vA^{2}}{R}\frac{\dd}{\dd y}\frac{\dBpar}{B_{0}}, \label{eq:ZPMHD1}\\
\frac{\dd\Psi}{\dd t} = \vA\dpar\Phi, \label{eq:ZPMHD2}\\
\lt(1 + \frac{2}{\beta\gamma}\rt)\frac{\rmd}{\rmd t}\frac{\dBpar}{B_{0}} = \lt[\frac{1}{\gamma L_{p}}\lt(1 + \frac{\beta\gamma}{2}\rt) - \frac{2}{R}\rt]\frac{\dd\Phi}{\dd y}\nonumber\\
\qquad\qquad\qquad\qquad\qquad\qquad\quad + \dpar\upar, \label{eq:ZPMHD3}\\
\frac{\rmd\upar}{\rmd t} = \vA^{2}\dpar\frac{\dBpar}{B_{0}} - \frac{\beta\vA}{2L_{p}}\frac{\dd\Psi}{\dd y}, \label{eq:ZPMHD4}
\eea
with $\rmd/\rmd t$ and $\dpar$ as in \exref{eq:nlin}. Besides a $Z$-pinch, this set of equations could also be used to model the fluid dynamics in circular flux tubes close to the ring magnet in a levitated dipole~\cite{kobayashi09,kobayashi10}. For linear 2D perturbations ($\kpar = 0$), the $\dpar\upar$ term vanishes, and \exsand{eq:ZPMHD1}{eq:ZPMHD3} describe interchange modes growing at the rate $Nk_{y}/\kperp$, where
\bea
N^{2} = \frac{2\cs^{2}}{R}\lt(\frac{1}{\gamma L_{p}} - \frac{2}{R}\frac{1}{1 + \beta\gamma/2}\rt). \label{eq:BV_MHD2}
\eea
The instability condition, $N^{2} > 0$, is equivalent to the Kadomtsev threshold for interchange instability~\cite{kadomtsev66}
\bea
\frac{R}{L_{p}}>\frac{4\gamma}{2 + \beta\gamma}.\label{eq:Kadomtsev}
\eea

In a $Z$-pinch, the field lines close on themselves after a distance $2\pi R$, so 3D perturbations have~$\kpar = m/R$ for integers $m\neq0$, and we must order
\bea
\kpar R\sim1,\label{eq:Zpinch_ordering}
\eea
which we refer to as the $Z$-pinch ordering. Ordering
\beq
\omega\sim N\sim\kpar\vA\sim\kperp\uperp \label{eq:freqs_ordering}
\eeq
then requires $NR/\vA\sim1$. Since, by \exref{eq:BV_MHD2},
\beq
\frac{N^{2}R^{2}}{\vA^{2}} = \frac{\beta R}{L_{p}} - \frac{2\beta\gamma}{1 + \beta\gamma/2},
\eeq
at $\beta\ll1$ the $Z$-pinch ordering \exref{eq:Zpinch_ordering} requires $L_{p}\sim\beta R\ll R$, i.e., a strongly driven $Z$-pinch, far above the Kadomtsev threshold \exref{eq:Kadomtsev}. Assuming isotropy, $\kperp\sim k_{x}\sim k_{y}$, the first term on the right-hand side of \exref{eq:ZPMHD3} is then $\sim\uperp/\gamma L_{p}$, and the ratio of the second term to the first is $\sim\beta\upar/\uperp$. To estimate $\upar$ from \exref{eq:ZPMHD4}, we note that \exref{eq:ZPMHD1}, \exref{eq:freqs_ordering}, and the $Z$-pinch ordering \exref{eq:Zpinch_ordering} imply
\beq
\uperp \sim \vA\frac{\dBperp}{B_{0}} \sim \vA\frac{\dBpar}{B_{0}},
\eeq
so the ratio of the second to the first term on the right-hand side of \exref{eq:ZPMHD4} is $\sim\beta R/L_{p}\sim1$, and $\upar\sim\vA\dBpar/B_{0}\sim\uperp$. Therefore, the coupling to $\upar$ is $\rmO(\beta)$, and \exsdash{eq:ZPMHD1}{eq:ZPMHD3} decouple from \exref{eq:ZPMHD4} in the subsidiary limit $\beta\ll1$ [with $\epsilon\ll\beta$ in \exref{eq:RMHD_ordering}, so that $1/\kperp L_{p}\sim\dpr/p_{0}\sim\epsilon/\beta\ll1$ and the expansion leading to \exsdash{eq:fullMHD1}{eq:fullMHD5} remains valid]. The $2/R$ terms in \exsand{eq:ZPMHD3}{eq:BV_MHD2} are also $\rmO(\beta)$ in this limit, so, defining
\beq
a = -\frac{2\vA^{2}}{R}\frac{\dBpar}{B_{0}} = \frac{2\cs^{2}}{\gamma R}\frac{\dpr}{p_{0}},\quad N^{2} = \frac{2\cs^{2}}{\gamma L_{p}R}, \label{eq:a_def_MHD}
\eeq
we recover \exsdash{eq:Phi}{eq:a}, the buoyancy now being the pressure perturbation acted upon by the field-line curvature. This agrees with the gyrokinetic derivation (\apref{app:toby_derivation}): there, $L_{B} = R$, and the pressure gradient and perturbation are those of the electron temperature, so $(\cs^{2}/\gamma)\dpr/p_{0} = \dpr/\rho_{0} = Z\dT_{e}/m_{i}$ and $\cs^{2}/\gamma L_{p} = -\rho_{0}^{-1}\rmd p_{0}/\rmd x = ZT_{0e}/m_{i}L_{T_{e}}$, whereupon $a$ and $N^{2}$ in \exref{eq:a_def_MHD} become those in \exref{eq:a_def}.

\subsection{Derivations from gyrokinetics}
\label{app:GK}

We now show that \exsdash{eq:Phi}{eq:a} also arise as long-wavelength, strong-gradient limits of two collisional fluid models derived from gyrokinetics: one with a strong electron-temperature gradient and ions and electrons of comparable temperatures~\cite{adkins22} (\apref{app:toby_derivation}), the other with a strong ion-temperature gradient and cold ions~\cite{zhang26} (\apref{app:yujia_derivation}). Both models are formulated in a curved slab: the equilibrium magnetic field $\vB_{0} = B_{0}\vz$ has gradient scale length $L_{B}$ and curvature $\vz\cdot\vdel\vz = -\vx/R$, which enter only through the magnetic drifts and the equilibrium pressure balance. For $\kperp R\gg1$, this is the local approximation to a $Z$-pinch, with $x$ the radial and $z$ the azimuthal coordinate. The parent ordering of~\cite{adkins22} has $\kpar R\sim\sqrt{\beta_{e}}\ll1$, which is inconsistent with field lines that close after a distance $2\pi R$ and so with the $Z$-pinch ordering \exref{eq:Zpinch_ordering}. As noted in~\cite[section~2.2]{zhang26}, this can be remedied by allowing a vanishingly small $y$ component of $\vB_{0}$, so that the field lines do not close, as on the outboard side of a tokamak with a large safety factor. The limit taken in \apref{app:toby_derivation} retains $\kpar R\ll1$, so it describes such a curved slab rather than a $Z$-pinch. In contrast, the finite-$\beta_{e}$ model of~\cite{zhang26} allows $\kpar R\sim1$. In \apref{app:yujia_derivation}, we show that, at long wavelengths, it reduces to the MHD $Z$-pinch equations of \apref{app:ZMHD}, and then take the same limit as there, retaining $\kpar R\sim1$, so the result applies to a $Z$-pinch.

\subsubsection{Gyrokinetic plasma in a curved slab with electron temperature gradient.}
\label{app:toby_derivation}

We begin with the system of equations \cite[Appendix~A, equations (A88)--(A90)]{adkins22}
\bea
\frac{\rmd}{\rmd t}\frac{\dn_{e}}{n_{0e}} + \dpar \upare\nonumber\\
\label{eq:TA1} + \frac{\rho_{e}\vthe}{L_{B}}\frac{\dd}{\dd y}\lt(\frac{\dn_{e}}{n_{0e}} - \varphi + \frac{\dT_e}{T_{0e}}\rt) = -\frac{\rho_{e}\vthe}{2L_{n}}\frac{\dd\varphi}{\dd y},\\
\frac{\rmd \mathcal{A}}{\rmd t} + \frac{\vthe}{2}\frac{\dd\varphi}{\dd z} = \frac{\vthe}{2}\dpar\lt(\frac{\dn_{e}}{n_{0e}} + \frac{\dT_e}{T_{0e}}\rt)\nonumber\\
\label{eq:TA2} - \frac{\rho_{e}\vthe}{2}\lt(\frac{1}{L_{n}} + \frac{1}{L_{T_e}}\rt)\frac{\dd \mathcal{A}}{\dd y} + \nu_{ei}d_{e}^{2}\dperp^{2}\mathcal{A},\\
\frac{\rmd}{\rmd t}\frac{\dT_{e}}{T_{0e}} - \kappa\dpar^{2}\log T_{e} + \frac{2}{3}\dpar\upare\nonumber\\
+ \frac{2}{3}\frac{\rho_{e}\vthe}{L_{B}}\frac{\dd}{\dd y}\lt(\frac{\dn_{e}}{n_{0e}} - \varphi + \frac{7}{2}\frac{\dT_{e}}{T_{0e}}\rt)\nonumber\\
\label{eq:TA3}\qquad\qquad\qquad\qquad\quad\quad = -\frac{\rho_{e}\vthe}{2L_{T_e}}\frac{\dd\varphi}{\dd y},
\eea
where $\dn_{e}/n_{0e}$ is the electron density perturbation, $\upare$ is the electron flow velocity parallel to the mean magnetic field, $\varphi = e\phi/T_{0e}$ is the normalised electrostatic potential, $\mathcal{A} = \Apar/\rho_{e}B_{0}$ is the normalised parallel component of the magnetic vector potential, $\rho_{e}=\vthe/\Omega_{e}$ is the electron Larmor radius, $\Omega_{e} = eB_{0}/m_{e}c$ is the electron Larmor frequency, $\vthe=\sqrt{2T_{0e}/m_{e}}$ is the electron thermal speed ($\rho_{i}$, $\Omega_{i}$ and $\vthi$ are defined similarly, with $Ze$, the charge of an ion, appearing in the numerator of $\Omega_{i}$), $\nu_{ei}$ is the electron-ion collision frequency, $\kappa = 5\vthe^{2}/18\nu_{e}$ is the electron thermal diffusivity, where $\nu_{e} = \nu_{ei} + \nu_{ee}$ and $\nu_{ss'}$ is the frequency of collisions between species $s$ and $s'$, $d_{e} = \rho_{e}/\sqrt{\beta_{e}}$ is the electron skin depth, $L_{n}$ and $L_{T_{s}}$ are the gradient scale lengths of the equilibrium density and temperature, respectively, of species $s$, defined as in \exref{eq:a_def}, and $T_{e} = T_{0e} + \dT_{e}$ is the exact (total) electron temperature, whose parallel gradient includes the variation of $T_{0e}$ along the perturbed field lines:
\beq
\dpar\log T_{e} = \dpar\frac{\dT_{e}}{T_{0e}} - \frac{\rho_{e}}{L_{T_{e}}}\frac{\dd\mathcal{A}}{\dd y}. \label{eq:gradparlogTe}
\eeq
The convective derivative $\rmd/\rmd t$ and parallel derivative $\dpar$ are defined as in \exref{eq:nlin}, with
\beq
\vuperp = \frac{\rho_{e}\vthe}{2}\vz\times\vdperp\varphi,\ \ \frac{\dvBperp}{B_{0}} = -\rho_{e}\vz\times\vdperp\mathcal{A}. \label{eq:nldefs1}
\eeq

These equations describe the low-frequency, anisotropic ($\kpar \ll \kperp$) dynamics of a strongly magnetised plasma consisting of electrons and a single species of ions with charge $Ze$, where $Z \sim 1$ and $\tau = T_{0i}/T_{0e} \sim 1$; the ions enter only through the quasineutrality condition \exref{eq:qn} below. The equations are derived in the low-beta (but not electrostatic) and collisional limit of gyrokinetics, which leads to Alfv\'enic perturbations being retained, but not compressive ones. Concretely, the equilibrium scale lengths are ordered as
\beq
L_{T_{e}} \sim L_{T_{i}} \sim L_{B} \sim R \sim L_{n}, \label{eq:Ls}
\eeq
the fluctuation scale lengths as
\beq
\kperp\rho_{i} \sim 1,\quad \kpar L_{B} \sim \sqrt{\beta_{e}} \ll 1, \label{eq:ks}
\eeq
and the frequencies as
\bea
\lt(\kperp d_{e}\rt)^{2}\nu_{ei} \sim \omega_{de} \sim \omega_{*e} \sim \omega_{*i} \sim \omega \sim \kappa\kpar^{2} \nonumber\\
\qquad\qquad\qquad\qquad\qquad\quad \ll\kpar\vthe \ll\nu_{ei}, \label{eq:freqs}
\eea
where $\omega_{de} = k_{y}\rho_{e}\vthe/2L_{B}$ is the magnetic-drift frequency, and $\omega_{*e} = k_{y}\rho_{e}\vthe/2L_{T_{e}}$ and $\omega_{*i} = k_{y}\rho_{i}\vthi/2L_{T_{i}}$ are the electron and ion drift frequencies. The expansion parameters are ordered as
\beq
\sqrt{\frac{m_{e}}{m_{i}}} \sim \kperp\rho_{e} \sim \chi^{-1}\sqrt{\beta_{e}} \ll \sqrt{\beta_{e}} \ll \chi^{-1} \ll 1, \label{eq:expansion}
\eeq
where $\chi^{-1} \equiv \sqrt{\beta_{e}}\lambda_{e}/L_{B}$, which, under \exref{eq:ks}, is the ratio $\kpar\lambda_{e}$ of the electron mean free path $\lambda_{e} = \vthe/\nu_{e}$ to the parallel wavelength \cite[equation~(A77)]{adkins22}. The relation between $\sqrt{m_{e}/m_{i}}$ and $\chi^{-1}\sqrt{\beta_{e}}$ in \exref{eq:expansion} follows from $\kperp\rho_{i}\sim1$, $\kpar L_{B}\sim\sqrt{\beta_{e}}$, and $\omega_{de}\sim\kappa\kpar^{2}$. Physically, this ordering implies that the ions are essentially two-dimensional, $\kpar\vthi \sim \sqrt{m_{e}/m_{i}}\,\kpar\vthe \sim \sqrt{\beta_{e}}\,\omega \ll \omega$, so parallel currents are solely due to the electrons. Furthermore, the equilibrium pressure balance~\cite[equation~(A7)]{adkins22},
\bea
\frac{\beta_{e}}{2}\lt(\frac{1}{L_{n}} + \frac{1}{L_{T_{e}}}\rt) + \frac{\tau\beta_{e}}{2Z}\lt(\frac{1}{L_{n}} + \frac{1}{L_{T_{i}}}\rt)\nonumber\\
\qquad\qquad\qquad\qquad\qquad\quad + \frac{1}{L_{B}} = \frac{1}{R}, \label{eq:TA_pbal}
\eea
gives $L_{B} = R$ to lowest order in $\beta_{e}$, i.e., the equilibrium magnetic field is force-free. The collisional ordering $\chi^{-1} \ll 1$ allows one to truncate the fluid-moment hierarchy of the electron gyrokinetic equation at the temperature moment, resulting in \exsdash{eq:TA1}{eq:TA3}~\cite{adkins22}.

To these equations must be appended Amp\`ere's law and the quasineutrality condition:
\bea
\frac{\upare}{\vthe} = d_{e}^{2}\dperp^{2}\mathcal{A}, \label{eq:Ampere}\\
\frac{\dn_{e}}{n_{0e}} = \frac{\dn_{i}}{n_{0i}} = -\overline{\tau}^{-1}\varphi + \frac{1}{n_{0i}}\int\rmd\vv\,\la g_{i}\ra_{\vr}, \label{eq:qn}
\eea
where $\dn_{i}/n_{0i}$ is the ion density perturbation,
\beq
-\overline{\tau}^{-1} = -\frac{Z}{\tau}\lt[1-I_{0}(\alpha_{i})e^{-\alpha_{i}}\rt],\quad \alpha_{i} = \frac{\kperp^{2}\rho_{i}^{2}}{2}, \label{eq:tauinverse}
\eeq
in Fourier space, $I_{0}$ is the modified Bessel function of the first kind, $g_{i} = h_{i} - (Z/\tau)\la\varphi\ra_{\vR_{i}}f_{0i}$ is the non-Boltzmann part of the gyrokinetic ion distribution function $h_{i}$ \cite[equation~(A39)]{adkins22}, $f_{0i}$ is the equilibrium Maxwellian distribution of the ions, and $\la\cdot\ra_{\vr}$ and $\la\cdot\ra_{\vR_{i}}$ denote gyroaverages at constant real-space and guiding-centre position, respectively. In the limit $\kperp\rho_{i} \gg 1$ (as considered in \cite{adkins22}), \exref{eq:qn} becomes
\beq
\frac{\dn_{e}}{n_{0e}} = \frac{\dn_{i}}{n_{0i}} = -\frac{Z}{\tau}\varphi, \label{eq:qn_Boltzmann}
\eeq
i.e., the ions have a Boltzmann response, and the system \exsdash{eq:TA1}{eq:TA3}, \exsand{eq:Ampere}{eq:qn_Boltzmann} is closed.

To recover \exsdash{eq:Phi}{eq:a}, we combine the strongly driven limit of~\cite[Appendix~A.7]{adkins22} with a long-wavelength limit, i.e., we take the following subsidiary ordering: \exref{eq:Ls} becomes
\beq
L_{T_{e}} \ll L_{T_{i}} \sim L_{B} \sim R \sim L_{n}, \label{eq:Ls_strong}
\eeq
\exref{eq:ks} becomes
\beq
\sqrt{\frac{L_{T_{e}}}{L_{B}}} \ll \kperp\rho_{i} \ll 1,\quad \kpar \sim \sqrt{\frac{\beta_{e}}{L_{T_{e}}L_{B}}}, \label{eq:ks_strong}
\eeq
and \exref{eq:freqs} becomes
\bea
\lt(\kperp d_{e}\rt)^{2}\nu_{ei} \sim \omega_{de} \sim \omega_{*i} \ll \omega \sim N \sim \kperp\uperp \sim \kpar\vA \nonumber\\
\qquad\qquad\quad \ll \omega_{*e} \sim \kappa\kpar^{2} \ll\kpar\vthe\ll\nu_{ei}, \label{eq:freqs_strong}
\eea
where the effective Brunt--V\"ais\"al\"a frequency $N$ is now given by
\beq
N^{2} = \frac{2\cs^{2}}{L_{T_{e}}L_{B}} = \frac{4\tau}{Z}\frac{\omega_{de}\omega_{*e}}{k_{y}^{2}\rho_{i}^{2}}, \quad \cs^{2} = \frac{ZT_{0e}}{m_{i}}. \label{eq:BV_gk}
\eeq
Physically, \exref{eq:Ls_strong} means that the dynamics are strongly driven by the electron temperature gradient. In \exref{eq:ks_strong}, we are taking a long-wavelength limit in which interchange dynamics take place. This allows us to expand \exref{eq:tauinverse} as
\beq
-\overline{\tau}^{-1} = -\frac{Z}{2\tau}\kperp^{2}\rho_{i}^{2},
\eeq
and to drop the $g_{i}$ contribution to \exref{eq:qn}, because~\cite[equation~(A49)]{adkins22}
\beq
g_{i} \sim\frac{\omega_{*i}}{\omega}\varphi f_{0i} \sim \kperp\rho_{i}\sqrt{\frac{L_{T_{e}}}{L_{B}}}\,\varphi f_{0i} \ll \kperp^{2}\rho_{i}^{2}\varphi f_{0i}.
\eeq
Finally, \exref{eq:freqs_strong} retains Alfv\'en waves and buoyancy-driven modes. For consistency with these subsidiary orderings, the expansion parameters \exref{eq:expansion} are now ordered as
\bea
\sqrt{\beta_{e}} \ll \chi^{-1} \ll \sqrt{\frac{L_{T_{e}}}{L_{B}}} \ll \kperp\rho_{i} \ll 1,\nonumber\\
\sqrt{\frac{m_{e}}{m_{i}}}\,\kperp\rho_{i} \sim \kperp\rho_{e} \sim \chi^{-1}\sqrt{\beta_{e}}, \label{eq:expansion_strong}
\eea
and the amplitudes of the fluctuations as
\beq
\varphi \sim \frac{d_{e}}{\rho_{i}}\mathcal{A} \sim \frac{1}{\kperp\rho_{i}}\sqrt{\frac{L_{T_{e}}}{L_{B}}}\frac{\dT_{e}}{T_{0e}} \sim \frac{1}{\kperp^{2}\rho_{i}^{2}}\frac{\dn_{e}}{n_{0e}}, \label{eq:amps_strong}
\eeq
where $d_{e}/\rho_{i} = \sqrt{Z/\tau}\,\vA/\vthe$. As in \apref{app:ZMHD}, the gyrokinetic expansion parameter $\rho_{i}/L_{B}$ must also be small enough that $\kperp L_{T_{e}}\gg1$. In \exref{eq:expansion_strong}, the condition $\chi^{-1}\ll(L_{T_{e}}/L_{B})^{1/2}$ is $\kpar\lambda_{e}\ll1$, and $\kperp\rho_{e} \sim \chi^{-1}\sqrt{\beta_{e}}$ follows from $\omega_{*e}\sim\kappa\kpar^{2}$; the lower bound on $\kperp\rho_{i}$ in \exref{eq:ks_strong} ensures that the magnetic-drift terms in \exref{eq:TA1} are small compared with the ion polarisation term, $\omega_{de}\ll\kperp^{2}\rho_{i}^{2}\omega$. Note that \exsand{eq:ks_strong}{eq:expansion_strong} give $\kpar R\sim(\beta_{e}L_{B}/L_{T_{e}})^{1/2}\ll1$. The same small parameter $\beta_{e}L_{B}/L_{T_{e}}$ ensures that $R = L_{B}$ in \exref{eq:TA_pbal} and that the $\dBpar$ perturbations neglected in~\cite{adkins22} remain negligible. Thus, this limit, like its parent ordering, describes a curved slab, as discussed at the beginning of \apref{app:GK}; retaining the $Z$-pinch ordering \exref{eq:Zpinch_ordering} would require $\beta_{e}L_{B}/L_{T_{e}}\sim1$, and hence a rederivation of \exsdash{eq:TA1}{eq:TA3} with $\dBpar$ included, which we will not undertake here.

Under the above ordering, keeping only the leading-order terms in \exref{eq:TA1}, \exsand{eq:Ampere}{eq:qn}, and then retaining all terms up to $\sim\kpar\vthe\varphi$ in \exref{eq:TA2} and $\sim\omega_{*e}\varphi$ in \exref{eq:TA3}, we obtain
\bea
\frac{Z}{2\tau}\rho_{i}^{2}\frac{\rmd}{\rmd t}\dperp^{2}\varphi + \vthe d_{e}^{2}\dpar\dperp^{2}\mathcal{A}\nonumber\\
\qquad\qquad\qquad\qquad+ \frac{\rho_{e}\vthe}{L_{B}}\frac{\dd}{\dd y}\frac{\dT_e}{T_{0e}} = 0, \label{eq:nTA1}\\
\frac{\rmd \mathcal{A}}{\rmd t} + \frac{\vthe}{2}\frac{\dd\varphi}{\dd z} = \frac{\vthe}{2}\dpar\log T_{e}, \label{eq:nTA2}\\
\frac{\rmd}{\rmd t}\log T_{e} = \kappa\dpar^{2}\log T_{e}, \label{eq:nTA3}
\eea
where we have used
\beq
\frac{\rmd}{\rmd t}\log T_{e} = \frac{\rmd}{\rmd t}\frac{\dT_{e}}{T_{0e}} + \frac{\rho_{e}\vthe}{2L_{T_{e}}}\frac{\dd\varphi}{\dd y}. \label{eq:ddtlogTe}
\eeq
By \exref{eq:freqs_strong}, the terms proportional to $\dpar\log T_{e}$ in \exsand{eq:nTA2}{eq:nTA3} are the largest (by a factor of $\kperp\rho_{i}/\sqrt{L_{T_{e}}/L_{B}}$ in both cases), so, to leading order, we must, in fact, have $\dpar\log T_{e} = 0$, i.e., the electron temperature is constant along the exact field lines. This turns out to be an exact and attracting solution of \exsand{eq:nTA2}{eq:nTA3}. Using the identity
\beq
\dpar\frac{\rmd\psi}{\rmd t} - \frac{\rmd}{\rmd t}\dpar \psi = \rho_{e}\lt\{\frac{\rmd\mathcal{A}}{\rmd t} + \frac{\vthe}{2}\frac{\partial\varphi}{\partial z}, \psi\rt\}, \label{eq:Epar_identity}
\eeq
valid for any field $\psi$, together with \exref{eq:nTA2}, the parallel gradient of \exref{eq:nTA3} is
\bea
\frac{\dd}{\dd t}\dpar\log T_{e} + \frac{\rho_{e}\vthe}{2}\lt\{\varphi - \log T_{e},\dpar\log T_{e}\rt\} \nonumber\\
\qquad\qquad\qquad\qquad\qquad = \kappa\dpar^{2}\dpar\log T_{e}. \label{eq:gradparlogT_evol}
\eea
This equation is linear in $\dpar\log T_{e}$, so $\dpar\log T_{e} = 0$ is an exact solution. It is also an attracting one: \exref{eq:gradparlogT_evol} implies
\beq
\frac{\rmd}{\rmd t}\int\!(\dpar\log T_{e})^{2}\rmd\vr = -2\kappa\int\!(\dpar^{2}\log T_{e})^{2}\rmd\vr,
\eeq
so any departure from it decays at a rate $\sim\kappa\kpar^{2}\gg\omega$. With $\dpar\log T_{e} = 0$, \exsand{eq:nTA2}{eq:nTA3} become
\bea
-\frac{c\Epar}{\rho_{e}B_{0}} = \frac{\rmd \mathcal{A}}{\rmd t} + \frac{\vthe}{2}\frac{\dd\varphi}{\dd z} = 0, \label{eq:finalTA2}\\
\frac{\rmd}{\rmd t}\log T_{e} = \frac{\rmd}{\rmd t}\frac{\dT_{e}}{T_{0e}} + \frac{\rho_{e}\vthe}{2L_{T_e}}\frac{\dd\varphi}{\dd y} = 0. \label{eq:finalTA3}
\eea
Thus, the parallel electric field vanishes, as in ideal MHD, and the electron temperature is advected by the $\vE\times\vB$ flow.

Our system of equations is thus \exref{eq:nTA1}, \exref{eq:finalTA2}, and \exref{eq:finalTA3}. With the normalisations
\beq
\Phi = \frac{\rho_{e}\vthe}{2}\varphi,\quad \Psi = -\rho_{e}\vA\mathcal{A},\quad a = \frac{2\cs^{2}}{L_{B}}\frac{\dT_{e}}{T_{0e}},
\eeq
and $N^{2}$ given by \exref{eq:BV_gk}, these become \exsdash{eq:Phi}{eq:a}.

\subsubsection{Gyrokinetic plasma in a curved slab with ion temperature gradient.}
\label{app:yujia_derivation}

We can also derive \exsdash{eq:Phi}{eq:a} as a long-wavelength, large-temperature-gradient limit of the cold-ion fluid model of~\cite{zhang26}. We do this in two steps. First, we show that, at long wavelengths, the finite-$\beta_{e}$ form of this model reduces to the MHD $Z$-pinch equations \exsdash{eq:ZPMHD1}{eq:ZPMHD4} with $\gamma = 1$. Second, we take the same low-$\beta$ limit as in \apref{app:ZMHD}. The finite-$\beta_{e}$ model~\cite[equations~(A.62)--(A.67)]{zhang26} is, in our notation,
\bea
\frac{\rmd}{\rmd t}\lt(\frac{\dn_{e}}{n_{0e}} - \frac{\dBpar}{B_{0}}\rt) + \dpar\lt(\upari + \frac{c}{4\pi en_{0e}}\dperp^{2}\Apar\rt) \nonumber\\
+ \rhos\cs\lt\{\frac{\dn_{e}}{n_{0e}},\frac{\dBpar}{B_{0}}\rt\} \nonumber\\
+ \rhos\cs\lt(\frac{1}{L_{B}} + \frac{1}{R}\rt)\frac{\dd}{\dd y}\lt(\frac{\dn_{e}}{n_{0e}} - \varphi\rt) = 0, \label{eq:yujia1}\\
\frac{e}{T_{0e}c}\frac{\dd\Apar}{\dd t} = \dpar\lt(\frac{\dn_{e}}{n_{0e}} - \varphi\rt), \label{eq:yujia2}\\
-\frac{\rmd}{\rmd t}\rhos^{2}\dperp^{2}\varphi - \frac{c}{4\pi en_{0e}}\dpar\dperp^{2}\Apar \nonumber\\
+ \rhos^{3}\cs\vdperp\cdot\lt\{\vdperp\varphi,\tau\frac{\dT_{i}}{T_{0i}}\rt\} \nonumber\\
+ \tau\frac{\rhos\cs}{L_{T_{i}}}\frac{\dd}{\dd y}\lt(\rhos^{2}\dperp^{2}\varphi + \frac{\dBpar}{B_{0}}\rt) \nonumber\\
- \rhos\cs\lt(\frac{1}{L_{B}} + \frac{1}{R}\rt)\frac{\dd}{\dd y}\lt(\frac{\dn_{e}}{n_{0e}} + \tau\frac{\dT_{i}}{T_{0i}}\rt) \nonumber\\
\qquad\qquad\quad = -\chi\rhos^{2}\dperp^{4}\lt(a_{\chi}\varphi - b_{\chi}\tau\frac{\dT_{i}}{T_{0i}}\rt), \label{eq:yujia3}\\
\frac{\rmd\upari}{\rmd t} + \cs^{2}\dpar\lt(\frac{\dn_{e}}{n_{0e}} + \tau\frac{\dT_{i}}{T_{0i}}\rt) - \frac{\tau\cs^{2}}{L_{T_{i}}}\frac{\dd}{\dd y}\frac{\Apar}{B_{0}} \nonumber\\
\qquad\qquad\qquad\qquad\qquad\quad = \frac{9}{10}\chi\dperp^{2}\upari, \label{eq:yujia_upar}\\
\frac{\rmd}{\rmd t}\frac{\dT_{i}}{T_{0i}} + \frac{\rhos\cs}{L_{T_{i}}}\frac{\dd\varphi}{\dd y} = \chi\dperp^{2}\frac{\dT_{i}}{T_{0i}}, \label{eq:yujia4}\\
\frac{\dBpar}{B_{0}} = -\frac{\beta_{e}}{2}\lt(\frac{\dn_{e}}{n_{0e}} + \tau\frac{\dT_{i}}{T_{0i}}\rt), \label{eq:yujia_Bpar}
\eea
where $\varphi = e\phi/T_{0e}$, $\cs = \sqrt{ZT_{0e}/m_{i}}$ is the sound speed, $\rhos = \cs/\Omega_{i}$ is the ion sound radius ($\Omega_{i} = ZeB_{0}/m_{i}c$ is the ion Larmor frequency), $\tau = T_{0i}/ZT_{0e}$, which differs by a factor of $Z$ from the $\tau$ used in \apref{app:toby_derivation}, $\upari$ is the parallel ion flow velocity, $\chi = \sqrt{2/\pi}\,16\tau\rhos^{2}\nu_{ii}/9$ is the diffusion coefficient obtained from the Landau form of the linearised ion-ion collision operator, $\nu_{ii}$ is the ion-ion collision frequency, and $a_{\chi} = 9/40$ and $b_{\chi} = 67/160$ come from the calculation of the collision integrals (these are denoted $a$ and $b$ in~\cite{zhang26}). The derivatives $\rmd/\rmd t$ and $\dpar$ are defined as in \exref{eq:nlin}, with $\vuperp = \rhos\cs\vz\times\vdperp\varphi$ and $\dvBperp = -\vz\times\vdperp\Apar$. The ion temperature gradient is the only equilibrium pressure gradient, so the equilibrium pressure balance is~\cite[equation~(3)]{zhang26}
\beq
\frac{\beta_{i}}{2L_{T_{i}}} + \frac{1}{L_{B}} = \frac{1}{R},\quad \beta_{i} = \tau\beta_{e}. \label{eq:yujia_pbal}
\eeq

Equations \exsdash{eq:yujia1}{eq:yujia_Bpar} describe a plasma in which the electrons are a warm, isothermal fluid, while the ions are a cold, highly collisional fluid, strongly driven by the ITG. They were derived in~\cite[Appendix~A]{zhang26} under the ordering
\bea
\sqrt{\frac{m_{e}}{m_{i}}} \ll \beta_{i} \sim \kperp^{2}\rho_{i}^{2} \sim \tau \sim \frac{L_{T_{i}}}{L_{B}} \ll \beta_{e}\nonumber\\
\qquad\qquad\qquad\qquad\qquad\qquad \sim \kperp^{2}\rhos^{2} \sim 1, \label{eq:yujia_parent}
\eea
with the frequencies
\bea
\frac{\omega_{di}}{\tau} \sim \omega_{*T} \sim \omega \sim \frac{\kpar\vthi}{\sqrt{\tau}} \sim \kpar\vA \sim \kpar\cs \nonumber\\
\qquad\qquad\qquad\qquad\qquad\ \ \sim \kperp\uperp \sim \nu_{ii}\tau, \label{eq:yujia_freqs}
\eea
where $\omega_{di} = k_{y}\rhos\cs\tau/L_{B}$ and $\omega_{*T} = k_{y}\rhos\cs\tau/L_{T_{i}}$, and the amplitudes
\beq
\varphi \sim \frac{\dn_{e}}{n_{0e}} \sim \tau\frac{\dT_{i}}{T_{0i}} \sim \frac{\dBpar}{B_{0}} \sim \frac{\Apar}{\rhos B_{0}} \sim \sqrt{\tau}\frac{\upari}{\vthi}. \label{eq:yujia_amps}
\eeq
The scale of interest is the sound radius $\rhos = \rho_{i}/\sqrt{2\tau} \gg \rho_{i}$ (where $\rho_{i}=\vthi/\Omega_{i}$, $\vthi = \sqrt{2T_{0i}/m_{i}}$), to which the driving scale of the ITG instability is shifted when $\tau \sim L_{T_{i}}/L_{B}\ll1$. Since $\omega_{*T}\sim\cs/L_{B}$, \exref{eq:yujia_freqs} gives $\kpar L_{B}\sim\cs/\vA\sim\sqrt{\beta_{e}}$, while \exref{eq:yujia_pbal} gives~$R\sim L_{B}$, so the $Z$-pinch ordering \exref{eq:Zpinch_ordering} holds under this approximation.

Before ordering any further, we rewrite \exsdash{eq:yujia1}{eq:yujia_Bpar} in a form that can be compared with \exsdash{eq:ZPMHD1}{eq:ZPMHD4}. Adding \exref{eq:yujia1} to $\tau$ times \exref{eq:yujia4}, and using \exsand{eq:yujia_Bpar}{eq:yujia_pbal}, we obtain an evolution equation for~$\dBpar$:
\bea
\lt(1 + \frac{2}{\beta_{e}}\rt)\frac{\rmd}{\rmd t}\frac{\dBpar}{B_{0}} = \rhos\cs\lt[\frac{\tau}{L_{T_{i}}}\lt(1 + \frac{\beta_{e}}{2}\rt) - \frac{2}{R}\rt]\frac{\dd\varphi}{\dd y} \nonumber\\
+ \dpar\lt(\upari + \frac{c}{4\pi en_{0e}}\dperp^{2}\Apar\rt) + \rhos\cs\lt\{\frac{\dn_{e}}{n_{0e}},\frac{\dBpar}{B_{0}}\rt\} \nonumber\\
+ \rhos\cs\lt(\frac{1}{L_{B}} + \frac{1}{R}\rt)\frac{\dd}{\dd y}\frac{\dn_{e}}{n_{0e}} - \chi\dperp^{2}\tau\frac{\dT_{i}}{T_{0i}}. \label{eq:yujia_Bevol}
\eea
Similarly, substituting \exref{eq:yujia_Bpar} into the terms in \exref{eq:yujia3} that contain $\dBpar$ and the magnetic drifts, and using~\exref{eq:yujia_pbal}, we find that these terms combine exactly, and \exref{eq:yujia3} becomes
\bea
-\frac{\rmd}{\rmd t}\rhos^{2}\dperp^{2}\varphi - \frac{c}{4\pi en_{0e}}\dpar\dperp^{2}\Apar + \frac{4\rhos\cs}{\beta_{e}R}\frac{\dd}{\dd y}\frac{\dBpar}{B_{0}} \nonumber\\
+ \rhos^{3}\cs\vdperp\cdot\lt\{\vdperp\varphi,\tau\frac{\dT_{i}}{T_{0i}}\rt\} + \tau\frac{\rhos\cs}{L_{T_{i}}}\frac{\dd}{\dd y}\rhos^{2}\dperp^{2}\varphi \nonumber\\
\qquad\qquad\quad = -\chi\rhos^{2}\dperp^{4}\lt(a_{\chi}\varphi - b_{\chi}\tau\frac{\dT_{i}}{T_{0i}}\rt). \label{eq:yujia_vort}
\eea
Likewise, \exref{eq:yujia_upar} becomes
\bea
\frac{\rmd\upari}{\rmd t} = \frac{2\cs^{2}}{\beta_{e}}\dpar\frac{\dBpar}{B_{0}} + \frac{\tau\cs^{2}}{L_{T_{i}}}\frac{\dd}{\dd y}\frac{\Apar}{B_{0}} + \frac{9}{10}\chi\dperp^{2}\upari. \label{eq:yujia_uparB}
\eea
The density and temperature perturbations now appear separately only in \exref{eq:yujia2}, in the $\{\dn_{e},\dBpar\}$, magnetic-drift and collisional terms of \exref{eq:yujia_Bevol}, and in the terms of \exref{eq:yujia_vort} that are due to the finite sound radius and to collisions.

\emph{Step 1: Long-wavelength limit.} Equations \exsdash{eq:yujia1}{eq:yujia_Bpar} are correct to leading order in $\tau$ for $\kperp\rhos\sim1$. We now take the subsidiary limit $\kperp\rhos\ll1$, keeping $\beta_{e}\sim1$ for the moment. In the ordering \exsdash{eq:yujia_parent}{eq:yujia_amps}, the terms retained in deriving \exsdash{eq:yujia1}{eq:yujia_Bpar} are of size $\sim\omega\varphi$, and the neglected ones are smaller by a factor $\sim\tau$. The smallest terms that we shall retain, those in \exref{eq:yujia_vort}, are smaller than $\omega\varphi$ by a factor $\sim\kperp^{2}\rhos^{2}$, so it suffices to take $\tau\ll\kperp^{2}\rhos^{2}$ to ensure that they remain larger than the neglected corrections. The ion Larmor radius then needs no separate ordering, since $\kperp^{2}\rho_{i}^{2} = 2\tau\kperp^{2}\rhos^{2}$ lies between $\tau^{2}$ and $\tau$. Thus, we order
\beq
\sqrt{\frac{m_{e}}{m_{i}}} \ll \beta_{i} \sim \frac{L_{T_{i}}}{L_{B}} \sim \tau \ll \kperp^{2}\rhos^{2} \ll 1 \sim \beta_{e}, \label{eq:yujia_step1}
\eeq
with the frequencies
\bea
\frac{\omega_{di}}{\tau} \sim \omega_{*T} \ll \omega \sim \frac{1}{\kperp\rhos}\sqrt{\frac{\omega_{*T}\omega_{di}}{\tau}} \sim \frac{\vthi}{\sqrt{L_{T_{i}}R}} \nonumber\\
\qquad\qquad \sim \kperp\uperp \sim \kpar\vA \sim \kpar\cs \sim \nu_{ii}\tau \label{eq:yujia_step1_freqs}
\eea
and the amplitudes
\bea
\frac{\uperp}{\vA} \sim \kperp\rhos\sqrt{\beta_{e}}\,\varphi \sim \frac{\kperp\Apar}{B_{0}} \sim \frac{\dBperp}{B_{0}} \sim \frac{\dBpar}{B_{0}} \nonumber\\
\qquad\qquad\quad \sim \frac{\dn_{e}}{n_{0e}} \sim \beta_{e}\tau\frac{\dT_{i}}{T_{0i}} \sim \frac{\upari}{\vA}. \label{eq:yujia_step1_amps}
\eea
We have written \exref{eq:yujia_step1_amps} so that it remains valid when $\beta_{e}\ll1$ (see below), and it is consistent with \exref{eq:yujia_Bpar}. Note the different scalings of $\dn_{e}$ and $\dT_{i}$ with $\beta_{e}$; although the dynamics do not limit the passively advected, pressure-balanced component of these fields, as long as $\dn_{e}/n_{0e} + \tau\dT_{i}/T_{0i} = 0$, the perturbations driven by the Alfv\'enic and interchange dynamics have $\dn_{e}/n_{0e}\sim\dBpar/B_{0}$ by \exref{eq:yujia1}, and we assume the passively advected component to be no larger than this.

Relative to the terms that we retain, the neglected terms are:
\begin{itemize}
	\item in \exref{eq:yujia2}, the $\dn_{e}$ term, which is smaller than the rest by a factor $\sim\kperp\rhos\sqrt{\beta_{e}}$;
	\item in \exref{eq:yujia_Bevol}, the current and $\{\dn_{e},\dBpar\}$ terms and the magnetic drift acting on $\dn_{e}$, which, relative to the left-hand side, are all smaller by at least a factor $\sim\kperp\rhos\sqrt{\beta_{e}}/(1 + \beta_{e}/2)$, and the collisional term, which is smaller by a factor $\sim\kperp^{2}\rhos^{2}/(1 + \beta_{e}/2)$;
	\item in \exref{eq:yujia_vort}, the two terms proportional to $\rhos^{3}\cs$ (finite-sound-radius effects), which are smaller than the others by a factor $\sim\kperp\rhos/\sqrt{\beta_{e}}$, and the collisional terms proportional to $a_{\chi}$ and $b_{\chi}$, which are smaller by factors $\sim\kperp^{2}\rhos^{2}$ and $\sim\kperp^{3}\rhos^{3}/\sqrt{\beta_{e}}$, respectively;
	\item in \exref{eq:yujia_uparB}, the collisional term, which is smaller than the rest by a factor $\sim\kperp^{2}\rhos^{2}$.
\end{itemize}
With these terms dropped, \exref{eq:yujia_vort}, \exref{eq:yujia2}, \exsand{eq:yujia_Bevol}{eq:yujia_uparB} become, respectively,
\bea
-\frac{\rmd}{\rmd t}\rhos^{2}\dperp^{2}\varphi - \frac{c}{4\pi en_{0e}}\dpar\dperp^{2}\Apar\nonumber\\
\qquad\qquad\qquad\qquad\quad + \frac{4\rhos\cs}{\beta_{e}R}\frac{\dd}{\dd y}\frac{\dBpar}{B_{0}} = 0, \label{eq:yujia_MHD1}\\
\frac{e}{T_{0e}c}\frac{\dd\Apar}{\dd t} = -\dpar\varphi, \label{eq:yujia_MHD2}\\
\lt(1 + \frac{2}{\beta_{e}}\rt)\frac{\rmd}{\rmd t}\frac{\dBpar}{B_{0}} = \rhos\cs\lt[\frac{\tau}{L_{T_{i}}}\lt(1 + \frac{\beta_{e}}{2}\rt) - \frac{2}{R}\rt]\frac{\dd\varphi}{\dd y} \nonumber\\
\qquad\qquad\qquad\qquad\qquad\qquad\quad+ \dpar\upari, \label{eq:yujia_MHD3}\\
\frac{\rmd\upari}{\rmd t} = \frac{2\cs^{2}}{\beta_{e}}\dpar\frac{\dBpar}{B_{0}} + \frac{\tau\cs^{2}}{L_{T_{i}}}\frac{\dd}{\dd y}\frac{\Apar}{B_{0}}. \label{eq:yujia_MHD4}
\eea
Defining
\beq
\Phi = \rhos\cs\varphi,\quad \Psi = -\frac{\vA\Apar}{B_{0}},\quad \upar = \upari, \label{eq:yujia_MHDvars}
\eeq
and using $\vA^{2} = 2\cs^{2}/\beta_{e}$, we find that \exsdash{eq:yujia_MHD1}{eq:yujia_MHD4} then become exactly \exsdash{eq:ZPMHD1}{eq:ZPMHD4}, with
\beq
\gamma = 1,\quad \beta = \beta_{e},\quad \frac{1}{L_{p}} = \frac{\tau}{L_{T_{i}}}, \label{eq:yujia_MHDparams}
\eeq
and $\cs$ as defined above. These are the MHD values, to leading order in $\tau$, for an equilibrium in which the pressure is dominated by the electrons, $p_{0} = n_{0e}T_{0e}$ (so $\cs^{2} = p_{0}/\rho_{0}$ and $\beta = 8\pi p_{0}/B_{0}^{2}$), but its gradient by the ion temperature, $\rmd p_{0}/\rmd x = -n_{0i}T_{0i}/L_{T_{i}}$. The adiabatic exponent is $\gamma = 1$ because the electrons are isothermal and the ion temperature is advected without compressional heating, so $p/\rho = (T_{i} + ZT_{e})/m_{i}$ is the advected field. Accordingly, \exref{eq:BV_MHD2} gives the interchange growth rate with $\gamma = 1$, and the Kadomtsev threshold \exref{eq:Kadomtsev} becomes $R/L_{p} > 4/(2 + \beta_{e})$. As in \apref{app:ZMHD}, only the combination $\dn_{e}/n_{0e} + \tau\dT_{i}/T_{0i} = -(2/\beta_{e})\dBpar/B_{0}$ affects the dynamics.

\emph{Step 2: Low-$\beta_{e}$ limit.} We now take the subsidiary limit of \apref{app:ZMHD}: $\beta_{e}\ll1$ with $\beta R/L_{p} = \beta_{i}R/L_{T_{i}}\sim1$. This keeps the ordering $L_{T_{i}}/L_{B}\sim\beta_{i}$ in \exref{eq:yujia_step1}, but now $\beta_{i} = \tau\beta_{e}\ll\tau$. By the estimates above, the terms neglected in Step 1 remain small provided $\kperp^{2}\rhos^{2}\ll\beta_{e}$, i.e., on scales larger than the ion inertial length, $\kperp^{2}d_{i}^{2}\ll1$, where $d_{i}=\rho_{i}/\sqrt{\beta_{i}}$. The full ordering is then, instead of \exref{eq:yujia_step1},
\beq
\sqrt{\frac{m_{e}}{m_{i}}} \ll \frac{L_{T_{i}}}{L_{B}} \sim \beta_{i} \ll \tau \ll \kperp^{2}\rhos^{2} \ll \beta_{e} \ll 1, \label{eq:yujia_step2}
\eeq
with the frequencies, instead of \exref{eq:yujia_step1_freqs},
\bea
\frac{\omega_{di}}{\beta_{i}} \sim \omega_{*T} \ll \omega \sim \frac{1}{\kperp\rhos}\sqrt{\frac{\omega_{*T}\omega_{di}}{\tau}} \sim \frac{\vthi}{\sqrt{L_{T_{i}}R}} \nonumber\\
\qquad\qquad\qquad \sim \kperp\uperp \sim \kpar\vA \sim \nu_{ii}\tau, \label{eq:yujia_step2_freqs}
\eea
and the amplitudes still given by \exref{eq:yujia_step1_amps}. These orderings apply to the dynamics at $\omega\sim\kpar\vA$; the sound waves, which have $\omega\sim\kpar\cs\sim\sqrt{\beta_{e}}\kpar\vA$, would require $\kperp\rhos\ll\beta_{e}$ to be described correctly, but they decouple in this limit. Taking $\beta_{e}\ll1$ does not promote any of the terms neglected in deriving \exsdash{eq:yujia1}{eq:yujia_Bpar}. In the ion gyrokinetic equation of~\cite[Appendix~A]{zhang26}, the parity of the terms in $v_{\parallel}$ alternates from one order in $\sqrt{\tau}$ to the next, so, in each of its moments, the first neglected terms are smaller than the leading ones by a factor $\sim\tau$. In the ordering~\exref{eq:yujia_step2}, no amplitude in \exref{eq:yujia_step1_amps}, measured relative to~$\varphi$, and no frequency, measured relative to $\omega$, is larger than in the parent ordering \exsdash{eq:yujia_parent}{eq:yujia_amps}; in particular, $\omega_{*T}/\omega\sim\kperp\rhos/\sqrt{\beta_{e}}\ll1$. The neglected terms are therefore at most $\sim\tau$ times the size of the leading terms of their moment in the parent ordering, whereas the retained terms are smaller than that size by at most a factor $\sim\kperp^{2}\rhos^{2}$, in \exref{eq:yujia_vort}. Thus, $\tau\ll\kperp^{2}\rhos^{2}$ remains sufficient. As in \apref{app:ZMHD}, the fluctuation amplitudes must also be small and their scales short compared to the equilibrium scales: gyrokinetics requires $Ze\phi/T_{0i} = \varphi/\tau\ll1$, which, with $\kperp\uperp\sim\vA/R$, means $\rhos/R\ll\tau\sqrt{\beta_{e}}\,\kperp^{2}\rhos^{2}$; this also ensures $\kperp L_{T_{i}}\gg1$.

In the low-$\beta_{e}$ limit considered here, $\dBpar/B_{0}$ is negligible compared with $\dn_{e}/n_{0e} + \tau\dT_{i}/T_{0i}$, i.e., the $1$ in the factor $(1 + 2/\beta_{e})$ in \exref{eq:yujia_Bevol} is negligible. The argument of \apref{app:ZMHD} now applies unchanged: the coupling to $\upari$ and the $2/R$ term in \exref{eq:yujia_MHD3} are $\rmO(\beta_{e})$ relative to the other terms, and \exsdash{eq:yujia_MHD1}{eq:yujia_MHD3} reduce to \exsdash{eq:Phi}{eq:a} with
\bea
a = -\frac{2\vA^{2}}{R}\frac{\dBpar}{B_{0}} = \frac{2\cs^{2}}{R}\lt(\frac{\dn_{e}}{n_{0e}} + \tau\frac{\dT_{i}}{T_{0i}}\rt), \nonumber\\
N^{2} = \frac{2\tau\cs^{2}}{L_{T_{i}}R} = \frac{\vthi^{2}}{L_{T_{i}}R}. \label{eq:BV_ions}
\eea
These are \exref{eq:a_def_MHD} with \exref{eq:yujia_MHDparams}. For perturbations driven by the interchange dynamics, $\dn_{e}/n_{0e}$ is negligible compared to $\tau\dT_{i}/T_{0i}$ at $\beta_{e}\ll1$, so $a = (\vthi^{2}/R)\dT_{i}/T_{0i}$; the pressure-balanced part of $\dn_{e}$ and $\dT_{i}$ does not contribute to $a$. By \exref{eq:BV_ions},
\beq
\kpar\vA \sim N \hence \kpar R \sim \sqrt{\frac{\beta_{i}R}{L_{T_{i}}}}, \label{eq:yujia_kparR}
\eeq
so under the ordering \exref{eq:yujia_step2}, $\kpar R\sim1$, the $Z$-pinch ordering \exref{eq:Zpinch_ordering} of \apref{app:ZMHD}. Physically, compared with the low-$\beta_{e}$ model of~\cite{zhang26}, we are considering a stronger ITG drive, $L_{T_{i}}/L_{B}\sim\beta_{i}\ll\tau$, at longer perpendicular wavelengths, $\kperp\rhos\ll\sqrt{\beta_{e}}$, and shorter parallel wavelengths, $\kpar R\sim1$. All of the kinetic contributions from the finite size of the ion sound radius are ordered out, as well as the collisional terms, so we are considering only large-scale fluid motions driven by the temperature gradient, with field-line curvature providing a buoyancy force and field-line bending generating a tension force against fluid displacements. Finally, the ordering $\kpar R\sim1$ is needed only to describe a $Z$-pinch. If, instead,
\beq
\sqrt{\frac{m_{e}}{m_{i}}} \ll \beta_{i} \ll \frac{L_{T_{i}}}{L_{B}} \sim \tau \ll \kperp^{2}\rhos^{2} \ll \beta_{e} \ll 1, \label{eq:yujia_step2_2}
\eeq
then \exref{eq:yujia_pbal} gives $R\approx L_{B}$ and \exref{eq:yujia_kparR} gives $\kpar R\sim \sqrt{\beta_{e}} \ll 1$, as in the low-$\beta_{e}$ equations studied in \cite{zhang26}. The parallel velocity perturbation $\upari$ still decouples from \exref{eq:yujia_MHD3}, and we recover \exsdash{eq:Phi}{eq:a}, but now the effective Brunt--V\"ais\"al\"a frequency is
\bea
N^{2} = \frac{2\cs^{2}}{R}\left(\frac{\tau}{L_{T_{i}}} - \frac{2}{R}\right).
\eea
Our equations then describe a curved slab; the field lines in it are open, so their length $L_{z}$, and hence the parameter $\Lambda$ defined in \exref{eq:Lambda_def}, is not tied to $R$. Taking $\beta_{i} \ll L_{T_{i}}/L_{B} \ll \tau$ then recovers~\exref{eq:BV_ions}.

\section{Secondary instabilities of the 2D interchange mode}
\label{app:instabilities}
In this appendix, we derive the secondary instabilities discussed in the main text and provide a physical picture. In \apref{app:sec_setup}, we derive the dispersion relation of a four-wave truncation (the primary, a zonal-like mode, and two sidebands), and in \apsand{app:2D_sec}{app:3D_sec}, we analyse its 2D and 3D unstable modes. In \apref{app:wu_connection}, we compare the truncated model with the untruncated eigenvalue problem, and in \apref{app:triads}, we test the truncated model against the energy transfer measured in our simulations.

\subsection{Four-wave dispersion relation}
\label{app:sec_setup}

The fastest-growing primary mode in our (ideal) system is the 2D interchange mode with $k_{x} = 0$ and $k_{z} = 0$ [see \exref{eq:DR_ideal}], which we write as
\bea
\Phi = \Phi_{1}e^{ik_{y}y + \gamma_{1}t} + \Phi_{1}^{*}e^{-ik_{y}y + \gamma_{1}t},\quad \Phi_{1} \equiv \Phi_{\left(0,k_{y},0\right)}\\
\Psi = 0,\\
a = a_{1}e^{ik_{y}y + \gamma_{1}t} + a_{1}^{*}e^{-ik_{y}y + \gamma_{1}t},\quad a_{1} \equiv a_{\left(0,k_{y},0\right)},
\eea
where * denotes complex conjugation. The radial flow associated with the primary mode is
\bea
U_{x}(y) = U_{1}e^{ik_{y}y} + U_{1}^{*}e^{-ik_{y}y},\quad U_{\pm 1} = \mp ik_{y}\Phi_{\pm 1},\label{eq:Ux}
\eea
where $\Phi_{-1} \equiv \Phi_{1}^{*}$, so that $U_{-1} = U_{1}^{*}$, and the slow-growing factor $e^{\gamma_{1}t}$ is suppressed because the primary mode is treated as quasi-stationary (see below). We are interested in calculating the growth of zonal-like secondary modes which, physically, will shear the primary fields and break them up into smaller-scale structures.

As is common in the literature \cite{ivanov20,rogers00,strintzi07,jenko06}, the primary mode is treated as quasi-stationary and is perturbed by infinitesimal secondary modes. The smallest number of these secondary modes required for a nontrivial result is three: a zonal-like mode ($k_{y} = 0$) and two ``sidebands''. These have the form
\bea
\delta\Phi = \lt(\dPhi_{+}e^{ik_{y}y} + \dPhi_{-}e^{-ik_{y}y}\rt.\nonumber\\
\qquad\qquad\qquad\ \  + \lt. \dPhi_{0}\rt)e^{i(k_{x}x + k_{z}z) + \gamma_{2}t} + \mathrm{c.c.},
\eea
where $\dPhi_{+} \equiv \Phi_{(k_{x},k_{y},k_{z})}$, $\dPhi_{-} \equiv \Phi_{(k_{x},-k_{y},k_{z})}$, $\dPhi_{0} \equiv \Phi_{(k_{x},0,k_{z})}$, and ``c.c.'' denotes the complex conjugate of the expression shown. The secondary fields $\dPsi$ and $\delta a$ are defined similarly. Most previous secondary instability analyses did not seek $k_{z}$-dependent perturbations, generally because parallel physics was not believed to play a significant role (see, however, \cite{ivanov22,cowley91} for the case of electrostatic ITG). We retain the linear physics associated with Alfv\'enic propagation along the mean magnetic field because we want to determine if there is an unstable secondary mode responsible for breaking up 2D interchange modes in the field-parallel direction, effectively enforcing the critical balance (\secref{sec:CB}). We drop the buoyancy term $\partial a/\partial y$ in \exref{eq:Phi}, which drives the primary at the rate $\gamma_{1} = N$, because, under the ordering \exref{eq:secCB}, it is small compared to the terms that set $\gamma_{2}$. Substituting the expressions for $\dPhi$, $\dPsi$, and $\delta a$ into~\exsdash{eq:Phi}{eq:a}, we find that $\delta a$ decouples from the other equations, and we are left with the system
\bea
\gamma_{2}\dPhi_{0} = -ik_{x}\left(U_{-1}\dPhi_{+} + U_{1}\dPhi_{-}\right) + ik_{z}\vA\dPsi_{0},\label{eq:dPhi0}\\
\gamma_{2}\dPhi_{\pm} = -ik_{x}U_{\pm 1}\dPhi_{0}\left(1 - \frac{2k_{y}^{2}}{\kperp^{2}}\right) + ik_{z}\vA\dPsi_{\pm},\label{eq:dPhi+-}\\
\gamma_{2}\dPsi_{0} = -ik_{x}\left(U_{-1}\dPsi_{+} + U_{1}\dPsi_{-}\right) + ik_{z}\vA\dPhi_{0},\label{eq:dPsi0}\\
\gamma_{2}\dPsi_{\pm} = -ik_{x}U_{\pm 1}\dPsi_{0} + ik_{z}\vA\dPhi_{\pm}.\label{eq:dPsi+-}
\eea
Solving for the growth rate $\gamma_{2}$ yields the dispersion relation\footnote{~The dispersion relation is a biquadratic, not a degree-6 polynomial, because \exsdash{eq:dPhi0}{eq:dPsi+-} can be written as a system of four equations in terms of $\dPhi_{0}$, $U_{-1}\dPhi_{+} + U_{1}\dPhi_{-}$, $\dPsi_{0}$, and $U_{-1}\dPsi_{+} + U_{1}\dPsi_{-}$; the remaining combinations, $U_{-1}\dPhi_{+} - U_{1}\dPhi_{-}$ and $U_{-1}\dPsi_{+} - U_{1}\dPsi_{-}$, decouple and describe stable Alfv\'en waves, $\gamma_{2}^{2} = -\omA^{2}$.}
\bea
\left(\gamma_{2}^{2} - N_{2}^{2} + \omA^{2}\right)\left(\gamma_{2}^{2} + \omU^{2} + \omA^{2}\right)\nonumber\\
\qquad\qquad\qquad\qquad\qquad = 2\omA^{2}\left(\omU^{2} - N_{2}^{2}\right),\label{eq:sec_DR}
\eea
where $\omA = k_{z}\vA$ and
\bea
N_{2}^{2} = \omU^{2}\left(\frac{2k_{y}^{2}}{\kperp^{2}} - 1\right),\quad \omU^{2} = 2k_{x}^{2}\left|U_{1}\right|^{2}.\label{eq:BVfreq_and_omega_U}
\eea
We choose the symbol $N_{2}$ because, as will become clear in \apref{app:2D_sec}, $N_{2}$ is analogous to the Brunt--V\"ais\"al\"a frequency; $\omU$ is just the nonlinear-advection frequency. Note that $\omU^{2} > \left|N_{2}^{2}\right|$ always holds, and $N_{2}^{2} < 0$ for $k_{y}^{2} < k_{x}^{2}$.

The dispersion relation \exref{eq:sec_DR} is a quadratic in $\gamma_{2}^{2}$ with the discriminant
\bea
\Delta = \left(\omU^{2} + N_{2}^{2}\right)^{2} + 8\omA^{2}\left(\omU^{2} - N_{2}^{2}\right) > 0, \label{eq:secDisc}
\eea
so $\gamma_{2}$ is either real or purely imaginary: unstable modes are non-propagating. We can find the stability boundary by setting $\gamma_{2} = 0$ in \exref{eq:sec_DR}, which yields
\bea
\left(\omA^{2} + N_{2}^{2}\right)\left(\omA^{2} - \omU^{2}\right) = 0.
\eea
Hence, an instability occurs when
\bea
-N_{2}^{2} < \omA^{2} < \omU^{2}. \label{eq:sec_SB}
\eea

\subsection{2D secondary mode}
\label{app:2D_sec}

\begin{figure}[t!]
	\centering
	\includegraphics[width=\linewidth]{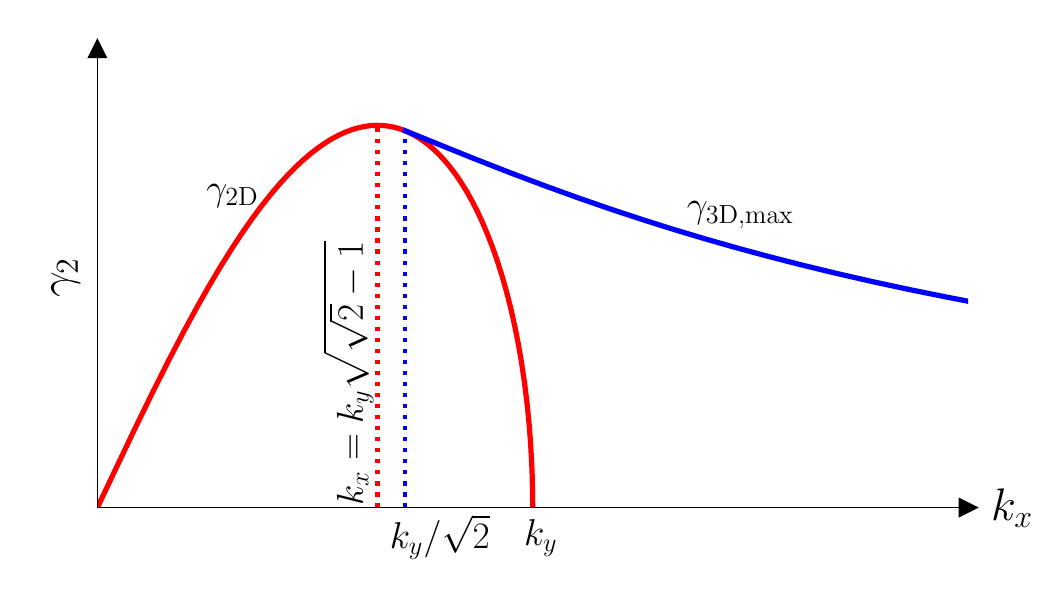}
	\caption{Four-wave-model 3D secondary growth rate (blue) maximised over $\omA^{2}$ [see \exref{eq:sec3D_max}] and 2D secondary growth rate (red) [see \exref{eq:sec2D}]. The maximum growth rate for the 2D secondary instability is indicated by the red dotted line at $k_{x} = k_{y}\sqrt{\sqrt{2} - 1}$, whereas the maximum 3D growth rate exceeds the 2D one for $k_{x} > k_{y}/\sqrt{2}$ (marked by the blue dotted line).}
	\label{fig:2D3Dsec_comparison}
\end{figure}

In the 2D case ($k_{z} = 0$), \exref{eq:sec_DR} becomes
\beq
\gamma_{2}^{2} = \gamma_{\rm 2D}^{2} = N_{2}^{2}, \label{eq:sec2D}
\eeq
i.e.,~an interchange mode (note that the other branch $\gamma_{2}^{2} = -\omU^{2}$ is stable and corresponds to streaming with $\pm\omU$). The sign of $N_{2}^{2}$ is determined by the competition of the momentum flux due to the primary flow and the pressure force which maintains incompressibility. To see this, we rewrite \exref{eq:dPhi+-} as a linearised momentum equation by taking $x$ and $y$ derivatives and defining $\du_{y0} = ik_{x}\dPhi_{0}$, $\du_{y\pm} = ik_{x}\dPhi_{\pm}$, $\du_{x\pm} = \mp ik_{y}\dPhi_{\pm}$, and $\dvB_{\perp\pm}/B_{0} = \vz\times\vdperp\dPsi_{\pm}/\vA$, so that
\bea
\gamma_{2}\du_{x\pm} = \mp ik_{y}U_{\pm 1}\du_{y0}\left(1 - \frac{2k_{x}^{2}}{\kperp^{2}}\right)\nonumber\\
\qquad\qquad\qquad\qquad\qquad\quad + i\omA\vA\frac{\dB_{x\pm}}{B_{0}},\label{eq:duxpm}\\
\gamma_{2}\du_{y\pm} = -ik_{x}U_{\pm 1}\du_{y0}\left(1 - \frac{2k_{y}^{2}}{\kperp^{2}}\right)\nonumber\\
\qquad\qquad\qquad\qquad\qquad\quad + i\omA\vA\frac{\dB_{y\pm}}{B_{0}}.\label{eq:duypm}
\eea
The unit part of the first term on the right-hand side of each of \exsand{eq:duxpm}{eq:duypm} comes from the advective nonlinearity $\vu\cdot\vdel\vu$. In \exref{eq:duxpm}, the perturbed zonal flow advects radial momentum from the primary flow, $\du_{y0}\rmd U_{x}/\rmd y$ (here $U_{x}$ is the primary flow in real space), corresponding to an injection of energy, whereas in \exref{eq:duypm}, the primary flow mediates momentum transfer between the zonal flow and the sidebands ($U_{x}\partial\du_{y0}/\partial x$). The terms with coefficients proportional to $2/\kperp^{2}$ ensure that the secondary flow remains incompressible, $k_{x}\du_{x\pm}\pm k_{y}\du_{y\pm}=0$. We can write this additional force as the gradient of a pressure $-\vdperp\dP_{\pm}$, where
\bea
\dP_{\pm} = \mp\frac{2k_{x}k_{y}}{k_{x}^{2} + k_{y}^{2}}U_{\pm 1}\du_{y0}.
\eea
As always in incompressible fluid dynamics, this pressure is responsible for instantly transferring the energy injected into $\du_{x\pm}$ from the primary flow to $\du_{y\pm}$, where it can then be transferred to the zonal flow. Thus, it is $\dP_{\pm}$ that provides the destabilising component of $N_{2}^{2}$ [the $2k_{y}^{2}/\kperp^{2}$ term in~\exref{eq:BVfreq_and_omega_U}], and instability requires $k_{x} < k_{y}$. For a given~$k_{y}$, the maximum value of $N_{2}^{2}$ occurs at
\beq
k_{x}^{2} = k_{y}^{2}(\sqrt{2} - 1) \equiv k_{\rm 2D,max}^{2}, \label{eq:kxmax_2D}
\eeq
with corresponding growth rate
\beq
\gamma_{\rm 2D,max}^{2} = 2k_{y}^{2}(\sqrt{2}-1)^{2}|U_{1}|^{2}. \label{eq:sec2D_max}
\eeq
These features are shown in the red curve in \Figref{fig:2D3Dsec_comparison}.

To make the analogy with the interchange mode clear, we note that the flux of $y$-directed momentum from the sidebands into the zonal flow acts as the buoyant acceleration, and the effective stratification is encoded in $N_{2}^{2}$:
in~\exref{eq:duypm}, the pressure force injects momentum into $\du_{y\pm}$ from the primary and is opposed by advective exchange of momentum with the zonal flow ($U_{x}\partial\du_{y0}/\partial x$)---when the latter is the smaller of the two ($k_{x} < k_{y}$), there is a net injection of momentum and thus the flow is ``unstably stratified''.

The fact that the zonal flow generated by the 2D secondary interchange instability is larger in scale than the primary, driving flow is the dynamical expression of the well-known property of forced, 2D, incompressible hydrodynamics to cascade energy from smaller to larger scales \cite{kraichnan67}. In our calculation, the reason that energy is transferred to larger scales is that maintaining incompressibility renders such flows effectively unstably stratified, whereas flows on smaller scales are stable, exchanging energy like buoyant oscillations. That incompressibility was essential for a purely inverse cascade in 2D was also noted in \cite{falkovich17,fouxon23}, where it was shown that the energy cascade reversed direction with increasing Mach number (i.e., with increasing compressibility).

\subsection{3D secondary mode}
\label{app:3D_sec}

Restoring finite $k_z$, we first consider limits of \exref{eq:sec_DR} that expose its structure. The first, in which Alfv\'enic propagation is slow compared to advection by the primary flow, is not the critically balanced regime relevant to the saturated state (\secref{sec:sec3D}), but it, together with the second limit, show in the simplest possible way how, within the four-wave truncation, field-line tension can reinforce the instability (an effect absent from the untruncated problem; see \apref{app:wu_connection}). The fastest-growing modes, which are critically balanced, i.e., have $\omA\sim\omU$, will be obtained exactly in \exsdash{eq:omega_max}{eq:sec3D_max}.

Assuming unstable 2D secondary modes ($N_{2}^{2} > 0$), the simplest case is captured by the ordering
\bea
\omega_{U}^{2} \sim N_{2}^{2} \sim |\omega_{U}^{2} - N_{2}^{2}| \sim \gamma_{2}^{2} \gg \omA^{2}, \label{eq:sec3D_freq_ordering}
\eea
in which advection by the primary flow, $\omU \sim k_{x}U_{x}$, is much faster than Alfv\'enic propagation. Expanding about the unstable 2D mode
\bea
\gamma_{2}^{2} = N_{2}^{2} + \dgam_{2}^{2},\quad \dgam_{2}^{2} \sim \omA^{2},
\eea
the dispersion relation \exref{eq:sec_DR} reduces to
\bea
\dgam_{2}^{2} = \frac{\omA^{2}\left(\omU^{2} - 3N_{2}^{2}\right)}{\omU^{2} + N_{2}^{2}} = \omA^{2}\left(\frac{2k_{x}^{2}}{k_{y}^{2}} - 1\right),\label{eq:gr_secondary1}
\eea
which is positive for $k_{x} > k_{y}/\sqrt{2}$. For $N_{2}^{2} < 0$ (equivalently $k_{x}^{2} > k_{y}^{2}$), the analogous expansion is about the lower edge of the band \exref{eq:sec_SB}, with the ordering
\bea
\omega_{U}^{2} \sim |N_{2}^{2}| \approx \omA^{2}  \gg \gamma_{2}^{2} \sim |N_{2}^{2} + \omA^{2}|. \label{eq:sec3D_freq_ordering2}
\eea
From \exref{eq:sec_DR}, this leads to
\bea
\gamma_{2}^{2} = \frac{\left(N_{2}^{2} + \omA^{2}\right)\left(\omU^{2} + N_{2}^{2}\right)}{\omU^{2} - 3N_{2}^{2}}.\label{eq:gr_secondary2}
\eea
There is an instability, $\gamma_{2}^{2} > 0$, when $\omA^{2} > -N_{2}^{2}$.

In both cases, the terms proportional to $\omA^{2}$ are destabilising, whereas magnetic tension is strictly stabilising for the primary modes [see~\exref{eq:DR_ideal}]. Within our truncation, this is because, for $\omA < \omU$, the primary flow carries the secondary magnetic field, and hence its tension, between the zonal-like mode and the sidebands [see \exsand{eq:dPsi0}{eq:dPsi+-}] before the tension can arrest the velocity perturbation that bent the field. Where the transported tension is aligned with the local velocity perturbation $\du_{y}$, it reinforces it.

As $\omA$ approaches $\omU$ (i.e., the mode gets closer to critical balance), the tension restores the velocity perturbation in about the time that the primary flow takes to carry the field between the modes, and the unstable feedback weakens. Taking the ordering
\bea
\omega_{U}^{2} \sim N_{2}^{2} \sim \omA^{2}  \gg \gamma_{2}^{2} \sim |\omU^{2} - \omA^{2}| \label{eq:sec3D_freq_ordering3}
\eea
in \exref{eq:sec_DR} gives
\bea
\gamma_{2}^{2} = \frac{\left(\omU^{2} - \omA^{2}\right)\left(\omU^{2} + N_{2}^{2}\right)}{3\omU^{2} - N_{2}^{2}},\label{eq:secondarySB}
\eea
so growth requires $\omA < \omU$. For $\omA > \omU$, the perturbations oscillate as Alfv\'en waves faster than the primary flow can couple them, so no feedback loop can be established and there is no instability. The untruncated problem reproduces this upper boundary to within $2\%$ for $k_{x}\lesssim0.6k_{y}$ (\apref{app:wu_connection}).

Outside these limits, the maximum growth rate over $k_{z}$ can be found exactly by differentiating \exref{eq:sec_DR} with respect to $\omA^{2}$ and setting the derivative to zero, which yields
\beq
\gamma_{2}^{2} = \frac{1}{2}\lt(\omega_{U}^{2} - N_{2}^{2}\rt) - \omA^{2}. \label{eq:omega_max}
\eeq
Substituting this back into \exref{eq:sec_DR}, we find that
\beq
k_{z, \mathrm{max}}^{2}\vA^{2} = \frac{1}{8}\frac{\lt(\omega_{U}^{2} - 3N_{2}^{2}\rt)\lt(3\omega_{U}^{2} - N_{2}^{2}\rt)}{\omega_{U}^{2} - N_{2}^{2}},\label{eq:kzvamax}
\eeq
into which we substitute \exref{eq:BVfreq_and_omega_U} for $N_{2}^{2}$ and $\omU^{2}$, which yields
\beq
k_{z,\mathrm{max}}^{2}\vA^{2} = \frac{|U_{1}|^{2}\lt(4k_{x}^{4} - k_{y}^{4}\rt)}{2\kperp^{2}} < \omega_{U}^{2}. \label{eq:kzmax_simple}
\eeq
From \exsand{eq:kzvamax}{eq:kzmax_simple}, we see that the 3D secondary modes are more unstable than the 2D modes when
\bea
\omega_{U}^{2} > 3N_{2}^{2} \iff k_{x}^{2} > \frac{k_{y}^{2}}{2}.\label{eq:4W3Dmaxkx}
\eea
Substituting \exref{eq:kzvamax} into \exref{eq:omega_max} gives us the formula for the maximum growth rate:
\beq
\gamma_{3\mathrm{D,max}}^{2} = \frac{1}{8}\frac{(\omega_{U}^{2} + N_{2}^{2})^{2}}{\omega_{U}^{2} - N_{2}^{2}} = \frac{k_{y}^{4}|U_{1}|^{2}}{2\kperp^{2}}. \label{eq:sec3D_max}
\eeq
Note that $\gamma_{3\mathrm{D,max}}$ peaks at the smallest $k_{x} > k_{y}/\sqrt{2}$ available in the system. These features are illustrated in \Figref{fig:2D3Dsec_comparison}.

\subsection{The untruncated eigenvalue problem}
\label{app:wu_connection}

We now ask what is lost by keeping only four waves. Linearising \exsand{eq:Phi}{eq:Psi} about the primary flow \exref{eq:Ux}, and again dropping the buoyancy term, we get, without any truncation in $y$,
\bea
\frac{\partial}{\partial t}\dperp^{2}\dPhi + U_{x}(y)\frac{\partial}{\partial x}\dperp^{2}\dPhi - \frac{\partial\dPhi}{\partial x}U_{x}''(y)\nonumber\\
\qquad\qquad\qquad\qquad\qquad = \vA\frac{\partial}{\partial z}\dperp^{2}\dPsi,\label{eq:vortB4}\\
\frac{\partial\dPsi}{\partial t} + U_{x}(y)\frac{\partial\dPsi}{\partial x} = \vA\frac{\partial\dPhi}{\partial z}.\label{eq:indB4}
\eea
Keeping only the $k_{y}=0$ and $\pm k_{y}$ harmonics of $\dPhi$ and $\dPsi$ recovers \exsdash{eq:dPhi0}{eq:dPsi+-}.
\begin{figure*}[t!]
	\centering
	\includegraphics[width=\linewidth]{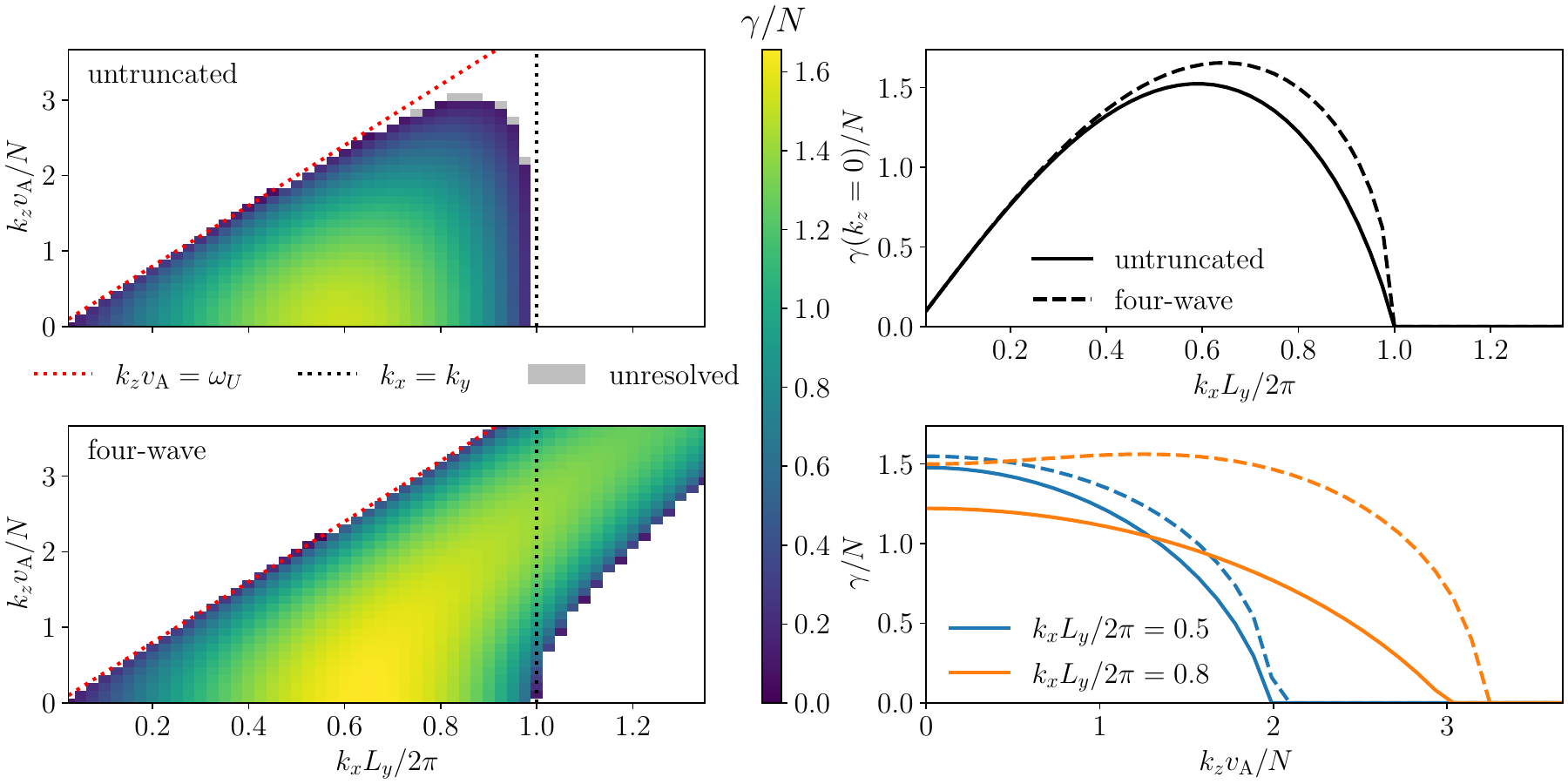}
	\caption{Growth rates of the secondary modes for the primary-mode profile $U_x(y)/NL_y = 0.9\cos(2\pi y/L_{y})$ [i.e., $U_{1}/NL_{y} = 0.45$ in \exref{eq:Ux}], for perturbations periodic in $y$. Left column: growth rate of the most unstable mode of the untruncated eigenvalue problem \exsand{eq:vortB4}{eq:indB4} (top), and of the four-wave dispersion relation \exref{eq:sec_DR} (bottom), on a common colour scale, with white denoting stability. The untruncated problem was solved with a Fourier--Galerkin method twice, retaining harmonics $2\pi m/L_y$ with $|m|\le80$ and $|m|\le160$; the points not converged to within $2\%$ were recomputed with $|m|\le320$. Growth rates that fell by more than $30\%$ on doubling the resolution, which occur throughout $k_x>k_y$ and decrease approximately as the inverse of the resolution, are continuum artefacts of the inviscid problem and are shown as stable; the few remaining points where the growth rates trend down more slowly, near the stability boundary, are shown in grey. The real frequency of every unstable mode vanishes to machine precision in both problems. The dotted lines mark the stability boundaries of the four-wave problem: red for the upper 3D boundary \exref{eq:sec_SB} and black for 2D $k_{x} = k_{y}$. Right column: cuts comparing the untruncated (solid) and four-wave (dashed) growth rates, at $k_{z} = 0$ (top) and at $k_xL_y/2\pi=0.5$ and $0.8$ (bottom); the latter exceeds $k_y/\sqrt{2}$, so the four-wave growth rate there peaks at finite $k_z$ [see \exref{eq:4W3Dmaxkx}].}
	\label{fig:secondary_heatmaps}
\end{figure*}
For perturbations proportional to $e^{i(k_{x}x + k_{z}z - \omega t)}$, we can write down the eigenvalue problem for $\Omega = \omega - k_{x}U_{x}$ as
\bea
\frac{\rmd}{\rmd y}\left(\Omega^{2} - \omA^{2}\right)\frac{\rmd A}{\rmd y} - k_{x}^{2}\left(\Omega^{2} - \omA^{2}\right)A = 0,\label{eq:fullEVPidealRMHD}
\eea
where $A=-\dPhi/\Omega$.

To derive a dispersion relation from \exref{eq:fullEVPidealRMHD}, we multiply it by the complex conjugate $A^{*}$ and integrate over our periodic $y$-domain:
\bea
\int_{0}^{L_{y}}\left(\Omega^{2} - \omA^{2}\right)\left(\left|\frac{\rmd A}{\rmd y}\right|^{2} + k_{x}^{2}|A|^{2}\right)\rmd y = 0.\label{eq:intDR}
\eea
We define the weighted average of a function $f(y)$ as
\bea
\langle f\rangle_{\rm w} = \int_{0}^{L_{y}}f(y)\left(\left|\frac{\rmd A}{\rmd y}\right|^{2} + k_{x}^{2}|A|^{2}\right)\rmd y.
\eea
Letting $\omega = \omega_{\rm r} + i\gamma$, we expand the real and imaginary parts of \exref{eq:intDR}, which simplify to, respectively,
\bea
\gamma^{2} + \omA^{2} = \frac{1}{I}\left\langle\left(k_{x}U_{x} - \omega_{\rm r}\right)^{2}\right\rangle_{\rm w}, \label{eq:DR1}\\
\omega_{\rm r} = \frac{1}{I}\left\langle k_{x}U_{x}\right\rangle_{\rm w}, \label{eq:omr}
\eea
where $I = \langle 1 \rangle_{\rm w} > 0$. Note that we have assumed $\gamma\neq 0$ to arrive at \exref{eq:omr}. We see in \exref{eq:DR1} that $\omA^{2}$ appears with a strictly stabilising sign; however, this alone cannot tell us whether field-line bending is purely stabilising. For the sinusoidal profile \exref{eq:Ux}, it will turn out that $\gamma$ decreases monotonically with $\left|k_{z}\right|$.

Recognising the average on the RHS of \exref{eq:DR1} as the weighted variance of $k_{x}U_{x}$, we can rewrite this equation as
\bea
\gamma^{2} + \omega_{\rm r}^{2} + \omA^{2} = \frac{1}{I}\left\langle\left(k_{x}U_{x}\right)^{2}\right\rangle_{\rm w}.
\eea
We set $\omega_{\rm r} = 0$, which holds exactly in the four-wave model [see \exref{eq:secDisc}] and is numerically confirmed to be true also in the untruncated problem (see \Figref{fig:secondary_heatmaps}). For the primary mode \exref{eq:Ux}, this gives
\bea
\gamma^{2} + \omA^{2} = \omU^{2} + \frac{k_{x}^{2}}{I}\left\langle U_{1}^{2}e^{2ik_{y}y} + U_{1}^{*2}e^{-2ik_{y}y}\right\rangle_{\rm w},\nonumber\\
\qquad\quad\ \leq 2\omU^{2}.
\eea
Hence, a necessary condition for instability is~$\omA^{2} < 2\omU^{2}$. Solving \exsand{eq:vortB4}{eq:indB4} numerically for the profile \exref{eq:Ux} with $U_{x} \sim NL_{y}$ (top left plot in \Figref{fig:secondary_heatmaps}), chosen in line with the estimate for the saturated amplitude\footnote{~The rescaling $(\gamma_{2}, \omA, N_{2}, \omU) \rightarrow C(\gamma_{2}, \omA, N_{2}, \omU)$ in \exref{eq:sec_DR} and $(\omega, \omA, U_{x}) \rightarrow C(\omega, \omA, U_{x})$ in \exref{eq:fullEVPidealRMHD}, for any constant~$C$, leaves the dispersion relations for both the truncated and untruncated problems, respectively, invariant. Moreover, both dispersion relations are invariant under phase shifts to $U_{x}$: for the truncated problem, the growth rate depends on $\omU$, which is phase invariant \exref{eq:BVfreq_and_omega_U}, and the untruncated problem has $y$-translation invariance \exref{eq:fullEVPidealRMHD}, so any monochromatic primary mode can be translated to a pure cosine wave. Hence the results presented in \figref{fig:secondary_heatmaps} model the secondary instabilities of any sinusoidal primary interchange mode, up to rescaling by that mode's amplitude.} \exref{eq:u_sat}, we find that the stability boundary tracks the four-wave value $\omega_{\rm A}=\omega_U$ well at moderate $k_{x}$, but the critical $\omA$ drops abruptly to zero as $k_x\to k_y$. Every unstable mode in \Figref{fig:secondary_heatmaps} has vanishing real frequency $\omega_{\rm r}$, so the unstable modes are non-propagating. For the chosen profile, the numerical calculation shows field-line bending to be stabilising, so the unstable modes are driven by the Reynolds stress of the primary flow.

The four-wave model should not be viewed as a controlled approximation to the complete eigenvalue problem, but as an analytically tractable description of the leading coherent energy-transfer channel out of the primary mode. \Figref{fig:secondary_heatmaps} shows that it reproduces the growth rate and the 3D stability boundary of the untruncated problem well at moderate $k_x$ (the 2D growth rate peaks at $k_x = 0.59k_y$, against $0.64k_y$ in the four-wave model), but increasingly overestimates both as $k_x \to k_y$. The two problems differ qualitatively in two respects. First, consistent with the stabilising effect of field-line bending noted above, there is no finite-$k_z$ enhancement of the growth rate in the untruncated problem [cf.~\exsand{eq:kzvamax}{eq:sec3D_max}]: $\gamma$ decreases monotonically with $|k_z|$ at every $k_x$ sampled. Secondly, the four-wave model has a 3D branch at $k_x>k_y$ [see \exref{eq:gr_secondary2}], whereas, for the sinusoidal profile~\exref{eq:Ux}, we find no instability in the untruncated problem, whatever the amplitude: this branch is an artefact of the truncation.

Besides its analytical transparency, there is a physical reason to expect the truncation to capture the main channel of energy loss of the primary mode. In the nonlinear state, the higher perpendicular harmonics generated by interaction with the primary are also subject to local turbulent motions and couplings, which cascade their energy to smaller scales (\Figref{fig:perpspectra}). They therefore hold progressively less energy, and we expect the energy transfer from the primary into them to fall off with the order of the harmonic. \apref{app:triads} confirms this fall-off. The robust content of the four-wave interaction is the existence of a coherent route from a 2D primary into finite-$k_z$ electromagnetic perturbations, bounded by $k_zv_{\rm A}\lesssim \omega_U$, which in the saturated state we estimate as $k_zv_{\rm A}\lesssim N$ [see \exsdash{eq:primsecgrowthbalance}{eq:secCB2}]. Since $k_{z,\max}\vA\sim\omU$ for $k_{x}\sim k_{y}$ [see \exref{eq:kzmax_simple}], it is this bound, rather than the precise value of $k_{z,\max}$, that connects the secondary instability to the parallel outer scale in \exref{eq:secCB2}.

Finally, we relate our calculation to that of~\cite{wu03}, who studied the stability of inertial Alfv\'en waves in a sheared flow. Without the sheared equilibrium magnetic field that they also considered, their equations are \exsand{eq:vortB4}{eq:indB4} with $\dPsi$ replaced by $(1 - d_{e}^{2}\dperp^{2})\dPsi$ on the left-hand side of \exref{eq:indB4}, where~$d_{e}$ is the electron inertial length, and they focused on $\kperp d_{e}\gtrsim 1$. Numerically, they found a Kelvin--Helmholtz branch at long wavelengths, whose growth rate decreases with $|k_{z}|$. They attributed this to the known stabilising effect of a magnetic field~\cite{chandrasekhar61}; we view this branch as the counterpart of our 3D secondary. At shorter wavelengths, they proposed a different mechanism of instability: over-reflection. They argued that an inertial Alfv\'en wave incident on a critical layer where it is in resonance with the flow (for them the resonance condition is $\Omega=0$) can be reflected with a larger amplitude, the extra energy coming from the flow. For this resonance to be sharp, the wave must grow slowly compared to its real frequency, $\gamma\ll \omega_{\rm r} \sim k_{x}U_{x}$. Our modes are not of this kind: they have $\omega_{\rm r} = 0$ and $\gamma\sim k_{x}U_{x}$ (except close to the stability boundary).

\subsection{Energy-transfer channels in the saturated state}
\label{app:triads}

\begin{figure}[t!]
	\centering
	\includegraphics[width=\linewidth]{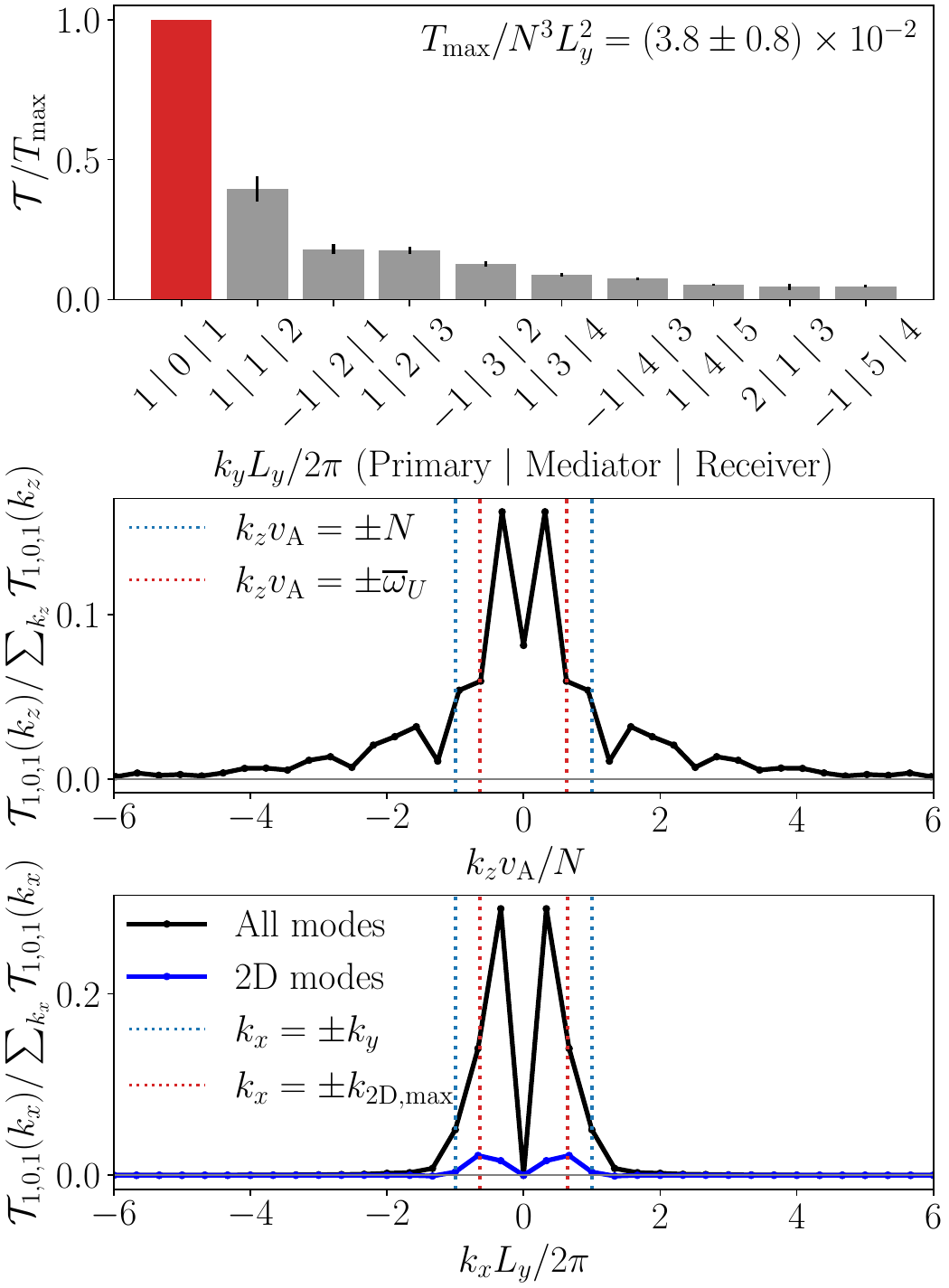}
	\caption{Net energy transfer out of 2D modes (with $k_{x} = k_{z} = 0$) in the saturated state for the simulation analysed in \Figref{fig:elsasser_fields_balanced} and \Figsdash{fig:zplus_transfers}{fig:perpspectra} ($\Lambda = 20$). Top panel: the ten largest channels out of the 20 lowest $q_{y}$, where $\mathcal{T}$ is defined in \exref{eq:Tsumkxkz}, ranked by magnitude and normalised by the largest, $T_{\rm max}$. Labels give wavenumbers in units of~$2\pi/L_{y}$. The red bar corresponds to the four-wave geometry. Error bars are block-jackknife estimates of each channel relative to the largest, with blocks of twice the integrated autocorrelation time of the single transfer channel with the largest mean (the box-scale primary mode). The largest channel has no error by construction. Middle and bottom panels: $k_{z}$- and $k_{x}$-deposition \exref{eq:Tsumkx} of the four-wave channel of the box-scale primary mode, normalised to its sum. In the bottom panel, the blue line is the 2D modes' contribution to the $k_{x}$-deposition, normalised by the same quantity as the full deposition profile. Dotted lines mark $k_{z}\vA = \pm N$, corresponding to the parallel outer scale \exref{eq:lpar}, and the four-wave model predictions: $k_{z}\vA = \pm\overline{\omega}_{U}$, an estimate for the stability boundary, where $\overline{\omega}_{U}$ is the $\omU$ in \exref{eq:BVfreq_and_omega_U} evaluated at the deposition-weighted $|k_{x}|$ and the r.m.s.\ primary amplitude; $k_{x} = \pm k_{y}$, the 2D stability boundary; and $k_{x} = \pm k_{\rm 2D,max}$, the peak of the 2D secondary growth rate [see \exref{eq:kxmax_2D}].}
	\label{fig:triads_analysis}
\end{figure}
In the calculations above, we linearised our system about a frozen, monochromatic primary mode. Whether the secondary instability governs the energy loss of the 2D modes in the saturated turbulent state, and whether it feeds the parallel outer scale $N/\vA$ as \exref{eq:secCB2} predicts, are questions about the nonlinear dynamics, which we address by measuring the energy transfer out of the 2D modes directly. We define the $\pm$ Elsasser-energy transfer rate from a 2D mode $(0, q_{y}, 0)$ into a mode $\vk$, through the mediator mode $\vp = \vk - q_{y}\vy$, as
\bea
T^{\pm}\left(q_{y}\mid\vp\mid\vk\right) = \mathrm{Re}\left(\zeta_{\vk}^{\pm*}\zeta_{\vp}^{\mp}\zeta_{q_{y}}^{\pm}\right)k_{y}k_{x}q_{y}^{2},
\eea
which follows from \exref{eq:ElsTransfers}. The total transfer, $T^{\rm tot}$, is the sum of the $+$ and $-$ Elsasser transfers. Summing over $k_{x}$ and $k_{z}$ groups these transfers into channels labelled by the donor, mediator and receiver $y$-wavenumbers,
\bea
\mathcal{T}\left(q_{y}\mid k_{y} - q_{y}\mid k_{y}\right) = \sum_{k_{x},k_{z}}T^{\rm tot}\left(q_{y}\mid\vp\mid\vk\right), \label{eq:Tsumkxkz}
\eea
where a negative $q_{y}$ denotes the conjugate component of the donor. The $k_{z}$-deposition of a channel is
\bea
\mathcal{T}_{(q_{y}, k_{y} - q_{y}, k_{y})}(k_{z}) = \sum_{k_{x}}T^{\rm tot}\left(q_{y}\mid\vp\mid\vk\right),\label{eq:Tsumkx}
\eea
and $\mathcal{T}_{(q_{y}, k_{y} - q_{y}, k_{y})}(k_{x})$ is defined analogously. All transfers are time-averaged over the saturated state.

The four-wave geometry of our secondary calculation corresponds to $k_{y} = q_{y}$, so that $\vk$ is a sideband and $\vp = (k_{x}, 0, k_{z})$ is the zonal-like mode. In the simulation analysed in \Figref{fig:elsasser_fields_balanced} ($\Lambda = 20$), the largest channel has this geometry, with the box-scale mode, $q_{y} = 2\pi/L_{y}$, as the primary (top panel of \Figref{fig:triads_analysis}). It carries about $40\%$ of the net transfer out of that primary, more than twice as much as the next largest channel. The same is true in the full (with 2D modes allowed) simulation with $\Lambda = 40$ (\Figref{fig:heatflux_subcrit}). Most of the other large channels also have the box-scale primary as their donor, but couple neighbouring $k_{y}$ harmonics (of the form $\pm1\mid m_{y}\mid m_{y}\pm 1$ in \Figref{fig:triads_analysis}, where $m_{y}$ is the mediator wavenumber). The four-wave truncation omits these channels, and the transfer through them falls off steadily with increasing $m_{y}$.

About $90\%$ of the energy transferred through the four-wave channel goes into 3D modes, mostly with $|k_{z}|\vA\lesssim N$ (middle panel of \Figref{fig:triads_analysis}). This is the property of the secondary instability that we use in \secref{sec:sec3D} to estimate the parallel outer scale \exref{eq:secCB2}, and it is consistent with the cascade being predominantly local once Alfv\'en waves are able to propagate (see \Figref{fig:zplus_transfers}). Most of the transfer is into modes with $|k_{x}| < k_{y}$ (bottom panel), the range in which the untruncated problem is unstable (\Figref{fig:secondary_heatmaps}). We do not expect a closer match to the linear theory, because the time-averaged transfer into a mode reflects its energy balance in the saturated state, not its growth rate.

\section{Derivation of the energy transfer rates}
\label{app:transfer}
To derive \exsand{eq:ElsTransfer_main}{eq:aTransfer_main}, we begin by taking the $-\vk$ Fourier component of \exref{eq:zeta}
\bea
-\kperp^{2}\lt(\frac{\dd}{\dd t} \pm ik_{z}\vA\rt)\zeta_{-\vk}^{\pm}\nonumber\\
\quad + \lt\la e^{i\vk\cdot\vr}\lt(\lt\{\zeta^\mp,\dperp^2\zeta^\pm\rt\}
\pm \lt\{\dd_j\zeta^-,\dd_j\zeta^+\rt\}\rt)\rt\ra\nonumber\\
\qquad \qquad \qquad \qquad \qquad \quad = ik_{y}a_{-\vk},
\eea
where the angle brackets denote a volume average, and the Fourier coefficients are normalised so that $f(\vr) = \sum_{\vk}f_{\vk}e^{i\vk\cdot\vr}$ with $f_{\vk} = \la f e^{-i\vk\cdot\vr}\ra$; hence $f_{-\vk} = f_{\vk}^{*}$ for real $f$, and $\la f^{2}\ra = \sum_{\vk}|f_{\vk}|^{2}$. We multiply this equation by $-\zeta_{\vk}^{\pm}$ and take the real part of the result, which yields an equation for the Elsasser energy contained in each mode:
\bea
\frac{\dd}{\dd t}\frac{1}{2}\lt|\kperp\zeta_{\vk}^{\pm}\rt|^{2}\nonumber\\
-\Re\lt[\zeta_{\vk}^{\pm}\lt\la e^{i\vk\cdot\vr}\lt(\lt\{\zeta^\mp,\dperp^2\zeta^\pm\rt\}
\pm \lt\{\dd_j\zeta^-,\dd_j\zeta^+\rt\}\rt)\rt\ra\rt]\nonumber\\
\qquad \qquad \qquad \qquad \quad = -\Re\lt(ik_{y}\zeta_{\vk}^{\pm}a_{-\vk}\rt).\label{eq:Elsasser_energy_k}
\eea
The term on the right-hand side is $\Re[(Z_{x}^{\pm})_{\vk}a_{-\vk}]$, which we recognise as the injection of energy via the buoyancy force into the Alfv\'en waves with wavenumbers $\pm\vk$ [see \exref{eq:Zsq}]. We are interested in calculating the nonlinear term in \exref{eq:Elsasser_energy_k}. Noting that
\bea
\lt\{\zeta^\mp,\dperp^2\zeta^\pm\rt\}
\pm \lt\{\dd_j\zeta^-,\dd_j\zeta^+\rt\}\nonumber\\
\qquad\qquad\qquad\qquad\quad\ = \vdperp\cdot\lt\{\zeta^{\mp},\vdperp\zeta^{\pm}\rt\},
\eea
we integrate by parts the term of interest, which yields
\bea
\Re\lt[\zeta_{\vk}^{\pm}\lt\la e^{i\vk\cdot\vr}\lt(\lt\{\zeta^\mp,\dperp^2\zeta^\pm\rt\}
\pm \lt\{\dd_j\zeta^-,\dd_j\zeta^+\rt\}\rt)\rt\ra\rt]\nonumber\\
= -\Re\lt[\lt\la\vdperp\lt(\zeta_{\vk}^{\pm}e^{i\vk\cdot\vr}\rt)\cdot\lt\{\zeta^{\mp},\vdperp\zeta^{\pm}\rt\}\rt\ra\rt]\nonumber\\
= -\Re\lt[\lt\la\lt(\vZ_{\vk}^{\pm}e^{i\vk\cdot\vr}\rt)\cdot\lt(\vZ^{\mp}\cdot\vdperp\rt)\vZ^{\pm}\rt\ra\rt].\label{eq:Elsasser_transfer_k}
\eea
This expresses the transfer of energy from $\vZ^{\pm}$ into the mode $\vZ_{\vk}^{\pm}$ through the intermediary field $\vZ^{\mp}$.

For a wavenumber shell $K$ (a set of wavenumbers characterised by some restriction, e.g., a sphere $K = \lt\{\vk:|\vk| = k\rt\}$) and a field~$f$, we define the filtered field
\beq
f_{K} = \sum_{\vk\in K}f_{\vk}e^{i\vk\cdot\vr}.
\eeq
Then the total field is $f = \sum_{K}f_{K}$ and the whole wavenumber space is a union of the shells $K$. We substitute \exref{eq:Elsasser_transfer_k} into \exref{eq:Elsasser_energy_k}, sum over $\vk \in K$, and decompose the source field into a sum over wavenumber shells:
\bea
\frac{\dd}{\dd t}\frac{1}{2}\lt\la\lt|\vZ_{K}^{\pm}\rt|^{2}\rt\ra + \sum_{Q}\Re\lt[\lt\la\vZ_{K}^{\pm}\cdot\lt(\vZ^{\mp}\cdot\vdperp\rt)\vZ_{Q}^{\pm}\rt\ra\rt]\nonumber\\
\qquad \qquad \qquad \qquad = \Re\lt[\lt\la(Z_{x}^{\pm})_{K}a_{K}^{*}\rt\ra\rt]. \label{eq:Elsasser_energy_shells}
\eea
Based on \exref{eq:Elsasser_energy_shells}, we now define the transfer rate of Elsasser energy from shell $Q$ to shell $K$ as
\bea
T^{\pm}(Q,K) \equiv -\Re\lt[\lt\la\vZ_{K}^{\pm}\cdot\lt(\vZ^{\mp}\cdot\vdperp\rt)\vZ_{Q}^{\pm}\rt\ra\rt].\label{eq:ElsTransfers}
\eea
An analogous calculation for the buoyancy field, starting from \exref{eq:a_zeta}, gives the transfer rate of buoyancy energy [see \exref{eq:asq}] from shell $Q$ to shell $K$,
\bea
T^{a}(Q,K) \equiv -\frac{1}{N^{2}}\Re\lt[\lt\la a_{K}\lt(\vuperp\cdot\vdperp\rt)a_{Q}\rt\ra\rt].\label{eq:aTransfers}
\eea
These rates have two important properties. Since $\vZ^{\mp}$ is divergence-free,
\bea
T^{\pm}(Q,K) + T^{\pm}(K,Q)\nonumber\\
\qquad = -\Re\la\vdperp\cdot[\vZ^{\mp}(\vZ_{K}^{\pm}\cdot\vZ_{Q}^{\pm})]\ra = 0,
\eea
and similarly for $T^{a}$, with $\vuperp$ in place of $\vZ^{\mp}$. Thus, the rates of energy transfer from $Q$ to $K$ and from $K$ to $Q$ are negatives of each other, and, setting $Q = K$, we see that there is no net transfer of energy from a shell to itself, $T(K,K) = 0$ (here $T$ stands for $T^{\pm}$ or $T^{a}$). Hence, in the absence of sources and sinks, the nonlinear terms conserve the Elsasser and buoyancy energies, as expected.

\section{Scaling theory of imbalanced turbulence and transport} 
\label{app:imb}
In this appendix, we sketch a scaling theory of an imbalanced subcritical state of Alfv\'enic turbulence in an unstably stratified but shallow (and so 3D-stable) box.

\subsection{Surfing the strong wave}
\label{sec:surf}

We start with the assumption that the parity symmetry is broken and the turbulent state is imbalanced. In the frame moving with the stronger Elsasser field---which, without loss of generality, we take to be $\zeta^{+}$---\exsand{eq:zeta}{eq:a_zeta} become
\bea
\nonumber
\frac{\dd}{\dd t}\dperp^2\zeta^+ + \lt\{\zeta^-,\dperp^2\zeta^+\rt\}\\
\label{eq:zetap}
\qquad\qquad\qquad\qquad + \lt\{\dd_j\zeta^-,\dd_j\zeta^+\rt\}
= -\frac{\dd a}{\dd y},\\
\nonumber
\frac{\dd}{\dd t}\dperp^2\zeta^- +
\underbox{2\vA\frac{\dd}{\dd z}\dperp^2\zeta^- + \lt\{\zeta^+,\dperp^2\zeta^-\rt\}}{4.5cm}{$2\vA\dpar\dperp^2\zeta^- + \lt\{\zeta^-,\dperp^2\zeta^-\rt\}$}\\
\label{eq:zetam}
\qquad\qquad\qquad\qquad - \lt\{\dd_j\zeta^-,\dd_j\zeta^+\rt\} = -\frac{\dd a}{\dd y},\\
\frac{\dd a}{\dd t} +
\underbox{\vA\frac{\dd a}{\dd z} +\!\lt\{\frac{\zeta^+\!+ \zeta^-}{2},a\rt\}}{3.4cm}{$\vA\dpar a + \lt\{\zeta^-,a\rt\}$} =\!-N^2\frac{\dd}{\dd y}\frac{\zeta^+\!+\zeta^-}{2}. \label{eq:a_zetapm}
\eea
In this frame, the stronger field~$\zeta^+$ does not move,
but is injected by buoyancy and nonlinearly advected
and ``vortex-stretched'' (the last term on the left-hand side) by the weaker field~$\zeta^-$,
according to~\exref{eq:zetap}. The weaker field moves at the velocity~$2\vA$,
but a simple rearrangement of the nonlinear
terms in~\exref{eq:zetam} shows that the propagation is in fact along the exact perturbed magnetic field
(whose perturbed part mostly consists of the stronger Elsasser field),
while the remaining nonlinearity can be expressed as the advection of $\zeta^-$ by itself plus vortex
stretching by $\zeta^+$, with the former being obviously negligible compared to the latter.
The same rearrangement in~\exref{eq:a_zetapm} shows that the buoyancy field moves at the velocity~$\vA$
along the exact field line and is advected (weakly) by the weaker Elsasser field.  

This form of the dynamical equations makes it clear how it was possible, in our numerical experiment, for both the $\zeta^-$ and $a$ fields to appear not to propagate anywhere in the frame moving with~$\zeta^+$: the stronger Elsasser field will successfully drag the other two with it if their variation along the exact field lines turns out to be weaker than along the mean field, which requires the nonlinear part of $\kpar$ to be comparable to (and nearly cancel) $k_z$:
\beq
\kpar \sim k_z + \frac{\dvBperp}{B_0}\cdot\vdperp \ll k_z.
\label{eq:kpar}
\eeq
Letting $k_z\sim L_z^{-1}$ (the parallel size of the system) and estimating $\dvBperp/B_0\sim Z^+/\vA$,
we deduce that
\beq
Z^+ \sim \vA\frac{\lambda_-}{L_z},
\label{eq:Zp_scaling}
\eeq
where $\lambda_-$ is the perpendicular correlation length of $\zeta^{-}$ (which, in this argument, should be the same as the perpendicular correlation length~$\lambda_{a}$ of~$a$).

\subsection{Injection of Elsasser field}

Let us now see what else can be deduced from \exsdash{eq:zetap}{eq:a_zetapm}. 
It seems to be an inevitable consequence of~\exref{eq:zetap} that the dynamics of the stronger
Elsasser field are a balance between its injection by buoyancy and its nonlinear advection
(or stretching) by the weaker field. In terms of the fields' amplitudes $Z^\pm\sim\zeta^\pm/\lambda_\pm$
and~$a$, and their perpendicular correlation lengths $\lambda_{\pm}$ and $\lambda_a$, this
balance can be written as follows:
\beq
\frac{Z^+Z^-}{\lambda_+\lambda_-} \sim \frac{a}{\lambda_a}
\hence Z^- \sim \frac{a \lambda_+}{Z^+} \sim a \frac{L_z}{\vA}\frac{\lambda_+}{\lambda_-}.
\label{eq:inj_nlin}
\eeq
The second set of relations follows from $\lambda_a\sim\lambda_-$, posited at the end of \apref{sec:surf}, and then from~\exref{eq:Zp_scaling}.  

\subsection{Critical balance}

In fact, in order for \exref{eq:inj_nlin} to be plausible, we must assume that the weaker field does not propagate away quickly. Specifically, we shall assume that the parallel correlation length $\lpar$ of the weaker field (parallel to the exact field line determined by the stronger field) is set by the critical balance between the propagation rate and the nonlinear stretching rate (cf.~\secref{sec:CB}):\footnote{~This assumption is rich in nuance. The standard argument for critical balance (repeated by us in \secref{sec:CB}) is that the parallel correlation scale is the distance that an Alfv\'en wave can propagate during one nonlinear time because points along the field that are separated by greater distances will decorrelate~\cite{GS95,GS97,boldyrev05,nazarenko11}. However, in imbalanced turbulence, the weaker field is distorted by the stronger one over the nonlinear time $\lambda_+/Z^+$, which will generally be shorter than the nonlinear time $\lambda_-/Z^-$ over which the stronger field is decorrelated by the weaker field. It is the latter time, therefore, that must be assumed to be the correlation time of {\em both} the stronger and the weaker fields---i.e., the distortion of the latter on the shorter time scale $\lambda_+/Z^+$ is, in fact, coherent over the longer time $\lambda_-/Z^-$~\cite{chandran19,lithwick07}. The critical balance~\exref{eq:CBplus}, therefore, is based not on the principle of causality but on the idea that after time $\lambda_+/Z^+$, the weaker field is order-unity distorted on the parallel scale $\lpar \sim \vA\lambda_+/Z^+$ while still temporally coherent. For a reader intimately familiar with imbalanced-turbulence lore (for a detailed review of which, see~\cite{sch22}), we observe that this is similar, but, in the present context, subtly different from the notion of ``propagation critical balance''~\cite{beresnyak08}, whereby the parallel correlation scale is set by the typical uncertainty in the parallel gradient arising from the nonlinear part of~$\kpar$ in~\exref{eq:kpar}. If we went along with this, we would have to assume $\lpar \sim \vA \lambda_-/Z^+ \sim L_z$ [see~\exref{eq:Zp_scaling}], whereas we are explicitly demanding $\lpar \gg L_{z}$, with $\lpar/L_z$ increasing as $\Lambda$ decreases, as \exref{eq:lpar_scaling} predicts (cf.~\Figref{fig:slope_scan_mag_rec}).}
\beq
\frac{\vA}{\lpar} \sim \frac{Z^+}{\lambda_+}.
\label{eq:CBplus}
\eeq
The balance between buoyancy and nonlinearity in~\exref{eq:zetam} then adds no
further information, leading again to~\exref{eq:inj_nlin}. 
Using~\exref{eq:Zp_scaling} in~\exref{eq:CBplus}, we get 
\beq
\lpar \sim \frac{\lambda_+}{\lambda_-} L_z,
\label{eq:lpar_scaling}
\eeq
so $\lpar > L_z$ provided $\lambda_+>\lambda_-$. This is indeed what we see in our numerical experiment: the perpendicular correlation scales of $\zeta^-$ and~$a$ are visibly smaller than that of $\zeta^+$ (see \Figsand{fig:elsasser_fields_imbalanced}{fig:elsasser_snapshot_xz} and the spectra in \Figref{fig:Lz1_25_perpspectra}). \Figref{fig:slope_scan_mag_rec} also shows that $\lpar$, inferred from the ``knee'' position $\zk$, is greater than $L_{z}$ for $\Lambda \leq 1.25$, and $\lpar/L_{z}$ increases as $\Lambda$ decreases ($\zk/L_{z} = 1.6$, $1.3$, and $1.05$ for $\Lambda = 0.3125$, $0.625$, and $1.25$, respectively).

\subsection{Injection of buoyancy}

\begin{figure*}[t!]
	\centering
	\includegraphics[width=\linewidth]{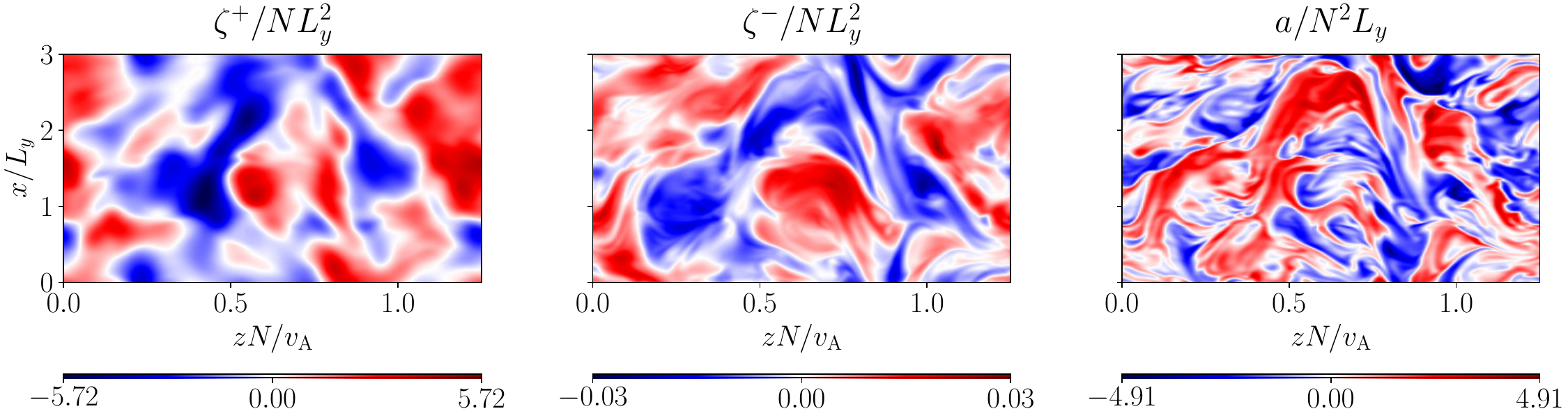}
	\caption{Snapshot of the fields in the $x$-$z$ plane for the simulation with $\Lambda = 1.25$ shown in Figures~\ref{fig:elsasser_fields_imbalanced}, \ref{fig:Lz1_25_perpspectra}, and~\ref{fig:hf_injection_dissipation_imbalanced}. Note the different colour scales.}
	\label{fig:elsasser_snapshot_xz}
\end{figure*}

We may argue further that the parallel correlation lengths of~$a$ and~$\zeta^+$
are the same as that of~$\zeta^-$ (which is also supported by numerics as suggested by their structure along the mean field, shown in \Figref{fig:elsasser_snapshot_xz}).
Indeed, $\zeta^+$ is nonlinearly distorted by $\zeta^-$, and thus the parallel
coherence of the latter may be expected to be imprinted on the former; 
since $a$ is sourced (and advected) by $\zeta^\pm$, it will, in turn, inherit
their parallel coherence.

With this in hand, and assuming also that the nonlinear advection rate of $a$ by $\zeta^-$ is not larger than the stretching rate~\exref{eq:CBplus},
\beq
\frac{Z^-}{\lambda_-} < \frac{Z^+}{\lambda_+} \sim \frac{\vA}{\lpar},
\label{eq:rates}
\eeq
we deduce from~\exref{eq:a_zetapm} another useful dynamical balance:
\beq
\frac{\vA}{\lpar}\,a \sim N^2 Z^+
\hence a \sim N^2\lambda_+.
\label{eq:a_scaling}
\eeq
The last relation follows upon application of~\exref{eq:CBplus}. Using it in~\exref{eq:inj_nlin}, we get
\beq
Z^- \sim N^2\frac{L_z}{\vA}\frac{\lambda_+^2}{\lambda_-}.
\label{eq:Zm_scaling}
\eeq

\subsection{Scalings}\label{sec:scalings}

So we now have partial predictions for the amplitudes of all three fields: the stronger Elsasser field~\exref{eq:Zp_scaling}, the weaker one~\exref{eq:Zm_scaling}, and the buoyancy~\exref{eq:a_scaling}. Note that the condition~\exref{eq:rates} on the nonlinear rates can now be checked:
\beq
\frac{Z^-}{\lambda_-}\sim N^2\frac{L_z}{\vA}\frac{\lambda_+^2}{\lambda_-^2}
< \frac{Z^+}{\lambda_+}\sim \frac{\vA}{L_z}\frac{\lambda_-}{\lambda_+}
\eeq
holds provided 
\beq
\frac{\lambda_-}{\lambda_+} > \lt(\frac{NL_z}{\vA}\rt)^{2/3} = \Lambda^{2/3},
\eeq
which imposes a constraint on the scaling of the perpendicular correlation lengths with the normalised box size along the mean field.

We parametrise our ignorance of these scalings by letting them be as follows, in terms of our one and only parameter~$\Lambda$, already defined in~\exref{eq:Lambda_def}:
\beq
\frac{\lambda_-}{\Lperp} \sim \Lambda^{\mu},\quad
\frac{\lambda_+}{\Lperp} \sim \Lambda^{-\sigma},\quad
\mu + \sigma < \frac{2}{3}. 
\eeq
Here $\mu>0$ reflects the tendency for the perpendicular correlation length of $\zeta^-$ and $a$ to get smaller as the box gets shallower, as suggested by the numerics, whereas $\sigma>0$ parametrises the possibility for a $\Lambda$-dependent alignment between the Elsasser fields to emerge and weaken the vortex-stretching nonlinearity in \exsand{eq:zetap}{eq:zetam} (this is because $\vZ^+$ might dynamically shear itself into alignment with $\vZ^-$; see~\cite{chandran15} or the review~\cite{sch22}). Then \exref{eq:Zp_scaling}, \exref{eq:Zm_scaling}, \exref{eq:a_scaling}, and \exref{eq:lpar_scaling} become
\bea
\frac{Z^+}{N\Lperp} \sim \Lambda^{-(1-\mu)},\quad
\frac{Z^-}{N\Lperp} \sim \Lambda^{1-\mu-2\sigma},\\
\frac{a}{N^2\Lperp} \sim \Lambda^{-\sigma},\quad
\lpar\kc \sim \Lambda^{1-\mu-\sigma},
\label{eq:Lam_scalings}
\eea
where $\kc=N/\vA$ was introduced in~\exref{eq:unstab}. Hence the turbulent heat flux is
\beq
Q \sim \QB \Lambda^{-\alpha},\quad \alpha = 1 - \mu + \sigma. \label{eq:subcritQscaling}
\eeq

Suspending further speculation about ways to determine the unknown exponents~$\mu$ and~$\sigma$, we may check that the scalings~\exref{eq:Lam_scalings} are consistent with numerics. As is evident in \Figref{fig:subcrit_field_scalings}, this is roughly the case: the measured exponents lie between, or close to, those obtained for $\mu = 1/6$ and $\sigma = 1/12$ and for the simpler choice $\mu = 1/3$ and $\sigma = 0$. The corresponding heat-flux scaling exponents, $\alpha = 11/12$ and $2/3$, bracket the measured $\alpha \approx 0.7$ (\Figref{fig:heatflux_subcrit}).

\section{Double-diffusive instabilities in Alfv\'enically stabilised stratified atmospheres}
\label{app:ddiff}

The purpose of this appendix is to illustrate how our system, even in the regime that is ideally stable according to~\exref{eq:unstab}, can still extract energy from an ``unstably stratified'' ($N^2>0$) equilibrium if the magnetic field and the heat are not equally well frozen into the fluid motions, i.e., if they diffuse at different rates.

Consider the linearised system~\exsdash{eq:Phi}{eq:a} with viscosity~$\nu$, magnetic diffusivity~$\eta$, and thermal\footnote{~Throughout this appendix, we use the heat interpretation of the buoyancy field, $a$, as it is the more intuitive way to interpret the diffusion of the buoyancy, rather than density diffusion.} diffusivity~$\varkappa$, i.e., with $\nu\dperp^4\Phi$, $\eta\dperp^2\Psi$, and $\varkappa\dperp^2a$ added to the right-hand sides of \exref{eq:Phi}, \exref{eq:Psi}, and \exref{eq:a}, respectively. We write it in terms of the radial velocity, $u_x = -\dd\Phi/\dd y$, the buoyancy,~$a$, and the radial acceleration due to the magnetic tension,
\beq
a_{\rm M} \equiv \vA^{2}\frac{\partial}{\partial z}\frac{\dB_{x}}{B_{0}} = -\vA\frac{\dd^2\Psi}{\dd y\,\dd z}.
\eeq
Applying $-\dperp^{-2}\dd/\dd y$ to the linearised \exref{eq:Phi} and $-\vA\dd^2/\dd y\dd z$ to \exref{eq:Psi}, we get
\bea
\frac{\partial u_{x}}{\partial t} = a_{\rm M} + \dperp^{-2}\frac{\partial^{2}a}{\partial y^{2}} + \nu\dperp^{2}u_{x}, \label{eq:ux_DEI}\\
\frac{\partial a_{\rm M}}{\partial t} = \vA^{2}\frac{\partial^{2}u_{x}}{\partial z^{2}} + \eta\dperp^{2}a_{\rm M}, \label{eq:aM_DEI}\\
\frac{\partial a}{\partial t} = N^2u_{x} + \varkappa\dperp^2a. \label{eq:a_DEI}
\eea
In these variables, each term on the right-hand side of~\exref{eq:ux_DEI} is a radial force per unit mass---magnetic tension, buoyancy, and viscous drag---so the energy exchanges and phase relations discussed below can be read off directly.

Solving as usual for perturbations $\propto e^{i(\vk\cdot\vr-\omega t)}$, we find the dispersion relation
\beq
\lt(\omega + i\gnu\rt)\lt(\omega + i\geta\rt) = \omA^{2} - \bN^2\frac{\omega + i\geta}{\omega + i\gkap},
\label{eq:DR_diff}
\eeq
where $\gnu = \nu\kperp^2$, $\geta = \eta\kperp^2$, $\gkap = \varkappa\kperp^2$, $\bN^2 = N^2k_y^2/\kperp^2$, and $\omA = k_{z}\vA$. In the absence of dissipation ($\gnu=\geta=\gkap=0$), we recover the ideal dispersion relation~\exref{eq:DR_ideal}. When all three diffusivities are the same ($\gnu=\geta=\gkap$, which is the case in all our simulations), the same thing happens, except that all modes acquire the same damping rate (shifting the stability condition slightly):
\beq
\lt(\omega + i\gnu\rt)^2 = \omA^{2} - \bN^2.
\eeq

It is also possible to show that there are no diffusively driven instabilities when $\gnu\neq\geta=\gkap$. In this case, the dispersion relation~\exref{eq:DR_diff} becomes
\beq
\lt(\omega + i\gnu\rt)\lt(\omega + i\geta\rt) = \omA^{2} - \bN^2,
\eeq
whose solution is
\beq
\omega = -i\frac{\gnu + \geta}{2} \pm \sqrt{\omA^{2} - \bN^2 - \lt(\frac{\gnu - \geta}{2}\rt)^{2}}. \label{eq:omega_kappaeta}
\eeq
In the ideally unstable case, $\omA^{2} < \bN^{2}$, it is straightforward to show that
\beq
\Im(\omega) \leq \sqrt{\bN^{2} - \omA^{2}} - \min(\gnu,\geta),
\eeq
which corresponds to a (slightly) damped interchange mode. In the ideally stable case, $\omA^{2} \geq \bN^{2}$, we have
\beq
\Im(\omega) \leq -\frac{\gnu + \geta}{2} + \lt|\frac{\gnu - \geta}{2}\rt| = -\min(\gnu,\geta).
\eeq
Thus, when the thermal and magnetic diffusivities are the same (and independently of the value of viscosity), diffusion has a purely stabilising effect. Let us now discuss what happens when they differ.

Much of what follows can be understood in energetic terms. For a single Fourier mode, multiplying \exsdash{eq:ux_DEI}{eq:a_DEI} by $u_x^*$, $a_{\rm M}^*/\omA^2$, and $-(k_y^2/\kperp^2)a^*/N^2$, respectively, and adding the real parts, we find
\bea
\frac{\rmd W}{\rmd t} = -\gnu|u_x|^2 - \frac{\geta}{\omA^2}|a_{\rm M}|^2 + \frac{\gkap}{N^2}\frac{k_y^2}{\kperp^2}|a|^2, \label{eq:energy}\\
W \equiv \frac{1}{2}\lt(|u_x|^2 + \frac{|a_{\rm M}|^2}{\omA^2} - \frac{1}{N^2}\frac{k_y^2}{\kperp^2}|a|^2\rt), \label{eq:W_def}
\eea
which is a Fourier-space analogue of the quantity conserved by the ideal system in~\exref{eq:stability}. Viscosity and resistivity always reduce~$W$, whereas for $N^2>0$, thermal diffusion increases $W$ because it erodes buoyancy perturbations, which contribute negatively to~$W$. For a normal mode, $W \propto e^{2\gamma t}$, where $\gamma = \mathrm{Im}(\omega)$, so the left-hand side of \exref{eq:energy} is $2\gamma W$. Therefore, a mode with $W > 0$, such as an Alfv\'en wave, can be destabilised only by thermal diffusion [which makes the right-hand side of \exref{eq:energy} positive], whereas a mode with $W<0$, in which the buoyancy term outweighs the kinetic and magnetic ones, grows if $W$ is dissipated only by viscosity or resistivity. We will meet one instability of each of these two kinds below.

The instabilities that arise when thermal and magnetic diffusivities differ  are reminiscent of the phenomena known in geophysics as ``double-diffusive'' instabilities, capable of destabilising ideally stable convection (see the review~\cite{turner74}, references therein, and references to it). Indeed, with $\omega = ip$, \exref{eq:DR_diff} becomes
\bea
\lt(p + \gnu\rt)\lt(p + \geta\rt)\lt(p + \gkap\rt) + \omA^2\lt(p + \gkap\rt)\nonumber\\
\qquad\qquad\qquad\qquad\qquad - \bN^2\lt(p + \geta\rt) = 0,
\label{eq:DR_cubic}
\eea
which has precisely the form of the dispersion relation of linear, 2D, Boussinesq thermohaline convection [see equation~(8.1.8) of~\cite{turner73}], with the magnetic tension playing the role of the stabilising component and the buoyancy that of the destabilising one. The primary difference is in what provides the stabilisation: in thermohaline convection, it is a stably stratified component, whereas, in the present case, the stratification is unstable, but magnetic tension stabilises buoyant motions. Because $\omA^2 = k_z^2\vA^2$ depends on the parallel wavenumber, this stabilisation is available only to 3D perturbations. A different analogy with thermohaline convection, in which it is the magnetic pressure that plays the role of one of the two components, is well known for magnetic-buoyancy instabilities~\cite{hughes21}. Although our dispersion relation maps onto the one studied in \cite{turner73}, we analyse it in full below to highlight the different physics of our system. 

In the thermohaline language, double-diffusive instabilities are of the ``diffusive'' (oscillatory, or overstable) type when the destabilising component diffuses faster ($\varkappa>\eta$) and of the ``finger'' (direct) type when the stabilising one does ($\eta>\varkappa$) (see section~8.1 of~\cite{turner73}). Below, we consider the two limiting cases, which are analogues of the ``semi-convection'' and ``salt-fingering'' instabilities in the astrophysical (see the review \cite{garaud18} and references therein) and geophysical contexts \cite{radko13}, respectively. We refer to them as double-diffusive instabilities (DDI). Although one of the two diffusivities vanishes in each of these limits, it is the difference between them that matters---as shown above, there are no such instabilities when $\eta=\varkappa$ \cite{turner73,hughes21}; this is also the terminology used for analogous modes in~\cite{zhang26}.

\subsection{Thermal double-diffusive instability (tDDI)}
\label{app:tDDI}
Consider the simplified case $\gnu=\geta=0$, $\gkap\neq 0$. Then \exref{eq:DR_diff} becomes
\beq
\omega^2 = \omA^{2} - \bN^2\frac{\omega}{\omega + i\gkap}. \label{eq:tDEI_DR}
\eeq
 Substituting $\omega = \omega_{\rm r} + i\gamma$ into~\exref{eq:tDEI_DR}, its imaginary part gives
\beq
\omega_{\rm r}\lt\{\gamma - \frac{\gkap\bN^{2}}{2\lt[\omega_{\rm r}^{2} + \lt(\gamma + \gkap\rt)^{2}\rt]}\rt\} = 0. \label{eq:tDEI_DR_im}
\eeq
Thus, every oscillatory mode ($\omega_{\rm r}\neq0$) grows if $\bN^{2}>0$ and decays if $\bN^{2}<0$, at the rate
\beq
\gamma = \frac{\gkap\bN^{2}}{2\lt[\omega_{\rm r}^{2} + \lt(\gamma + \gkap\rt)^{2}\rt]}. \label{eq:tDEI_gamma}
\eeq
In the case of growth, it is straightforward to show that this is bounded above by $\bN/2\sqrt{2}$. The real part of \exref{eq:tDEI_DR} gives the relation
\bea
\omega_{\rm r}^{2} - \gamma^{2} = \omA^{2} - \frac{\bN^{2}\lt(\omega_{\rm r}^{2} + \gamma^{2} + \gkap\gamma\rt)}{\omega_{\rm r}^{2} + \lt(\gamma + \gkap\rt)^{2}}. \label{eq:tDEI_DR_real}
\eea
On the stability boundary ($\gamma = 0$), \exref{eq:tDEI_DR_im} requires $\omega_{\rm r} = 0$, whereas \exref{eq:tDEI_DR_real} then requires $\omega_{\rm r}^{2} > 0$, a contradiction. Hence, no root of~\exref{eq:tDEI_DR} can cross the real axis. Since the roots depend continuously on the parameters, the number of unstable roots is therefore the same everywhere in the parameter space with $\bN^{2} > 0$. It is two\footnote{~With $\gnu=\geta=0$, the left-hand side of \exref{eq:DR_cubic} flips sign between $-i\omega = p = -\gkap$ and $-\gkap - \bN$, so the third root is always real, located in $(-\gkap - \bN, -\gkap)$, and hence the corresponding mode is purely damped.}, as the limit~\exref{eq:tDEI_omega} below shows. Individual branches can, however, change from oscillatory to purely growing.

When $\omA \geq \bN$, the two unstable modes are an oscillatory pair, $\omega = \pm\omega_{\rm r} + i\gamma$. For $\gamma \geq 0$, the fraction in~\exref{eq:tDEI_DR_real} is at most~$\bN^{2}$, so $\omega_{\rm r}^{2} - \gamma^{2} \geq \omA^{2} - \bN^{2} \geq 0$. Thus, in an unstably stratified atmosphere, thermal diffusion (in the absence of viscosity and resistivity) destabilises every ideally stable Alfv\'en wave. When $\omA < \bN$, the two unstable modes can instead be purely growing. Indeed, for small~$\gkap$, \exref{eq:tDEI_DR} has two purely growing modes [see \exsand{eq:tDEI_small}{eq:tDDI_growing_small} below], which merge into an oscillatory pair [see \exref{eq:tDEI_omega}] as $\gkap$ increases (shown in \Figref{fig:tDEI_growthrate}). The physics of these instabilities is best understood by taking various subsidiary limits of \exref{eq:tDEI_DR}, which we do for the remainder of this section.

\subsubsection{Limit of strong diffusion (weak stratification).}
\begin{figure}[t!]
	\centering
	\includegraphics[width=\linewidth]{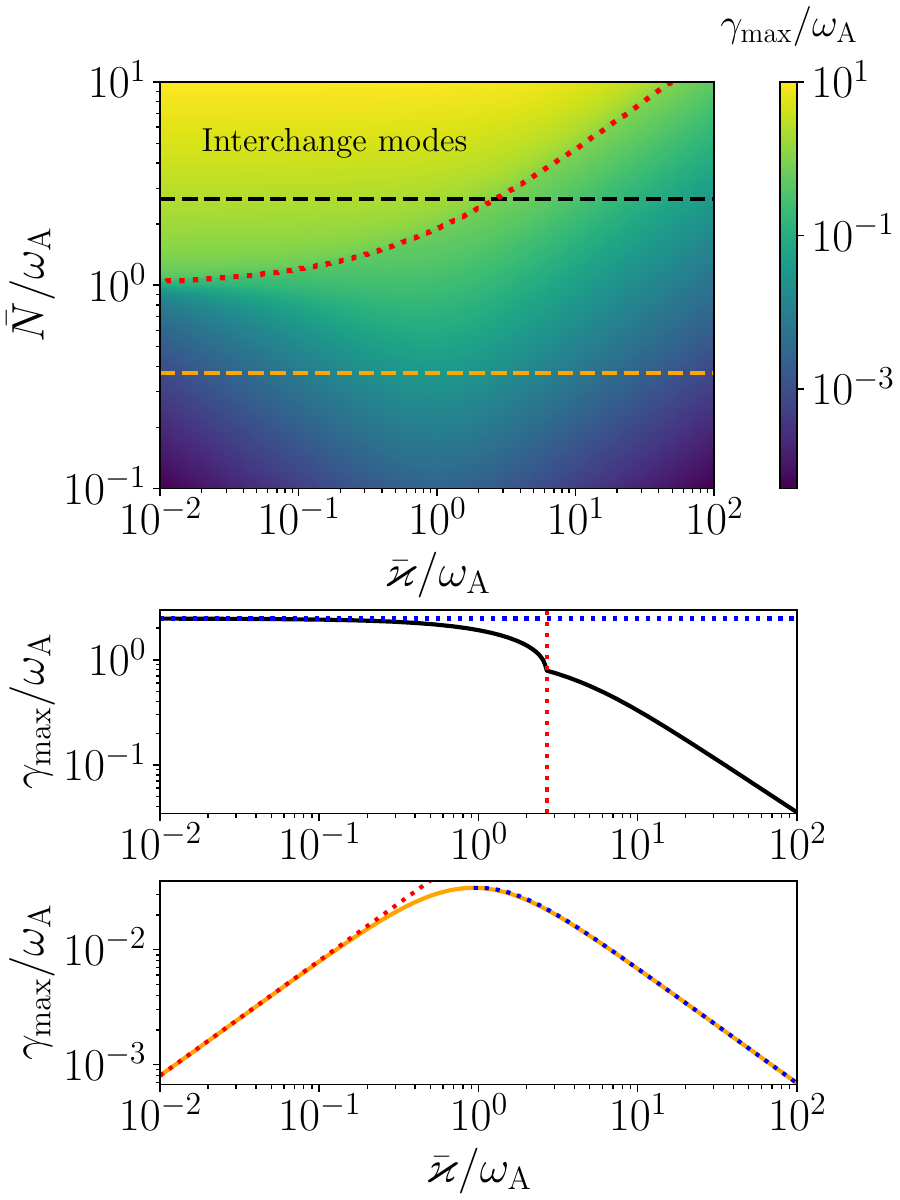}
	\caption{Growth rate for the fastest-growing solution of the tDDI dispersion relation~\exref{eq:tDEI_DR}. Top panel: the growth rate as a function of~$\bN$ and~$\gkap$, all normalised to the Alfv\'en frequency $\omA = k_{z}\vA$. The red dotted curve marks where the real frequency of the fastest-growing mode becomes non-zero: above and to the left of it, the fastest-growing mode is the purely growing interchange mode; below and to the right of it, it is an oscillatory tDDI mode. Middle panel: the cut corresponding to the black dashed line in the top panel, at $\bN/\omA \approx 2.66$ (in the ideally unstable regime). For $\gkap \ll \omA$, the maximum growth rate corresponds to the interchange mode, $\gamma \approx \sqrt{\bN^{2} - \omA^{2}}$ (plotted as the blue dotted line). As $\gkap$ increases, the interchange mode is weakened until it merges with the slower purely growing mode and they turn into an oscillatory tDDI pair---here, at $\gkap \approx 2.65\omA$ (red dotted line). For $\gkap \gg \omA$, $\gamma \propto \gkap^{-1}$, as predicted by~\exref{eq:tDEI_omega}. Bottom panel: the cut corresponding to the orange dashed line, at $\bN/\omA \approx 0.37$ (in the ideally stable regime). The growth rate initially increases linearly with $\gkap$ [the red dotted line, corresponding to~\exref{eq:tDEI_small}], peaks at $\gkap \approx \omA$ at a value of $\gamma_{\rm max} \approx 0.25\bN^{2}/\omA$ [see~\exref{eq:tDEI_max_growth}], and then decreases as $\gkap^{-1}$, plotted as a blue dotted line, corresponding to~\exref{eq:tDEI_omega}.}
	\label{fig:tDEI_growthrate}
\end{figure}

First, consider when the second term on the right-hand side of \exref{eq:tDEI_DR} is small, which will be the case if either $\bN \ll \omA \sim \gkap$ or $\bN \sim \omA \ll \gkap$. Then
\beq
\omega \approx \pm \omA + \frac{i\gkap\bN^2}{2\lt(\omA^{2} + \gkap^2\rt)}, \label{eq:tDEI_omega}
\eeq
always an unstable situation (we have only kept the leading-order real frequency). With $\geta=0$, \exsand{eq:aM_DEI}{eq:a_DEI} relate the fields exactly to the radial displacement~$\xi_x$, defined by $u_{x} = \dd\xi_x/\dd t = -i\omega\xi_{x}$:
\bea
a_{\rm M} = -\omA^{2}\xi_{x}, \label{eq:tDEI_aM}\\
\frac{k_{y}^{2}}{\kperp^{2}}a = \frac{\omega}{\omega + i\gkap}\bN^{2}\xi_{x} = \frac{\bN^{2}}{\omega^{2} + \gkap^{2}}\left(\omega^{2}\xi_{x} + \gkap u_{x}\right), \label{eq:tDEI_fields}
\eea
so, for the mode~\exref{eq:tDEI_omega}, to leading order,
\beq
\frac{k_{y}^{2}}{\kperp^{2}}a \approx \frac{\bN^{2}}{\omA^{2} + \gkap^{2}}\lt(\omA^{2}\xi_{x} + \gkap u_{x}\rt). \label{eq:semiconvection_buoyancy}
\eeq
To leading order, the mode is an Alfv\'en wave: it oscillates at $\omega\approx\pm\omA$, and the plasma is restored to its equilibrium position by the tension of the displaced field line, exactly as in the ideal case [see~\exref{eq:tDEI_aM}]. The crucial difference between the ideal case of an Alfv\'en wave and \exref{eq:semiconvection_buoyancy} is that there is a part of the buoyant acceleration that is in phase with the velocity, i.e., it acts as a negative drag. Over an oscillation, this part of the buoyancy allows the equilibrium gradient to do irreversible work on the plasma, leading to growing amplitudes and hence instability. This remains true in the ideally unstable case, $\bN > \omA$, within the second ordering above ($\bN\sim\omA\ll\gkap$): thermal diffusion erodes the buoyancy perturbation so quickly that, instead of the ideal relation $k_{y}^{2} a/\kperp^{2} = \bN^{2}\xi_{x}$, \exref{eq:semiconvection_buoyancy} becomes
\bea
\frac{k_{y}^{2}}{\kperp^{2}}a \approx \frac{\bN^{2}}{\gkap}u_{x}.\label{eq:semiconvection_buoyancy_largekap}
\eea
This is the large-$\gkap$ branch in the middle panel of \Figref{fig:tDEI_growthrate}.

A simple cartoon of the instability is as follows. As a blob of hot (cold) plasma is displaced into a colder (hotter) region, it loses (gains) heat by diffusion during its excursion. As the magnetic tension restores the blob to its original position, it is now colder (hotter) than it was before the displacement, and so it experiences a buoyancy force in the direction of its motion, because the stratification is unstable [$\bN^{2}>0$ in~\exref{eq:semiconvection_buoyancy}]. This is why there is a part of the buoyant acceleration that is in the same direction as the flow~$u_{x}$, increasing the amplitude of the Alfv\'enic oscillations over time and resulting in an instability. This ``overstable'' situation is the analogue of the ``diffusive'' form of the double-diffusive instability in oceanography~\cite{turner73}, or ``semi-convection'' in the astrophysical context~\cite{hughes21}, but with the restoring force provided by the magnetic tension of a 3D perturbation rather than by a stable stratification. If the stratification in our problem were stable ($\bN^{2} < 0$), there would be no oscillatory instability, and the Alfv\'en waves would be (slowly) damped [see~\exref{eq:tDEI_gamma}].

\subsubsection{Limit of weak diffusion (strong stratification).}
Another possible ordering is $\gkap \ll \bN \sim \omA \sim \omega$, which yields
\beq
\omega \approx \pm \sqrt{\omA^{2}-\bN^2} + \frac{i\gkap\bN^2}{2\lt(\omA^{2}-\bN^2\rt)},
\label{eq:tDEI_small}
\eeq
again unstable in the same, oscillatory way as before, provided $\omA>\bN$. The buoyancy is still given by~\exref{eq:tDEI_fields}, now with an in-phase component $\gkap\bN^{2}u_{x}/(\omA^{2} - \bN^{2})$ driving the instability. The same overstable mechanism operates in the collisional ITG fluid model of~\cite{zhang26} (their section~3.5 and Appendix~B.1): their double-diffusive modes are ideally stable oscillations destabilised by the diffusion of the temperature perturbation, with a growth rate of the same form as~\exref{eq:tDEI_small} [their equations~(64) and~(B.5), the latter including a viscous correction]. A difference is that, in their model, part of the restoring force is non-magnetic, so their double-diffusive modes exist even at $k_z=0$. That model has no resistivity, so it has no counterpart of the instability discussed in \apref{app:mDDI}.

For the same ordering but $\omA < \bN$, the two unstable modes in our system are purely growing: one is the interchange mode~\exref{eq:tDEI_small}, slightly weakened by thermal diffusion, and the other is a subdominant double-diffusive instability. Under the ordering $\omega\sim\gkap \ll \bN \sim \omA$, \exref{eq:tDEI_DR} gives
\bea
\omega \approx \frac{i\gkap\omA^{2}}{\bN^{2} - \omA^{2}}. \label{eq:tDDI_growing_small}
\eea
We do not explore this mode further, as it is clearly a subdominant instability.

\subsubsection{Fastest growth.}
Throughout this section, we have found that the growth rate of the oscillatory instability is small compared to~$\omA$ both at small and large~$\gkap$, because the negative-drag coefficient $\sim \gkap\bN^{2}/(\omA^{2} + \gkap^{2})$ is small either way: at $\gkap\ll\omA$, heat has little time to diffuse before a blob is returned by field-line tension, whereas at $\gkap\gg\omA$, heat is exchanged so fast that the blob's temperature excess is almost entirely lost to its surroundings [see \exref{eq:semiconvection_buoyancy_largekap}, set by the balance between advection and diffusion in~\exref{eq:a_DEI}]. The destabilisation is most effective when the heat exchange keeps pace with the oscillation, $\gkap\sim\omA$, giving the maximum growth rate
\beq
\gmax \sim \frac{\bN^{2}}{\omA}. \label{eq:tDEI_max_growth}
\eeq
In \Figref{fig:tDEI_growthrate}, we numerically reproduce these features, as well as provide evidence for the tDDI growth rate scalings with $\gkap$ in the asymptotic limits of \exsand{eq:tDEI_omega}{eq:tDEI_small}.

\subsection{Magnetic double-diffusive instability (mDDI)}
\label{app:mDDI}
\begin{figure}[t!]
	\centering
	\includegraphics[width=\linewidth]{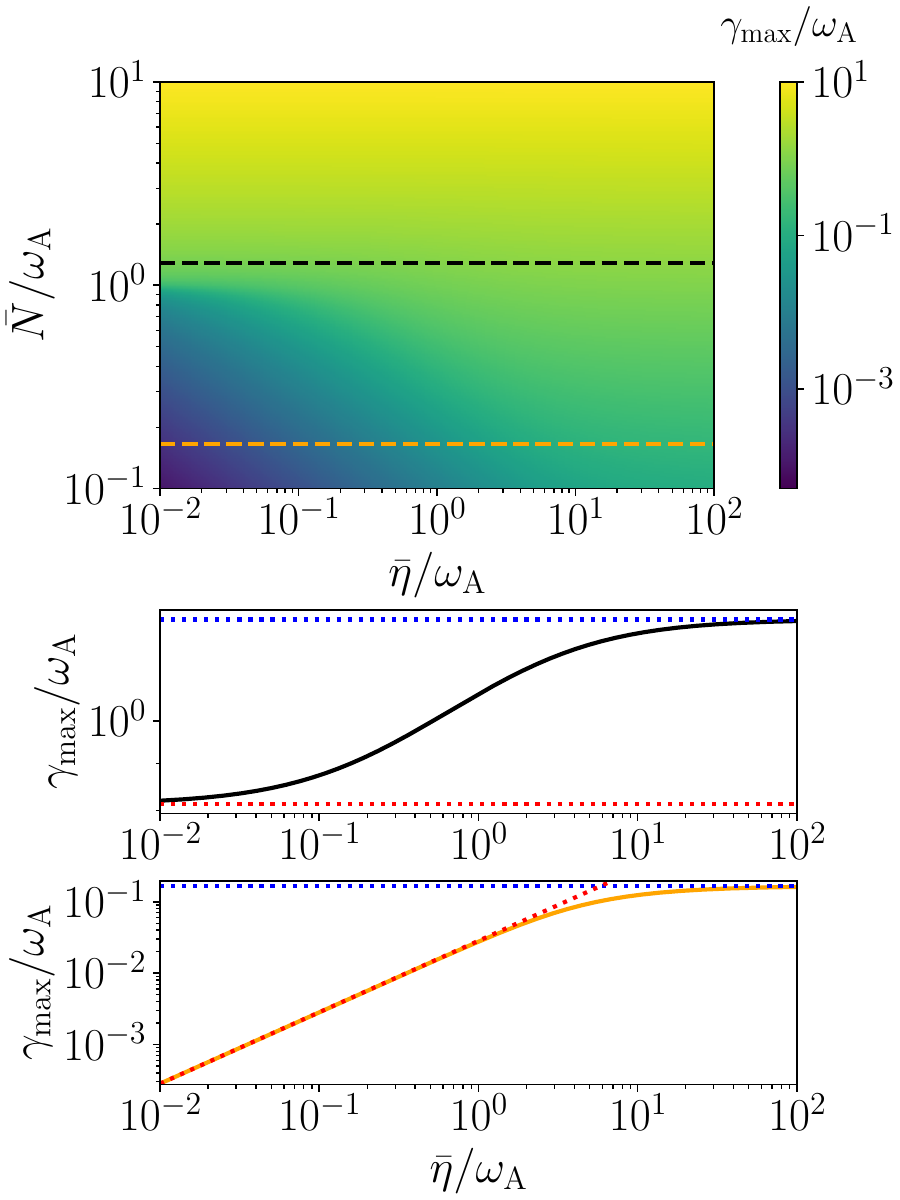}
	\caption{Growth rate for the unstable solution of the mDDI dispersion relation~\exref{eq:DR_eta}. Top panel: the growth rate as a function of $\bN$ and $\geta$, all normalised to the Alfv\'en frequency $\omA = k_{z}\vA$. The unstable mode is purely growing everywhere, so there is no sharp boundary between mDDI and the interchange mode. Middle panel: the cut corresponding to the black dashed line, taken at $\bN/\omA \approx 1.29$ (in the ideally unstable regime). For $\geta \ll \omA$, the growth rate corresponds to the interchange mode, $\gamma \approx \sqrt{\bN^{2} - \omA^{2}}$ (plotted as a red dotted line). As $\geta$ increases, the magnetic field diffuses before its tension can have any stabilising effect on the interchange mode, resulting in $\gamma \approx \bN$ [plotted as a blue dotted line; see~\exref{eq:mDEI_large_eta}]. Bottom panel: the cut corresponding to the orange dashed line, at $\bN/\omA \approx 0.17$ (in the ideally stable regime). The growth rate initially scales linearly with $\geta$ [the red dotted line, corresponding to~\exref{eq:mDEI_small}], until the mode turns into the resistively enabled interchange mode \exref{eq:mDEI_large_eta} (plotted as the blue dotted line) when $\geta \gg \omA$.}
	\label{fig:mDEI_growthrate}
\end{figure}

Consider now $\gnu=\gkap=0$, $\geta\neq0$. The dispersion relation~\exref{eq:DR_diff} is then
\beq
\omega^2 = \frac{\omA^{2}\omega}{\omega + i\geta} - \bN^2.
\label{eq:DR_eta}
\eeq
Similarly to the tDDI, the imaginary part of~\exref{eq:DR_eta} with $\omega = \omega_{\rm r} + i\gamma$ gives an exact result for oscillatory modes:
\beq
\omega_{\rm r}\lt\{\gamma + \frac{\geta \omA^{2}}{2\lt[\omega_{\rm r}^{2} + \lt(\gamma + \geta\rt)^{2}\rt]}\rt\} = 0, \label{eq:DR_eta_im}
\eeq
so they all decay, whatever the sign of~$\bN^{2}$. Alfv\'en waves are damped because resistive diffusion of the displaced field line weakens the tension that restores them, and so magnetic energy is constantly being lost from the system; in the language of~\exref{eq:energy}, $\rmd W/\rmd t = -\geta|a_{\rm M}|^{2}/\omA^{2} < 0$ here, so modes with $W > 0$ must decay. Unstable modes must therefore be purely growing, $\omega = i\gamma$, with \exref{eq:DR_eta} turning into
\beq
\gamma^{3} + \geta\gamma^{2} + \lt(\omA^{2} - \bN^{2}\rt)\gamma - \geta\bN^{2} = 0. \label{eq:gamma_eta_DR}
\eeq
For $\bN^{2}>0$, the coefficients of~\exref{eq:gamma_eta_DR} change sign exactly once, so, by Descartes' rule of signs, it has exactly one positive root, whatever the values of~$\omA$ and~$\geta$. At $\geta\rightarrow 0$, we recover the interchange mode for $\bN^{2} > \omA^{2}$. At $\bN^{2} < \omA^{2}$, the ideal mode is stable but the case with $\geta \neq 0$ is not. We refer to the mode corresponding to this root as the magnetic double-diffusive instability (mDDI). Its growth rate is bounded above by $\bN$ because the left-hand side of \exref{eq:gamma_eta_DR} is strictly positive for $\gamma \geq \bN$. For $\geta\gg\gamma\sim\bN\sim \omA$, \exref{eq:gamma_eta_DR} gives
\bea
\gamma^{2} = \bN^{2}. \label{eq:mDEI_large_eta}
\eea
This is the interchange instability resurrected in its full (but familiar) glory, now for $\omA>\bN$ [see \Figref{fig:mDEI_growthrate}]---resurrected because large resistivity destroys the Alfv\'enic tension's ability to quench it.

The more interesting case occurs when $\gamma \sim \geta \ll \bN \sim \omA$, with $\omA > \bN$. The unstable mode then evolves on the resistive time scale, so the inertia term in~\exref{eq:ux_DEI} is negligible, and tension balances buoyancy:
\beq
a_{\rm M} \approx -\frac{k_{y}^{2}}{\kperp^{2}}a. \label{eq:atot_mDEI}
\eeq
Substituting this into~\exref{eq:aM_DEI} and using~\exref{eq:a_DEI} with $\varkappa=0$, we get $(\omA^{2} - \bN^{2})u_{x} \approx \geta(k_{y}^{2}/\kperp^{2})a$, whence~\exref{eq:a_DEI} gives exponential growth at the rate\footnote{~This is equivalent to neglecting the left-hand side of \exref{eq:DR_eta}.}
\beq
\gamma \approx \frac{\geta\bN^{2}}{\omA^{2} - \bN^{2}}. \label{eq:mDEI_small}
\eeq
This instability, which requires the ideal mode to be stable ($\omA>\bN$) but the stratification to be unstable ($\bN^{2} > 0$), has a growth rate that appears similar in its form to that of the purely growing, subdominant tDDI~\exref{eq:tDDI_growing_small}. This is no coincidence: interchanging $k_{y}^{2} a/\kperp^{2}\leftrightarrow a_{\rm M}$, $\bN^{2}\leftrightarrow-\omA^{2}$, $\gkap\leftrightarrow\geta$ also swaps \exsand{eq:aM_DEI}{eq:a_DEI}, and hence maps~\exref{eq:DR_eta} onto~\exref{eq:tDEI_DR} and~\exref{eq:mDEI_small} onto~\exref{eq:tDDI_growing_small}. The scaling \exref{eq:mDEI_small} with~$\geta$ is reproduced in \Figref{fig:mDEI_growthrate}.

The physical picture of this mode is as follows. A blob of plasma displaced by~$\xi_{x}$ from its equilibrium position carries its heat with it, so its buoyant acceleration, $(k_{y}^{2}/\kperp^{2})a = \bN^{2}\xi_{x}$, is in the direction of the displacement. In the ideal, stable MHD regime, the tension of the field line to which the blob is attached would be $-\omA^{2}\xi_{x}$, larger in magnitude, and the blob would be pulled back. With resistivity, the field line slips through the plasma and its tension relaxes, so, on time scales $\sim1/\geta\gg1/\omA$, the blob experiences almost no net force: its buoyancy is balanced by the tension~\exref{eq:atot_mDEI}. Maintaining this balance while the tension decays resistively requires the blob to keep moving outwards, which further increases its buoyancy. The result is a runaway on the resistive time scale, at a rate proportional to the rate of diffusion~$\geta$ and to~$\bN^{2}$ (which encodes how unstable the stratification is), and inversely proportional to the net ideal stiffness $\omA^{2} - \bN^{2}$, so the growth is fastest close to ideal marginal stability. In the language of~\exref{eq:energy}, this quasi-static state has negative energy
\bea
W \approx -\frac{\bN^{2}|\xi_{x}|^{2}}{2}\left(1 - \frac{\bN^{2}}{\omA^{2}}\right) < 0,
\eea
so resistive dissipation causes perturbations to grow.

This instability is a 3D, magnetic analogue of the well-known ``salt-fingering'' instability in thermohaline convection. There, a cold, fresh parcel of water displaced upwards into warmer, saltier surroundings reaches thermal equilibrium faster than it gains salt, making it less dense than its surroundings and driving it further upwards~\cite{turner73}. The difference with the mDDI is that the parcel's stabilising content is its heat in thermohaline convection, whereas in the MHD case, it is the tension applied to the parcel by the magnetic field. As in thermohaline convection, when this stabilising content is lost faster than the destabilising one (salt in thermohaline convection and heat/buoyancy in MHD), an initial perturbation is rendered unstable.

\subsection{Discussion}

In all our simulations, the diffusivities are equal, so the DDIs are absent. Would they change the turbulence discussed in the main text if this were not the case? Note that, with $\nu=\varkappa=0$, the mDDI is unstable at all $k_{y}\neq0$ and $k_{z}\neq0$, and grows at nearly the 2D interchange rate~$\bN$ where $\geta\gg\omA^{2}/\bN$, i.e., at small scales. The tDDI is likewise unstable at all such wavenumbers (with $\nu=\eta=0$), either as an overstable Alfv\'en wave or as a purely growing mode, its growth rate bounded by $\bN$ and falling off as $\sim \bN^{2}/\gkap$ at small scales, where $\gkap\gg\omA,\bN$.

In the high-transport state described in \secref{sec:high} ($\Lambda > \Lambda_{\rm c}$), we do not think that the saturated state would qualitatively differ. All the growth rates found above are smaller than $\bN\leq N$, whereas the nonlinear shearing rate of the Alfv\'enic cascade satisfies $\kperp\uperp \sim N$ at the outer scale, and increases with $\kperp$ through the inertial range. Thus, just like the interchange modes themselves (see the footnote in \secref{sec:outer}), the DDI modes in the inertial range are sheared apart faster than they can grow. A comparatively large thermal diffusion ($\varkappa > \nu$, $\eta$) will probably not have a large effect on the cascade itself provided that modes at the outer scale---where most of the energy is injected (see \Figref{fig:hf_injection_dissipation_balanced})---remain undamped. In this case, the Alfv\'enic fluctuations are able to undergo the normal turbulent cascade, and $a$ will remain a spectator quantity in the inertial range. On the other hand, if magnetic diffusion dominates, the Alfv\'enic cascade terminates at $\kperp^{\rm D}\sim\uperp^{\rm D}/\eta$, where Alfv\'en waves can no longer propagate and magnetic energy is dissipated. At $\kperp\gg\kperp^{\rm D}$, the magnetic field cannot restore displaced plasma, so all modes with $\omA\sim\bN\ll\geta$ are unstable with $\gamma\approx\bN$, like 2D interchange modes, and one might imagine them driving a 2D-like inverse cascade~\cite{kraichnan67} back to $\kperp\sim\kperp^{\rm D}$. However, for the same reason as above, these modes would be sheared apart before they could grow: the flows at $\kperp^{\rm D}$ shear them at a rate $\sim\kperp^{\rm D}\uperp^{\rm D}\gg N$ (provided $\kperp^{\rm D}\Lperp\gg1$). Any energy that they return to $\kperp^{\rm D}$ should therefore be only a small fraction, $\lesssim N/\kperp^{\rm D}\uperp^{\rm D}$, of that brought there by the Alfv\'enic cascade, and we expect both to be dissipated resistively at $\kperp^{\rm D}$.

In the ``shallow box'' case $\Lambda < \Lambda_{\rm c}$, the zonal flows saturate at a level such that their shear, $\partial_{x}\zuy\sim N$ \exref{eq:quench_rule}, suppresses the interchange mode. This should also be sufficient to suppress DDI modes (which depend on~$k_{y}$ through~$\bN$), whose growth rates do not exceed $\bN\leq N$. In this case, the saturated state should be largely the same as found in \secref{sec:low}.

Although DDIs are absent from our simulations, and perhaps would not be consequential even if present, they are simple, analytically tractable examples of how ideally stable modes can be destabilised, and so extract energy from the gradient, when heat and magnetic field are not equally frozen into the flow. In the case of the tDDI, heat diffuses relative to frozen-in field lines, so a displaced blob exchanges heat with its surroundings before the tension returns it; in the case of the mDDI, the field lines slip relative to the heat, so the tension relaxes before it can return the blob. Either way, the displacement of heat becomes permanent.

In a turbulent plasma, the rate of both decouplings is expected to be set by turbulent mixing, which is fast and stochastic, rather than by the microscopic diffusivities, which act only at the small scales to which the mixing carries the structure: fast reconnection is the turbulent counterpart of the field-line slippage in the mDDI, and turbulent diffusion of heat that of the thermal diffusion in the tDDI. In both the supercritical and subcritical states, the injection into linearly stable modes occurs at the outer scale, far from the dissipation range (\Figsand{fig:hf_injection_dissipation_balanced}{fig:hf_injection_dissipation_imbalanced}), so any effective diffusion of heat or magnetic field at that scale must come from turbulent mixing. This is inevitable in a statistically steady state, where the energy injected at the outer scale can leave only through nonlinear transfer to other scales (\Figref{fig:zplus_transfers}). In \secref{sec:subcrit}, we focused on fast reconnection, but the separation of field lines measured in \secref{sec:fast_rec} does not, in fact,  single this mechanism out: in the view adopted there,
field lines separate in the same way as Lagrangian fluid elements, and the same Lagrangian property, spontaneous stochasticity of trajectories associated with Richardson dispersion, is required for anomalous dissipation of a scalar, passive or active~\cite{richardson26,drivas17}. The two processes are thus duals of each other, one decoupling the field lines from the heat and the other the heat from the field lines, and each makes displacements of heat permanent, feeding the turbulence that produces them. The DDIs also suggest, however, that what destabilises an ideally stable mode is the difference between the two decouplings: when all the diffusivities are equal, the ideal modes are merely damped at a uniform rate and do no net work. Thus, the injection must reflect differences in how the same turbulence acts on the buoyancy, the magnetic field, and the flow. A quantitative theory of turbulent diffusivity, viscosity, and resistivity would be needed to work this out. No such theory is currently available, and it will not be undertaken here---a subject for future effort.

\section*{References}

\bibliography{../../JPP/bib_JPP}{}
\bibliographystyle{iopart-num}

\end{document}